\documentclass[pra]{revtex4-2}

\usepackage{amsmath,amssymb}
\usepackage{amsfonts}       % Set of miscellaneous special TeX fonts
\usepackage{graphicx}
\usepackage{dcolumn}
\usepackage{epsfig}
\usepackage{bm}
\usepackage[normalem]{ulem}
\usepackage{array}
\usepackage{hyperref}
\hypersetup{
colorlinks=true,
citecolor=blue,
linkcolor=blue,
urlcolor=blue,
}
\usepackage[dvipsnames]{xcolor}			% Color features

\usepackage{bbm}
\usepackage[english]{babel}

\usepackage[T1]{fontenc}    % imposta la codifica dei font
\usepackage[utf8]{inputenc} % lettere accentate da tastiera
\usepackage{xparse}

\graphicspath{{PaperFigs/}}

\usepackage{setspace}
\usepackage{wasysym}
\usepackage{adjustbox}
\usepackage{framed}
\usepackage{mdframed}
\usepackage{latexsym} 
\usepackage{multirow}    % some options for tabulars
\usepackage{booktabs}    % some options for tabulars\\
\usepackage{calc}        % for "\widthof" for measuring the wide of some content
\usepackage{calrsfs}				% use $\mathcal{ABC}$ for this fancy calligraphic fonts
\DeclareMathAlphabet{\pazocal}{OMS}{zplm}{m}{n}	%  use $\pazocal{ABC}$
\definecolor{DeepSkyBlue}{RGB}{0,104,139}
\colorlet{MySky}{white!40!blue}
\colorlet{MyViolet}{red!45!blue}
\colorlet{MyBlue}{black!40!blue}
\colorlet{MyRed}{black!40!red}
\colorlet{MyOrange}{red!70!yellow}
\colorlet{MyGreen}{black!60!green}
\colorlet{MyBrown}{black!70!brown}
\colorlet{MyGray}{black!60!white}

\newcommand{\be}{\begin{equation}}
\newcommand{\ee}{\end{equation}}

\newcommand{\beq}{\begin{eqnarray}}
\newcommand{\eeq}{\end{eqnarray}}

\newcommand{\bra}[1]{\ensuremath{\langle#1|}}
\newcommand{\ket}[1]{\ensuremath{|#1\rangle}}
\newcommand{\braket}[1]{\left\langle #1 \right\rangle}

\newcommand{\Up}{{\uparrow}}
\newcommand{\Dn}{{\downarrow}}

\DeclareMathOperator{\e}{\displaystyle e}

\DeclareMathOperator{\re}{\displaystyle Re}
\DeclareMathOperator{\im}{\displaystyle Im}
\definecolor{viola}{HTML}{440154} % viola scuro
\definecolor{verde}{HTML}{27ad81} % verde
\colorlet{gbcolor}{verde}

\NewDocumentCommand{\PP}{o}{%
  P_{\text{exc}\IfValueT{#1}{,#1}}%
}

\begin{document}

\title{Geometric engineering of Floquet bands in driven systems}

\author{Giuseppe Bevilacqua}
\affiliation{Dipartimento  di  Scienze
  Fisiche, della  Terra e  dell’Ambiente, Universit\`a degli  Studi di
  Siena, Via Roma 56, 53100 Siena, Italy.}

\author{Michele Burrello}
\affiliation{Dipartimento   di   Fisica,
  Universit\`a  di Pisa,  Largo  Pontecorvo 3,  I-56127 Pisa,  Italy,}
\affiliation{INFN, Sezione di Pisa,  Largo Pontecorvo 3, I-56127 Pisa,
  Italy.}

\author{Sandro Wimberger}
\affiliation{Dipartimento   di   Scienze
  Matematiche, Fisiche  e Informatiche,  Universit\`a di  Parma, Parco
  Area    delle     Scienze,    53/A,    I-43124     Parma,    Italy,}
\affiliation{Gruppo Collegato  di Parma,  INFN-Sezione Milano-Bicocca,
  I-43124 Parma, Italy.}

\author{Luca Lepori}
\email[correspondence at: ]{luca.lepori@unipr.it}
\affiliation{Dipartimento   di   Scienze    Matematiche,   Fisiche   e
  Informatiche, Universit\`a di Parma, Parco Area delle Scienze, 53/A,
  I-43124  Parma,  Italy,}   
  \affiliation{Gruppo Collegato  di  Parma,
  INFN-Sezione     Milano-Bicocca,      I-43124     Parma,     Italy,}
\affiliation{UdR    Parma,     INSTM,    I-43124     Parma,    Italy,}
\affiliation{Dipartimento  di  Fisica,  Universit\`a  di  Pisa,  Largo
  Pontecorvo 3, I-56127 Pisa, Italy.}

\begin{abstract}

Periodically driven ultracold atoms provide a versatile platform for engineering Floquet band structures with nontrivial topology. In a two-level system driven at two different frequencies, topological Floquet bands give rise to a quantized energy pump between the drives, which however cancels when both bands are equally populated, as typically occurs under heating or imperfect state preparation. Here we propose a scheme that trades topological protection for a direct control of the shape of the Floquet bands. In optical Raman $\Lambda$-schemes, a slowly modulated light-shift acting equally on both atomic levels breaks the effective particle-hole symmetry of the two-level dynamics. Combined with a sawtooth modulation, which breaks adiabaticity in a controlled way through a fast reset, it yields an energy exchange with the slower drive that is set continuously by the modulation amplitude rather than by topological invariants. We characterize this geometric energy exchange in two minimal models, both within and beyond the adiabatic regime of the faster drive.  Our discussion is developed for both pure and mixed initial states. When both bands are equally populated -- corresponding to the infinite-temperature density matrix -- the energy exchanged during the sawtooth ramp is returned at the reset. All the other initial states induce instead a net, state-dependent energy exchange per cycle, which we derive in closed form. We discuss implementations based on simple optical schemes for ultracold atoms or trapped ions,  without the introduction of any real-space lattice.

\end{abstract}

\maketitle

\section{Introduction}

The  engineering of  Floquet many-body  systems constitutes  a crucial
ingredient  in  the  realization  of analog  quantum  simulations  and
artificial    quantum     matter    in    ultracold     atom    setups
\cite{goldman2014,eck2017,simonet2021,Weinberg2017,prl2021,yagomalo2024, Tanaka2020}.
In  the last two  decades, the
design of suitable driven systems has allowed for the implementation
of artificial gauge potentials for neutral  atoms \cite{spielman2017,
  burrello2017}, the  observation of  topological effects  in quantum
many-body systems  \cite{cooper2019,wang2026}, and the  realization of
both  anomalous topological  Floquet  insulators \cite{bloch2020}  and
systems with emergent local gauge symmetries \cite{schweizer2019}.
 
The physics of Floquet many-body  systems becomes richer when combining
their time-periodic behavior with suitable dynamics in real space. Phenomena like the topologically protected Thouless pumping
of  particles across  a  system are  indeed  obtained in  periodically
driven one-dimensional setups
\cite{thouless1983,B-Simon,Niu1984,Tanaka2007,citro2022,bloch2015}.   In  the   adiabatic
limit, the combination  of the two space-time dimensions  allows for a
description of the  system in terms of  two-dimensional Floquet energy
bands, and  topological pumping  is obtained when  a Floquet  band with
non-trivial topological properties hosts the pumped particles.
 
Effective  higher-dimensional Floquet  bands can  also be obtained by
considering    adiabatically    driven   time-periodic    Hamiltonians
$H(\omega_1  t, \ldots,  \omega_{n_f}  t)$  characterized by  multiple
frequencies
\cite{halperin2017,chandran2019,Erdman2019,Boyers2020,Nathan2021,Malz2021,Luneau2022,Long2022}. The
$n_f$ independent frequencies can be considered as the lattice spacing
in orthogonal directions, and the vector
$(\omega_1 t, \ldots, \omega_{n_f} t)$  identifies a trajectory in the
related $n_f$-dimensional Floquet torus
\cite{halperin2017,Weisbrich2023}.   This  offers the  possibility  of
engineering    time-dependent    Hamiltonians whose    instantaneous
$n_f$-dimensional   energy  bands   display  non-trivial   topological
features, even without any real-space dependence. Recently, the possibility of probing topology in such systems
via interferometric approaches has been proposed in Ref. \cite{gher2026}.
 
In  the  two-dimensional case ($n_f=2$), for  instance, it is
possible to design Floquet  bands with non-trivial topological (Chern)
numbers. By populating one of them, its topological nature is
reflected  in  the  average  rate of  energy  absorption  or  emission
associated with each driving frequency: for incommensurate frequencies
$\omega_1$ and $\omega_2$, this rate is $C\hbar\omega_1\omega_2/2\pi$, where
$C$  is  the  Chern  number   of  the  populated  Floquet  band.  Such
quantization holds in  the adiabatic limit, and  it is usually referred to as 
Floquet--Thouless  energy pump
\cite{halperin2017,Nathan2021}, a mechanism by which the system transfers energy
from one drive to the other. Its topological nature is reflected in
its robustness against perturbations of the time-dependent Hamiltonian,
which are  small  compared  with the  instantaneous energy gaps.

%
 %In the  two-dimensional case ($n_f=2$), for  instance, it is
%possible to design Floquet  bands with non-trivial topological (Chern)
%numbers  and, by  populating one  of them,  its topological  nature is
%reflected  in  the  average  rate of  energy  absorption  or  emission
%associated to each driving frequency: for non-commensurate frequencies
%$\omega_i$, this rate corresponds to  $\pm C \omega_1 \omega_2$, where
%$C$  is  the  Chern  number   of  the  populated  Floquet  band.  Such
%quantization  in units  of $\omega_1\omega_2$  holds in  the adiabatic
%limit and  it is usually  referred to as Floquet-Thouless  energy pump
%\cite{halperin2017,Nathan2021}. Its topological nature is reflected in
%its robustness against perturbations of the time-dependent Hamiltonian
%which  are  small  compared  with the  instantaneous energy gaps.
%
%
 
Observing the Floquet-Thouless  energy  pump normally requires
the  atom  population to remain within  a single  Floquet
band, but see also \cite{Jiangbin2018-2}.  
Non-adiabatic corrections  result instead in the  population of
multiple bands. A  similar effect is played by  the interactions among
the  atoms  \cite{rudner2020} and  the  leakage  to additional  atomic
states.  All these  elements are--to a  certain extent--unavoidable in
ultracold atom  experimental setups  and tend  to drive the  atom
population  towards   an   infinite  temperature state   with  equally
populated  Floquet  bands.  Such   heating  effects  have  been
observed in many setups with  periodically driven ultracold atoms, see
for  instance \cite{goldman2014_chern},  although particular  systems
may  avoid  this  phenomenon  due to  many-body  localization  effects, see e.g. \cite{Ponte2015}.

%
%The adiabatic  limit to  observe the  Floquet-Thouless energy  pump is
%necessary  to maintain  the atom  population within  a single  Floquet
%band.  Non-adiabatic corrections  result instead in the  population of
%multiple bands. A  similar effect is played by  the interactions among
%the  atoms  \cite{rudner2020} and  the  leakage  to additional  atomic
%states.  All these  elements are--to a  certain extent--unavoidable in
%ultracold atom  experimental setups  and tend  to thermalize  the atom
%population  towards   an   infinite  temperature state   with  equally
%populated  Floquet  bands.  Such   thermalization  effects  have  been
%observed in many setups with  periodically driven ultracold atoms, see
%for  instance \cite{goldman2014_chern},  although particular  systems
%may  avoid  this  phenomenon  due to  many-body  localization  effects, see e.g. \cite{Ponte2015}.
%
 
For two-level systems under two-frequency adiabatic driving, equal band
populations cancel the topological pump. This reflects the fact that the
Chern numbers of the bands of a two-dimensional Hamiltonian sum to zero
and, from a broader perspective, the vanishing Gross-Nesme-Vogts-Werner
index of 1+1D Floquet operators \cite{rudner2020, Gross2012}. This
cancellation originates from the effective  particle-hole symmetry of traceless
two-level Hamiltonians, which relates their two Floquet bands: the energy
absorbed from each drive by a system in one band is exactly released by a
system in the other. A well-established strategy
to go beyond this constraint is to consider higher dimensions, or a number of
driving frequencies $n_f>2$, which allows, for instance, for anomalous Floquet
topological insulators with no counterpart in static systems \cite{rudner2020}.

%After thermalizing to an infinite temperature state, two-level systems
%under  a two-frequency  adiabatic driving  cannot display  topological
%pumping. This corresponds to the fact  that the sum of the topological
%numbers of  the bands of  a two-dimensional Hamiltonian  vanishes and,
%on a broader perspective,    it    also    reflects     the    vanishing
%Gross-Nesme-Vogts-Werner index of 1+1D Floquet operators  \cite{rudner2020,Gross2012}. 
%By equally populating  all the bands,  and  considering a  periodic  adiabatic  evolution, no  energy pumping, absorption or emission is obtained.
%
%To avoid such a constraint, a well-established strategy  is to consider
%higher dimensions,  or a number  of driving frequencies  $n_f>2$. This
%allows,  for instance,  for obtaining  anomalous Floquet  topological
%insulators with no counterpart in static systems \cite{rudner2020}.
 
In this work, we explore a different route, which trades topological
protection for a direct control of the shape of the Floquet bands. Our
strategy relies on two ingredients. First, we add to the two-level
Hamiltonian a slowly modulated light-shift, which acts equally on both
atomic levels and arises naturally in optical Raman $\Lambda$-schemes. This term breaks the effective
particle-hole symmetry and shifts both Floquet bands by the same amount,
without affecting the corresponding eigenstates. As long as the bands are
defined on the periodic Floquet torus spanned by the phases of the two drives, however,
such a shift cannot alter the energy balance over a full slow cycle. The
second ingredient is therefore a controlled breaking of the continuity of
the bands along one of the periodic directions. This amounts to break the adiabaticity of the driving protocol in a controlled way and we achieve it
by modulating the light-shift with a sawtooth profile, consisting of a slow ramp
followed by a fast reset. Along the ramp, the shape of the Floquet bands
is then set continuously by the modulation amplitude, and the energy
exchanged with the slow drive is no longer fixed by topological
invariants; as long as the ramp is adiabatic, it does not depend on its
velocity either.  We refer to the resulting exchange as \textit{geometric}, since it is fixed by the path swept in parameter space rather than by topological invariants (see Ref. \cite{Bhandari2020} for related mechanisms in quantum thermal machines), in analogy with
geometric charge pumping in superconducting devices
\cite{Mottonen2006,Pekola2008,Russomanno2011}.

%
%In  this work,  we explore  instead a  different strategy,  that trades
%topological protection for enhanced  tunability of the energy exchange
%rate between the driving modes. We  consider examples of driven  systems where the shape  of the
%Floquet quasienergies can be extensively  controlled via the tuning of
%Raman laser  amplitudes.  Importantly,  this engineering allows  us to
%\michele{mitigate}  the  band population  problem  mentioned  above, thus allowing for measurable energy pumping even in the 
%presence of strong diabaticity and significant populations of all the Floquet bands.  
%Our  approach relies on a  controlled  breaking  of \michele{both the effective particle-hole symmetry and adiabaticity,  and it} leads to  a
%geometric,  rather   than  topological,  energy  pumping,   in  a  way
%reminiscent  of the  geometric charge  pumping across  superconducting
%devices \cite{Mottonen2006,Pekola2008,Russomanno2011}.  
 
We characterize the resulting energy exchange in two minimal models, in
both the adiabatic and the non-adiabatic regime of the fast drive.  Our discussion is developed for both pure and mixed initial states. If both Floquet bands are initially equally populated in a classical mixture with an infinite-temperature density matrix $\rho_0 = \frac{1}{2} {\bf 1}$, the energy exchanged during the ramp is returned at the reset;
 for different generic initial states, a net, state-dependent energy change per cycle remains, which we derive in closed form from the one-cycle Floquet
operator.

The manuscript is organized as follows. In section \ref{sec3} we review
the adiabatic Floquet-Thouless energy pump
for two-frequency Pauli Hamiltonians and discuss why it
cancels when both Floquet bands are equally populated. In section
\ref{Lambda} we introduce two modulated optical $\Lambda$-schemes, which provide minimal models where the common motion of the Floquet bands can be engineered. Section \ref{geometric} analyzes the Floquet band structure and the energy exchange during the ramp for the first model, in both the adiabatic and non-adiabatic regimes of the fast drive. Both pure and mixed initial states are analyzed. Section \ref{nonadiab} treats the second model analytically beyond adiabaticity in the fast drive and derives the one-cycle Floquet operator associated with the reset. Conclusions are presented in section \ref{concl}, and several details are included in the appendices.

%
%
%The manuscript is  organized as follows. In section  \ref{sec3} we review
%the preliminary problem of  the adiabatic Floquet-Thouless energy pump
%for two-frequency Hamiltonians  and observe that this phenomenon
%is  disrupted when  multiple  Floquet bands  get  populated.  In  section
%\ref{Lambda} we  introduce two modulated optical  $\Lambda$-schemes, which we use as minimal models to obtain a geometric energy pumping.  Sections  \ref{geometric} and \ref{nonadiab} analyze the dynamics of the considered Hamiltonians, showing the onset of energy pumping and discussing the required assumptions on the involved time scales. Conclusions are presented in section \ref{concl} and several details are included in the appendices.

\section{Floquet energy pumping in Pauli Hamiltonians}
\label{sec3}

The simplest example of Floquet  engineering is given by time-periodic
adiabatic Hamiltonians involving two  states. To analyze this scenario, we consider the generic Hamiltonian of the form: 
\beq H_D(t) =
\sum_{i=1}^3 h_i(t) \, \sigma_i \, .
\label{dirach}
\eeq
where $\sigma_i$ denotes the related Pauli matrix. Here, we excluded a
possible time-periodic  term proportional  to the identity.   Under the
assumption  of  adiabaticity,  however,  such a  term  plays  no  role
because, on  one side,  it  cannot cause transitions  between different
Floquet states and,  on the other hand, does not  provide any net  energy transfer
when  integrated over  its time period. The  instantaneous  spectrum of  the
Hamiltonian $H_D(t)$  displays, as a  function of the periodic  time $t$,
two bands with opposite energies, separated by a varying energy gap whose typical scale will be denoted
with $\delta$ in the following.

The simplest approach  to obtain a Floquet-Thouless  energy pumping is
to   consider  a   two-frequency   drive,  such   that  $H_D(t)$   and
$h_i(t)$ depend in general on two parameters,  $\omega t$
and $\Omega t$. If the two frequencies are commensurate, then the time
evolution  can be  described in  terms of  the Floquet  dynamics of  a
system with periodicity given by the  least common multiple of the two
periods       $T        =       \frac{2        \pi}{\omega}$       and
$\tilde{T}= \frac{2\pi}{\Omega}$. If, instead, the two frequencies are
incommensurate,    then    we    can    consider    the    Hamiltonian
$H_D(\omega   t,  \Omega   t)$   as  defined   on  a   two-dimensional
Floquet torus  \cite{halperin2017}.    

There  are  two  main regimes in which  the energy pumping of this system can be easily described: the
first  is a  full  adiabatic approximation   in  which the  frequencies
$\omega$ and $\Omega$ are comparable and much smaller than the relevant energy gap $\delta$; the second relies
instead on  the hierarchy  $\Omega  \ll  \omega$, such  that  one can separately analyze the evolution driven by the two frequencies.

In the first  scenario, we can consider the parameters  $\omega t$ and
$\Omega  t$  ($\omega$  and $ \Omega$ incommensurate in general)
as two  independent  quasimomenta   defining  a Floquet torus  and associated with two  different populations
of   photons,  respectively   with  number   operators  $n$   and  $N$
\cite{halperin2017}. In this case, the quantity
$j\equiv -\partial_t n= {\partial_{\omega  t} H_D}$ corresponds to both
an effective velocity in the  Floquet space associated with the number
operator $n$, and to the rate  of absorption or emission of the photons
with  frequency  $\omega$.  This  picture is formally analogous  to the
description by Thouless of the pumping in one dimensional systems \cite{thouless1983},
where  $\omega  t$  plays  the   role  of  the  quasimomentum  for  a fictitious
one-dimensional   system,  whereas   $\Omega  t$   defines  its   time
evolution. Therefore, one obtains that $j$ is proportional to its Chern
number  $C$ under  two main  assumptions:  (i) the  time evolution  is
adiabatic,  such that  only one  Floquet  band is  occupied; (ii)  the
frequencies are incommensurate, such  that the physical time evolution
provides  an average  over the  whole two-dimensional Floquet torus. Within
these  hypotheses,  the  average  exchanged power   with  the  $\omega$
photons is  given by $\PP = \frac{C \hbar \omega  \Omega}{2\pi}$, such
that the Floquet-Thouless energy pump relies on the topological nature
of the  two two-dimensional  bands of $H_D(\omega  t, \Omega  t)$: the
Hamiltonian must  be gapped and  display bands with  non-trivial Chern
numbers \cite{rudner2020,halperin2017} (see also Appendix~\ref{introtop}).

The   second   scenario   refers   instead   to   the   mapping   from
$H_D(\omega t, \Omega t)$  to an effective one-dimensional topological
charge pump  system defined by  the Hamiltonian  $H_D(\omega t,  \phi(t))$, with
$\phi (t)=\Omega   t$  representing   a  slow-varying   quasimomentum. 
Differently from the previous case, here we require that only $\phi(t)$ fulfills the adiabaticity assumption $\Omega \ll \delta$, 
whereas $\omega$ may dictate a fast Floquet dynamics.

In this regime, we treat $\phi$ as a quasi-static parameter, such that $H_D(\omega  t, \phi)$ is considered a
time-periodic Hamiltonian  with period $T=2\pi/\omega$. Therefore, for
each $\phi$, we can define the following Floquet operator:
\beq  
U_\phi(T)   =  \mathcal{T}
e^{-\frac{i}{\hbar}       \int_0^{T}       \mathrm{d}       t^{\prime}
  H_D(t^{\prime},\phi{})} \,,
\label{evo1_mt}
\eeq
where $\mathcal{T}$ indicates the time ordering.  For each corresponding Floquet eigenstate
$\ket{\Phi_j(\phi)}$, associated with the quasienergy $\epsilon_j(\phi)$, the  related rate
of  absorption  or emission  of  photons  with frequency  $\Omega$  is
$\partial_{\phi} \epsilon_j(\phi)$.  Under the assumption of  the adiabaticity
of    $\phi$,   the  corresponding  average    pumped   energy    during   a    period
$\tilde{T}=2\pi/\Omega$ results:
\begin{equation}
  \label{winding0}
  \PP[j] = \frac{\Omega}{2\pi} \int_0^{2\pi} d\phi \, \partial_\phi  \epsilon_j(\phi)
  = \frac{\hbar \, \Omega \omega}{2\pi} \mathrm{w}_j\,,
\end{equation} 
where $\mathrm{w}_j$  is integer and  indicates the winding  number of
the    Floquet   quasienergy    $\epsilon_j(\phi)$    in   a    period
$\tilde{T}$, as $\phi \to \phi + 2 \pi$. $\PP[j]$ 
can be expressed as a function of  the two-dimensional Floquet  band Chern  number in the  full adiabatic
limit,  in  which  also  $\omega  t$ evolves  slowly  compared  to  the
Hamiltonian instantaneous gaps (see the Appendix \ref{introtop}). 
This adiabaticity implies indeed the convergence of the Floquet eigenfunctions $\ket{\Phi_j}$ 
to the instantaneous eigenstates of $H_D(\omega t, \phi)$ in the limit of small $\omega$.

Given the two-level nature of  $H_D(\omega t, \Omega t)$, however, the
two Floquet quasienergies are opposite  to each other, such that their
winding numbers are  opposite in sign: \beq \mathrm{w}_{\pm}  = \pm \,
\mathrm{w} \, ,
\label{relwind}
\eeq 
with integer $\mathrm{w}$.
This implies that for any situation in
which the  system can evolve towards  an infinite temperature  state with
equal  populations of  the two  Floquet eigenstates,  the total  pumped
energy vanishes. In the adiabatic limit, this reflects the fact that
the sum of  the Chern numbers of all bands  vanishes (see Appendix~\ref{introtop}). Additionally, the  particle-hole symmetry of the Hamiltonian \eqref{dirach} implies that $\partial_\phi \epsilon_1(\phi) = - \partial_\phi \epsilon_2 (\phi)$, such that the energy exchange rate of the two bands with the slow drive is opposite at any time.

Therefore, a net energy exchange is observed only if the two bands display different populations and a  quantized energy pumping over a period $\tilde{T}$ is observed only if a single Floquet band remains populated during the whole time evolution. This requires in turn that, on one side, the system is initialized in a single Floquet band, and, on the other, the evolution is slow enough to suppress transitions between Floquet bands, especially around the crossings of their eigenenergies (see Refs. \cite{Avron1999,santoro2018} for more detail). 

In the following, we develop a strategy to overcome the disruption of the exchange of energy 
with the slow drive even for equally populated bands. To this purpose, we break the
effective particle-hole symmetry underlying Eq.~\eqref{relwind} by means
of a time-dependent Hamiltonian term proportional to the identity, and we break in a controlled way
the adiabaticity of the evolution in $\Omega$ through suitable modulated Raman couplings.
In this way, we induce a
discontinuity in both the quasienergies $\epsilon_j (\phi)$ and the Floquet
eigenstates at $\phi = 2\pi$. Along the resulting open path in $\phi$,
the windings of the quasienergies are then no longer constrained to be
integer and opposite.

\section{Engineering Floquet Hamiltonians}
\label{Lambda}

Our strategy to obtain a non-vanishing and controllable energy pumping
between  the two  drives  of  the system,  even  for equally  populated
Floquet bands, relies on the introduction of a time-dependent potential
of the  form $A \left(\Omega t  \right) \bf{1}$, with $A \left(\Omega t  \right)$ to be chosen suitably à
posteriori. Such a  term does not
affect the instantaneous eigenstates of  the system, such that it plays
no role in a fully adiabatic periodic evolution. However, we will take
advantage of  this potential to  break adiabaticity in  a controllable
way, thus to avoid the limitations set by Eq. \eqref{relwind}.
In the following, we discuss how to synthesize the $A \left(\Omega t  \right) \bf{1}$ term and to derive realistic Hamiltonians containing it, which support pumping robust against diabaticities.

A      possibility       to      realize       experimentally      the
$A \big(\Omega \,  t\big) \, \bf{1}$ term is to  exploit a three-level
$\Lambda$-system  (see  e.g. Refs. \cite{brion2007,fallanibook}),  with  one
level  ``far''  in energy  from  the  other  two.  We  consider  in
particular a standard $\Lambda$  scheme, coupling two almost degenerate
low-energy atomic states with an excited state
$E_2 \lesssim E_1 \ll E_3$.
The higher  level is then  weakly coupled to  the two lowest  ones via
Rabi   pulses    with   amplitudes    $A_{13}(\Omega   \,    t)$   and
$A_{23}(\Omega \, t)$, then adiabatically eliminated. 
More    details     are    given     for    completeness     in
Appendix~\ref{app:Lambda:system}.  
%This also  helps to clarify further the present discussion.

For the sake of simplicity, we consider setups where the 
condition
\beq
A_{31}(\Omega \, t) = A_{32}(\Omega \, t) \equiv A(\Omega \, t) \in {\bf R}
\label{cond}
\eeq
is valid. 
However, our conclusions are stable  if this assumption is not exactly
fulfilled.  If the condition in Eq. \eqref{cond} holds, then an effective Hamiltonian for the two lowest levels is derived:
\beq 
H_{XY} (t ) = 
\frac{A(\Omega \, t)^2}{4 \Delta} \, \Big[ {\bf 1} \, 
+   \Big(\cos \omega \, t  \, \sigma_x + \sin \omega \, t   \,  \sigma_y \Big) \Big] +
\frac{ (E_1 - E_2)}{2} \, \sigma_z \, ,
\label{Hmodel_XY}
\eeq
where  $\Delta$ is the large (in modulus) detuning of the transitions between the lowest states and the excited one, and $\omega$ is the frequency difference of the Raman lasers.  
In the following, we will denote $\frac{|A(\Omega   \,  t)|^2}{4   \Delta}  \equiv
\tilde{A}(\Omega \, t)$ and $E_1 - E_2 \equiv \delta$. The term $ \tilde{A}(\Omega \, t) \, {\bf 1}$ corresponds to an AC-Stark (light-) shift. 

The control of the laser amplitudes $A(\Omega t)$ allows for a remarkable tunability of the resulting Raman amplitude $\tilde{A}(\Omega \, t)$ 
within a wide set of waveforms, 
%\gb{in questa
%  ref. si controllano campi magnetici piuttosto che ampiezze laser},
  which will be instrumental to break the adiabaticity and achieve the geometric pumping.
  The proposed modulation, in which a fast carrier at frequency
  $\omega$ is multiplied by a slowly varying periodic envelope
  $\tilde{A}(\Omega t)$, can be implemented by driving the
  radio-frequency amplitude of an acousto-optic modulator with an
  arbitrary waveform generator, as is routinely done for
  amplitude-modulated optical lattices and for the synchronized
  control of several  independent modulation channels, see
  e.g. \cite{bevilacqua2026,madathil:2026} for a recent technical demonstration. 
The Hamiltonian in Eq. \eqref{Hmodel_XY}, which we will refer to as the XY model,  will be analyzed in Section~\ref{nonadiab}. 
Additionally, we observe that a ladder scheme where $E_1 < E_3 < E_2$ can also
be considered (instead of  the $\Lambda$-scheme), thus obtaining a dependence in the effective two-level Hamiltonian
on the sum $\omega_1 + \omega_2$ of the Raman frequencies.

In spite of its formal two-drive dependences on $\omega$ and $\Omega$, the Hamiltonian in Eq. \eqref{Hmodel_XY}
can be unitarily reduced to a form where the $\omega$-dependence is decoupled by adopting a suitable rotating frame \cite{Holthaus2015}. 
 This dependence corresponds exactly to the coupling to a single circularly-polarized plane-wave mode.
To this purpose, 
we introduce the unitary time-dependent transformation:
\beq
V(t) = \e^{- i \frac{\omega\,t}{2}(\mathbf{1} + \sigma_z)} \, ,
\label{vtransf2}
\eeq
such that, in the related rotating frame, the Hamiltonian in Eq.  \eqref{Hmodel_XY} is recast as
\beq
H^{\prime}_{XY} (t)
\equiv  i \hbar \, \partial_t V^{-1}(t) V(t) +  V^{-1}(t) H_{XY} (t ) V(t)
= \left(   \tilde{A}(\Omega   \,   t)   - \frac{\hbar  \omega}{2}\right) \, \mathbf{1}  
    +    \tilde{A}(\Omega   \,   t) \,  \sigma_x  +
        \frac{\delta^{\prime}}{2} \, \sigma_z 
 \, ,
 \label{Hconst}
\eeq
with
$\delta    -    \hbar    \,   \omega     \equiv
\delta^{\prime}$.  In  this way,  $V(t)$ assumes the role of kick operator,
and  the dynamics  of Eq.  \eqref{Hmodel_XY} is
effectively   reduced   to   a   single-frequency   Floquet   problem. 
Importantly,  it can  be shown  that the  Floquet eigenvalues
from  Eq. \eqref{Hconst}  are  the  same as  those  obtained from  the
initial  Hamiltonian in  Eq. \eqref{Hmodel_XY}.  Indeed, the  time-evolution
matrix  $U(T)$   (as defined in  Eq.   \eqref{evo1_mt}), from which the 
quasienergies are obtained, transforms unitarily  under $V(T)$:
$U(T) \to V^{-1}(T) \, U(T) \, V(0) =  V^{-1}(T) \, U(T) \, V(T)$.

The reduction of the two-frequency Hamiltonian in Eq. \eqref{Hmodel_XY} to the rotating Hamiltonian $H^{\prime}_{XY} (t)$ is helpful for the analytical investigations in the next sections. However, to display the general properties of the geometric pumping schemes, it is useful to introduce an intrinsically two-drive dynamics. To this purpose we modify the time dependence of the $\Lambda$-scheme to introduce a further modulation of the Raman amplitude (see Appendix~\ref{app:Lambda:system}): on one side, we set the limit $\omega \to 0$ (experimentally $\omega \ll |\delta|$); on the other, we consider the following time dependence of the laser amplitudes $A_{31} (t)$ and $A_{32}(t)$, attainable via a suitable acousto-optic modulation of the laser beams: 
\beq
A_{31}(\Omega   \,   t)   =   \sqrt{2} \, A   (\Omega   \,   t)   \,   \cos
\frac{\tilde{\omega}}{2} \, t \, , \quad A_{32}(\Omega t) = \sqrt{2} \, A (\Omega
\, t) \, \sin \frac{\tilde{\omega}}{2} \, t \,.
\label{lasconf}
\eeq
We indicate by $XZ$ model the setup described by resulting Hamiltonian:
\beq 
H_{XZ} (t) = 
\tilde{A}(\Omega \, t) \, \Big[ {\bf 1}  
+ \sin   \tilde{\omega} \, t   \, \sigma_x + \cos  \tilde{\omega} \, t   \,  \sigma_z  \Big] +
\frac{\delta}{2}  \, \sigma_z \, .
\label{Hmodel_XZ}
\eeq
The additional tunable time dependence of $\tilde{A}(\Omega \, t)$ will constitute the key ingredient for the realization of the geometric energy pumping.
 In the following, when dealing with $H_{XZ} (t)$, we redefine $\tilde{\omega} \equiv \omega$ for the sake of simplicity.

The $\Lambda$-scheme provides the minimal setup to achieve the Hamiltonian in Eq. \eqref{Hmodel_XY}. We observe, however, that optical schemes involving multiple excited states can be adopted as well. 
In particular, suitable $W$-shaped schemes coupling a ground $s = \frac{1}{2}$ manifold
with an excited $s = \frac{3}{2}$ one allow for the independent control of the energies $E_1$ and $E_2$, such that also the detuning $\delta$ in Eqs. \eqref{Hmodel_XY} and \eqref{Hmodel_XZ} can acquire a controllable time dependence. Concrete experimental possibilities are offered by ${}^6 \mathrm{Li}$-based atomic platforms \cite{gehm2003,fallanibook}.
Analogous optical schemes can be implemented on ionic platforms using ${}^{199}  \mathrm{Hg}^+$  \cite{itano2001} and ${}^{40} \mathrm{Ca}^+$ \cite{drewsen2008,dietze2026}.
A third possible approach is offered by the scheme reported in Ref. \cite{spielman2011} for ultracold atoms setups.

The two  Hamiltonians in Eqs. \eqref{Hmodel_XY}  and \eqref{Hmodel_XZ}
can    be    recast    in    a   two-tone    form    by    introducing
$\phi(t)  \equiv \Omega  t$. Following the discussion of the previous section, we will treat this
parameter as  slow-varying,  playing the role of  a second quasimomentum, and yielding the
analogy between two-frequency Floquet  Hamiltonians and band insulator
Hamiltonians. Unless otherwise specified, in the following analysis 
we will consider $\hbar \Omega \ll \delta , \delta^{\prime}$, in such
a way that the effective quasimomentum $\phi (t)$ evolves adiabatically  during the time
evolution along the period $\tilde{T} = \frac{2 \pi}{\Omega}$.
In the next section, we will focus first on the Hamiltonian $H_{XZ} (t)$, which provides a general toy model for the intrinsic two-frequency pumping scheme.

\section{Two-frequency geometric energy pumping for the XZ model}
\label{geometric}

The XZ model defined by the effective Hamiltonian in
Eq.~\eqref{Hmodel_XZ} provides the simplest example of a two-frequency
Floquet system in which the shape of the Floquet bands, and thus the
energy exchanged with the slow drive, can be controlled through the
modulation of the light-shift $\tilde{A}(\Omega t)\,\mathbf{1}$. The
crucial ingredient is the design of a suitable modulation of the
two-photon Raman amplitude, which breaks adiabaticity in a controllable
way.

\subsection*{Floquet band structure}

By inducing  the  term  proportional to ${\bf  1}$,  the  Hamiltonian  in
Eq. \eqref{Hmodel_XZ}  and its Floquet spectrum can  be tuned  via the
control of the time-dependent amplitude $\tilde{A}(\Omega \, t)$.  
The Floquet quasienergies depend on its profile and its magnitude compared
with the two other energy scales $\hbar \omega$ and $\delta$.

\begin{figure}[ht]
  \includegraphics[width=0.45\textwidth]{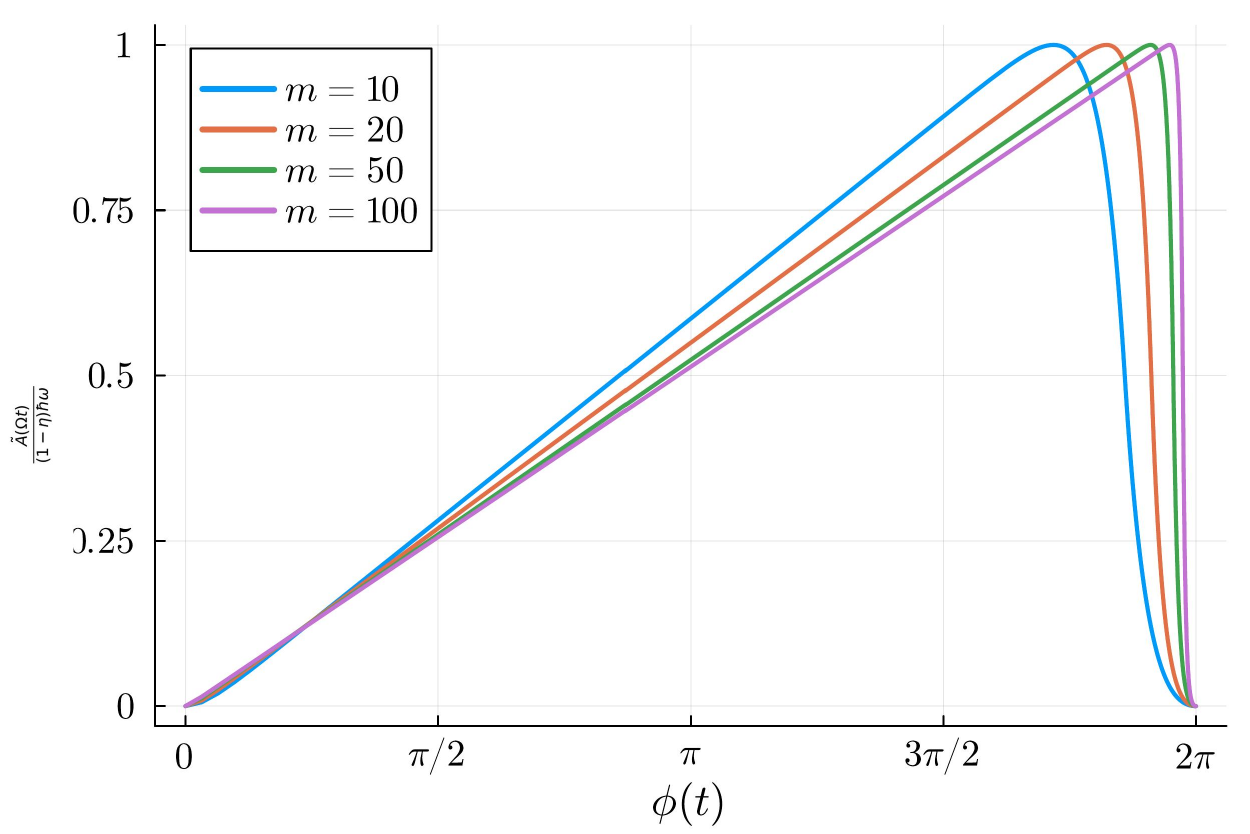}
\caption{Sawtooth profiles of the  Raman amplitude $\tilde{A}(\phi)$  (rescaled by the factor $(1- \eta)$), for 
 $\alpha=1$  and different   values   of   $\eta$  (see   Appendix
  \ref{app:sawtooth} for more details). 
 % \gb{Nelle simulazioni non ho
 %   riscalato per $1-\eta$. La costruzione del profilo tiene conto che
 % l'ordinata del massimo possa cambiare e rinormalizza infatti
 % dividendo per $f_{\text{max}}(m)$.  }
}
\label{sweep}
\end{figure}

In order to  break, in a controllable way, the  adiabaticity of the time
evolution ruled by the Hamiltonians in  Eqs. \eqref{Hmodel_XY} and \eqref{Hmodel_XZ},  a straightforward
simple protocol relies on a sawtooth modulation of $\tilde{A}(t)$  that  depends on the time exclusively via
$\phi(t)$ (see  Fig. \ref{sweep}).  This sawtooth  modulation separates
two clearly distinct regimes:
\begin{enumerate}
\item[(I)] the  ramp-up  regime,  defined by  a linear  and adiabatic
  increase of the Raman amplitude:
\begin{equation}
\tilde{A}(\Omega t)=\alpha \frac{\hbar \omega \Omega t}{2\pi}\,\qquad \text{ for } 0\le t\le \tilde{T}^{-} \equiv \big(1 - \eta \big) \tilde{T} \,.
\label{defA}
\end{equation}

Here,  the parameter  $\eta$ is  considered small  and sets the
ratio between the time durations of the ramp-up regime and the downward
jump. The parameter $\alpha>0$, instead, fixes the maximum value of the
Raman amplitude, $\tilde{A}^{\rm        max}        \equiv
\tilde{A}(\tilde{T}^{-})=  \alpha  \hbar \omega  \left(  1-
\eta\right)$.   This is  the main
parameter that sets the geometric energy pumping, and, in the following, we consider $\alpha$ of
order $1$. In the limit of small $\Omega$, the duration of this ramp-up phase can be considerably extended.

\item[(II)]  the downward  jump  of the  Raman amplitude, that provides  the
breaking of adiabaticity. It occurs during the time interval $\tilde{T}^-
< t < \tilde{T}$, in which $\tilde{A} (\Omega t)$ is reset to zero.
\end{enumerate}
We  present  more  details  on  the  sawtooth  modulation  in  Appendix
\ref{app:sawtooth}. We  observe that  the downward jump  constitutes a
fully  diabatic quench  that  leaves the  wavefunction  of the  system
invariant  in  the limit  $\eta  \to  0$,  such that  the  time
evolution of the amplitude $\tilde{A} (\Omega t)$ can  be separated in general into an adiabatic and
a fully diabatic regime. The diabatic jump after $\tilde{T}^-$  is responsible for breaking the
 continuity   of the instantaneous eigenstates, such that we can overcome
the   limitations  concerning the   integer  winding   numbers  in
Eq.~\eqref{winding0} obtained in the fully adiabatic regime. 

\begin{figure}[h!]
\includegraphics[width=0.35\textwidth]{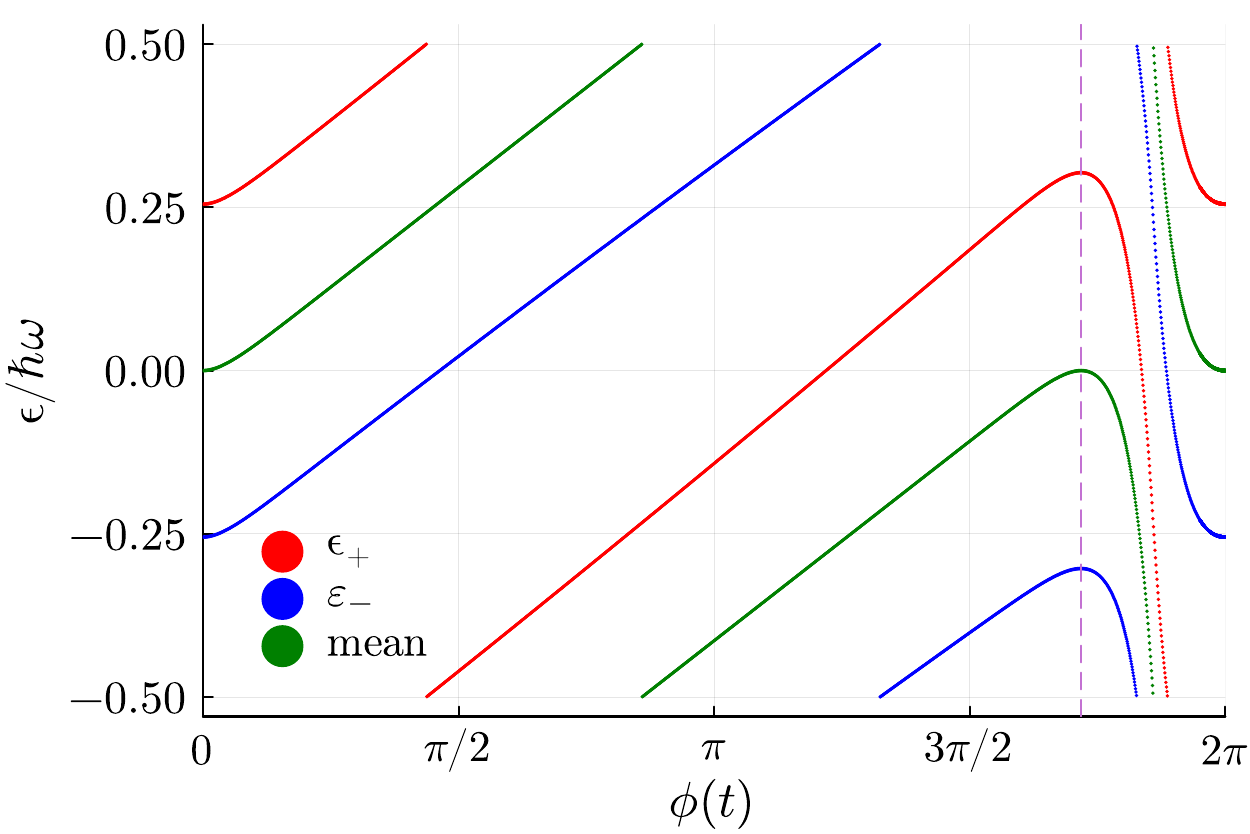}
\includegraphics[width=0.35\textwidth]{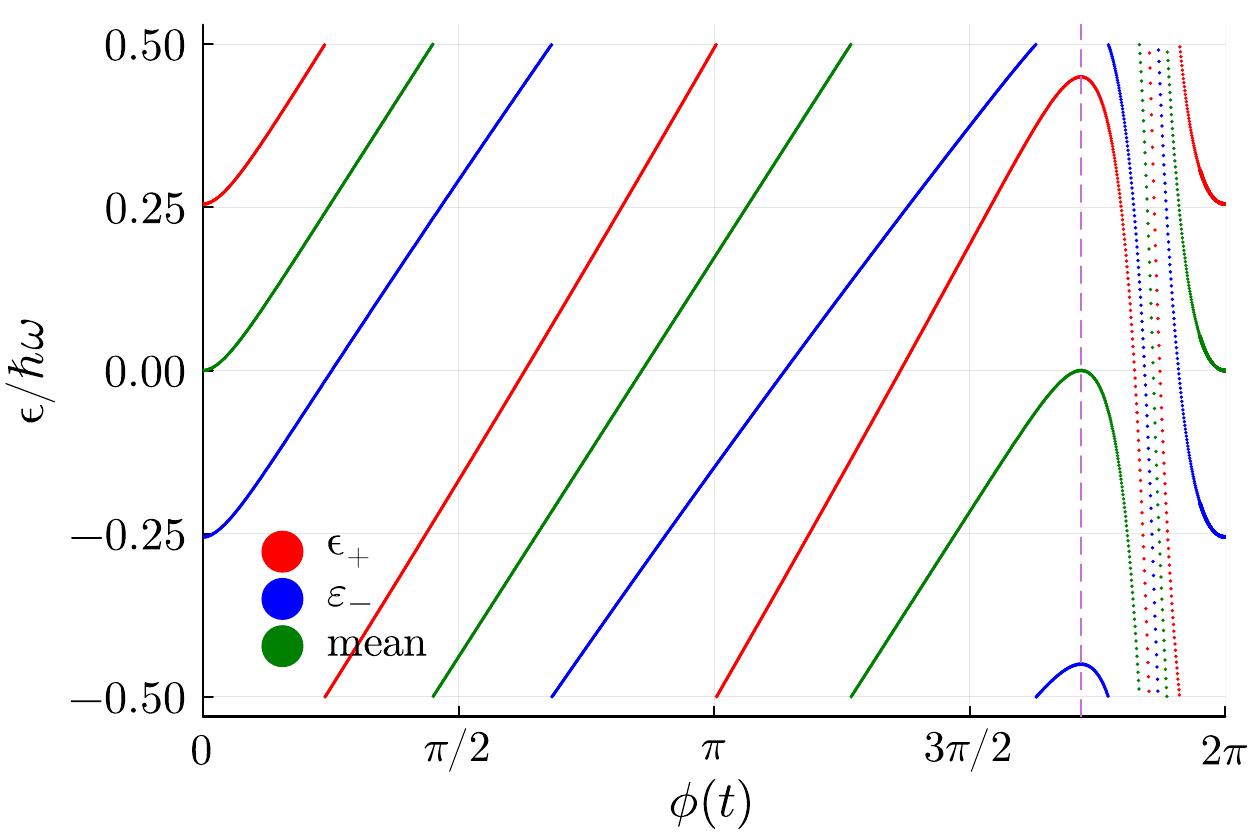}
\caption{Typical  plots   of  the   Floquet  quasienergies   from  the $H_{XZ} (t)$
  Hamiltonian  in Eq.~\eqref{Hmodel_XZ}, for
  $\frac{\delta}{\hbar \omega} = 10.5$, $\eta\approx 0.14$,
  $\alpha = 1$ (\emph{left panel}) and
  $\alpha = 2$ (\emph{right panel}). The green curves indicate the averages of the two quasienergies, which directly depend on the modulation of the term proportional to the identity in the Hamiltonian.  The vertical dotted lines are located at  $\phi = (1-\eta) \, 2 \pi$, where the maximum of the averages occur.}
\label{fig3}
\end{figure}

To understand the  impact of the sawtooth modulation  over the Floquet
bands, we  focus on a  regime in  which the parameter  $\phi=\Omega t$
varies slowly $(\Omega \ll \omega, \delta)$ such that we can treat the
general  Hamiltonian  $H(\omega  t,  \Omega  t)$  in  a  quasi  static
approximation,  in   which  we   consider   the   two  parameters  $\omega  t$ and  $\Omega  t$ 
as independent. In  particular, we  analyze the  Floquet spectrum  of the
Hamiltonian $H(\omega t, \phi)$ at  fixed $\phi$, such that it defines
a Floquet system with period $T = \frac{2 \pi}{\omega}$. Typical plots of the related Floquet
quasienergies   obtained   from   Eq.   \eqref{Hmodel_XZ}   are   shown   in
Fig. \ref{fig3}, for $\frac{\delta}{\hbar \omega} = 10.5$, $\eta\approx 0.14$,
$\alpha = 1$ (left panel) and
$\alpha = 2$  (right panel).  The winding of  the quasienergies around
the Floquet  Brillouin zone,  as $\phi(t)$  varies from 0 to $2  \pi$, is
clearly visible for  both the Floquet bands. In the  ramp-up regime, the
two quasienergies $\epsilon_i(\phi)$ wind in  the same direction  with an
almost linear behavior as an effect of the adiabatic profile of the amplitude
$\tilde{A}(\Omega t )$, which characterizes the  identity term in
Eq. \eqref{Hmodel_XZ}.  This term breaks the effective  particle-hole symmetry of
the    Hamiltonian,     such    that    $\epsilon_+(\phi)     \neq    -
\epsilon_-(\phi)$.

Since $H(\phi=2\pi)\neq H(\phi=\Omega \, \tilde{T}^-)$,  the   eigenstates  of  the  instantaneous
Hamiltonian are different at $t=\tilde{T}^-$ and $t=\tilde{T}$ and are
discontinuous  in  $\tilde{T}$ for  $\eta  \to  0$.  In this limit, the related windings over the full period $\tilde{T}$ can indeed be non-integer.
For  finite values of  $\eta$, instead, the continuity  of the approximated
sawtooth profile is reflected in a continuity of the quasienergies of
the  Floquet  Hamiltonians  $H(\omega  t,  \phi)$  as  a  function  of
$\phi$. This yields in turn  the unwinding of the quasienergies that
can be observed in the final part of the evolution (for $\tilde{T}^- \leq t < \tilde{T}$) on the right edge
of the panels in  Fig. \ref{fig3}. The achievable  values of $\eta$
are bound by  the experimental realizability of the  modulation of the
two-photon  Raman amplitude $\tilde{A}(\Omega t)$.

The  general  behavior of  the  system  is  easily understood  in  the
diabatic sawtooth limit $\eta \to  0$: the discontinuity of the
Floquet eigenstates of $H(\omega t, \phi)$ at $\phi=2\pi \, (1 - \eta)$ implies that
the   instantaneous  Hamiltonian   does  not  identify  any longer  a
two-dimensional  Floquet  torus.  The  torus becomes indeed a cylinder discontinuous in
the  direction  determined  by  $\phi$. For  this  reason,  we  must
generalize the integer winding numbers defined in Eq. \eqref{winding0}
to the following non-topological winding parameters:
\begin{equation}
\emph{w}_{\pm} = \frac{T}{2\pi \hbar} \int_0^{2\pi(1 - \eta)}  \mathrm{d} \phi \, \partial_\phi \epsilon_{\pm} (\phi) \, .
\label{oppnot}
\end{equation}
These parameters  characterize the adiabatic evolution  of the Floquet
states during the ramp-up regime up to $\tilde{T}^-$. As an effect of the identity term in
Eq. \eqref{Hmodel_XZ}, $\emph{w}_{+} \neq - \emph{w}_{-}$.  Therefore, the constraint in Eq. \eqref{relwind}
is avoided.
The breaking of adiabaticity  and, consequently, of  the continuity of  the Floquet
 torus (for  $\eta \to 0$), is reflected in  the fact that the
$w_{\pm}$  parameters are not integers: indeed  their  nature is  not
topological  but only  geometric. This  corresponds to  the fact  that
their values depend only on the maximum value $\tilde{A}^{\rm max}$ of
the  Raman amplitude but, in  general, do  not depend on  the frequency
$\Omega$ that sets the velocity $\frac{d\tilde{A}^{\text{max} } }{dt}$ of its
evolution during the ramp-up regime, as long as  this evolution can be considered adiabatic (non-adiabatic corrections are expected to scale slower than $(\Omega  /  \delta)^2$, as effect of the initial transitions between the Floquet bands  \cite{privitera2018,santoro2018}).

% [Qui non sono sicuro. Potrebbe essere che siccome abbiamo un ramp-up dei termini di Floquet lineare in $\Omega t$ la deviazione sia più gentile, di ordine $\omega^2 \Omega^2/ \delta^4$. Questo perchè potrei prendere Ref. \cite{santoro2018} e considerare la loro Eq. 38 con $t_0=\Omega^{-1}$, $J_0=\delta$. Per scrivere questa cosa, dobbiamo guardare i nostri dati e vedere se effettivamente la deviazione delle popolazioni prima di incroci delle quasienergies scalino come $\omega^2 \Omega^2/ \delta^4$ o altro])}. 

In the examples displayed in Fig. \ref{fig3}, the windings (calculated as in Eq. \eqref{oppnot}) of the quasienergies from $\phi=0$ to $\phi=\Omega \, \tilde{T}^-=(1-\eta) \, 2\pi$ are not integer. 
We observe, however, that the winding of the average eigenenergy (green curve) is given by $\alpha$  and indeed it corresponds to $\bar{w}=1,2$ in the left and right panels, respectively.
In more detail, we obtain  the following
winding       parameters:      $\emph{w}_-\approx       0.76$      and
$\emph{w}_+    \approx    1.24$    in     the    left    panel,    and
$\emph{w}_-\approx 2.23$  and $\emph{w}_+ \approx 1.77$  for the right
panel.
When  considering   also   the  downward   jump  regime beyond $\tilde{T}^-$,   the
eigenenergies  unwind, such  that  in our  examples  the full  winding
numbers     defined      in     Eq.       \eqref{winding0}     vanish:
$\mathrm{w}_+ =  \mathrm{w}_-=0$.   The  downward jump  regime, however,
violates the  adiabaticity assumption. 
%\michele{\sout{in general.   In particular,  our approach ?? is
%based   on    a   diabatic   assumption   which    is   verified   for}
%$\tilde{T} \omega, \frac{\tilde{T} \delta}{\hbar} \ll \eta^{-1}$. [qui taglio tutto e ho riportato invece in Sez. \ref{nonadiab}]}

%In the  next section,
%we will show that the resulting energy exchange {\color{blue} of the slow drive in $\Omega$}
%has  a  rate  which  is  no  longer  characterized  by  a topological number  $\mathrm{w}$, 
%but it  is instead defined by  $\tilde{A}^{\rm max}$,
%thus  by  the  coefficient  $\alpha$. This  parameter  can  be  easily
%experimentally controlled but the  resulting energy exchange rates are
%not  characterized by  topological quantization  and stability.  For  this reason,  
 %accordingly to the nature of $\emph{w}_{\pm}$ in Eq. \eqref{oppnot}, we
%define  as  \emph{geometric} the  related  energy  pumping, in  a  
%analogous  way  to   protocols  for   geometric    charge    pumping
%\cite{brouwer1998}.  Finally,  we  emphasize   that  by  breaking  the
%particle-hole  constraint $\emph{w}_{+}  \neq -  \emph{w}_{-}$, we  will
%obtain  a net  energy  exchange between  the two  drives  even in  the
%high-temperature limit of equally populated Floquet bands.

In the next subsection, we show that the energy exchanged with the slow
drive during the ramp is no longer characterized by a topological number
$\mathrm{w}$, but it is instead set by $\tilde{A}^{\rm max}$, thus by the
coefficient $\alpha$. This parameter can be easily controlled
experimentally, but the resulting energy exchange is not characterized
by topological quantization and stability. For this reason, accordingly
to the nature of $\emph{w}_{\pm}$ in Eq.~\eqref{oppnot}, we define as
\emph{geometric} the related energy pumping (see Ref. \cite{Bhandari2020} for general related effects in quantum thermal machines), in analogy with protocols
for geometric charge pumping \cite{brouwer1998}. Finally, since
$\emph{w}_{+} \neq -\emph{w}_{-}$, the energy exchanged with the slow
drive during the ramp does not vanish when both Floquet bands are equally
populated. As we show below, however, in this infinite-temperature case such energy is
entirely returned during the reset, such that no net energy is exchanged
over a full period $\tilde{T}$. For general mixed states, we observe instead a net energy pumping.

\subsection*{Geometric energy pumping}

A nontrivial  topology for the  Floquet bands of a  cyclic Hamiltonian
with  two  independent  adiabatic   drivings  manifests  itself  in  a
quantized     energy    pumping     between     these    two     modes
\cite{halperin2017}.  This phenomenon  is  analogous  to the  Thouless
charge   pumping   in   real   space   lattice   topological   systems
\cite{thouless1983, B-Simon}, see     Appendices     \ref{introtop}     and
\ref{app:Thouless}.  Similarly, nonvanishing  numbers $\emph{w}_{\pm}$ 
as in Eq. \eqref{oppnot} cause a Floquet energy pumping between the slow $\Omega$ driving mode that describes the ramp-up regime of the Raman amplitude $\tilde{A} (\Omega \, t)$ and the system, which is not quantized as the winding numbers $\emph{w}_{\pm}$ are not integer in general.

In the quasi-static approximation, $\Omega \ll \omega,\delta$, the
energy current $I_i(\phi)$ between the slow $\tilde{A}(\Omega t)$ drive and the system
initialized in the Floquet state $\ket{\Phi_i(\phi=0)}$ is given by \cite{chandran2019}
\beq \label{energycurrent}
I_i (\phi)=\Omega\,\partial_\phi \epsilon_i(\phi)  \, . 
\eeq
Therefore, the energy
exchanged with the effective $\Omega$ photons reads
\begin{equation}
\Delta E_{{\rm exc},i}\big(t\big) \equiv \Omega \int_0^{t} \mathrm{d}t' \,
\partial_\phi \epsilon_i\big(\phi(t')\big)
= \int_0^{\phi(t)} \mathrm{d}\phi' \, \partial_{\phi'} \epsilon_i(\phi') ,
\qquad \text{for } 0 \leq t \leq \tilde{T}^- .
\label{potintFl}
\end{equation}

Eq.~\eqref{potintFl} admits a decomposition that clarifies the geometric nature of the energy exchange. Writing the quasi-static Floquet states as
$\ket{\Phi_i(t,\phi)} = e^{-i\epsilon_i t/\hbar}\ket{u_i(t,\phi)}$, with $\ket{u_i (t,\phi)} $ periodic in $t$ with period $T$, the Floquet eigenvalue
equation $\left(H_{XZ} (t) - i\hbar\,\partial_t\right)\ket{u_i (t,\phi)}
= \epsilon_i (\phi) \ket{u_i (t,\phi)}$ implies \cite{Aharonov1987,Weinberg2017}
\begin{equation}
\epsilon_i(\phi) = \bar{E}_i(\phi) - \frac{\hbar\omega}{2\pi}\,\gamma_i(\phi) ,
\label{AAdecomp}
\end{equation}
with
\begin{equation}
\bar{E}_i(\phi) = \frac{1}{T}\int_0^T \mathrm{d}t\,
\bra{u_i (t,\phi)} H_{XZ}(t,\phi) \ket{u_i (t,\phi)} , \qquad
\gamma_i(\phi) = i \oint_0^T \mathrm{d}t\, \left\langle u_i (t,\phi) | \partial_t u_i (t,\phi) \right\rangle .
\label{AAdefs}
\end{equation}
Here, $\bar{E}_i (\phi)$ is the energy of the Floquet state averaged over a fast
period, while $\gamma_i (\phi)$ is the Aharonov-Anandan geometric phase acquired
along the closed loop described by the related micromotion.
Since these loops are closed in the quasi-static approximation, the variation of
$\gamma_i(\phi)$ with $\phi$ is gauge invariant and equals
the flux of the Berry curvature
\beq
B_i (t,\phi) = \partial_\phi \mathcal{A}_t^{(i)} (t,\phi) - \partial_t \mathcal{A}_{\phi}^{(i)} (t,\phi) \, ,
\eeq
with $\mathcal{A}_\mu ^{(i)} (t,\phi)= i\braket{u_i (t,\phi)|\partial_\mu u_i (t,\phi)}$, through the
cylindrical portion of the Floquet  torus swept between $0$ and $\phi$.
Eq.~\eqref{potintFl} can thus be recast as
\begin{equation}
\Delta E_{{\rm exc},i}(t) =
\Big[\bar{E}_i\big(\phi(t)\big) - \bar{E}_i(0)\Big]
- \frac{\hbar\omega}{2\pi} \int_0^{\phi(t)} \mathrm{d}\phi'
\int_0^{T} \mathrm{d}t' \, B_i(t',\phi') .
\label{geomdecomp}
\end{equation}
For a continuous evolution along a closed slow cycle, the first term
vanishes and the second one reduces to the Chern number of the occupied
band, recovering the Floquet-Thouless energy pump (see Appendix~\ref{app:Thouless} and Ref. \cite{halperin2017}). Along the open path
defined by the ramp of the sawtooth profile, instead, both terms
contribute. The second one is the genuinely geometric contribution: it is
set by the Berry curvature of the occupied band and it is opposite for the
two bands, since $B_+ (t, \phi)  = -B_- (t, \phi)$ in a two-level system. The first one is instead a
boundary term which includes, in particular, the whole effect of the
light-shift: the term $\tilde{A}(\phi)\,\mathbf{1}$ does not affect the
states $\ket{u_i (t, \phi)}$ and shifts $\bar{E}_\pm (\phi)$ by the same amount, thus fixing
the mean winding $\bar{\rm w} = \tilde{A}^{\rm max}/\hbar\omega$,
independently of the Floquet wavefunctions.

% {As discussed in Sec.~\ref{nonadiab}for the XY model, the same Berry flux also determines the energy exchanged with the fast drive.}

If the system adiabatically follows the $i$-th Floquet state, the Floquet
version of the Hellmann-Feynman theorem,
$\partial_\phi \epsilon_i (\phi) = \frac{1}{T}\int_0^T \mathrm{d}t\,
\bra{u_i (t, \phi)}\partial_\phi H_{XZ} (t , \phi) \ket{u_i (t, \phi)}$, allows us to express
Eq.~\eqref{potintFl} in terms of the evolved state:
\begin{equation}
\Delta E_{\rm exc}\big(t\big) \approx \Omega \int_0^{t} \mathrm{d}t' \,
\bra{\psi\big(t',\phi(t')\big)}
\frac{\partial H_{XZ}\big(t',\phi(t')\big)}{\partial \phi(t')}
\ket{\psi\big(t',\phi(t')\big)} ,
\qquad \text{for } 0 \leq t \leq \tilde{T}^- ,
\label{potint}
\end{equation}
and the dependence of $H_{XZ}(t)$ on $\phi(t) = \Omega\,t$ is singled out
and separated from its dependence on $\omega t$ which, instead, describes
the energy exchange with the fast $\omega$ drive.

 The  expression in  Eq. \eqref{potint}  is  part (the second term on  the right-hand side) of the total energy time-derivative
\begin{multline}
  \frac{\mathrm{d}}{\mathrm{d} t}
  \bra{\psi \big(t , \phi(t) \big)}
  H_{XZ}\big(t , \phi(t) \big) \ket{\psi \big(t , \phi(t) \big) } =  
  \bra{\psi \big(t , \phi(t) \big)} \frac{\partial}{\partial t} H_{XZ}
  \big(t , \phi(t) \big) \ket{\psi \big(t , \phi(t) \big) } \, + \\ 
  \frac{\partial \phi(t)}{\partial t} \bra{\psi \big(t , \phi(t) \big)} \frac{\partial H_{XZ} \big(t , \phi(t) \big)}{\partial \phi(t)}  \ket{\psi \big(t , \phi(t) \big) } 
	\, ,
\label{balen}
\end{multline}
amounting to the instant power exchange between the drives and the system.  The first and second terms on the right hand side describe the energy exchange with the fast and slow drive respectively, while the total contribution from the state derivatives  vanishes,
 %in the adiabatic limit,} 
 as can be checked  applying directly the Schr\"odinger equation.  Finally, an inverse derivation of 
 Eq. \eqref{potintFl} from Eq. \eqref{potint} is found in Ref. \cite{santoro2018} for topological cases, and recalled in the Appendix \ref{app:Thouless}.

From  Eq. \eqref{Hmodel_XZ},  the expression  in Eq.  \eqref{potint} can  be
recast in terms of time-dependent magnetizations
\beq
m_i (t) = \bra{\psi \big(t , \phi(t) \big)}  \sigma_i  \ket{\psi \big(t , \phi(t) \big) }
\eeq
that  are  the  typically measured  quantities (see the experiment in \cite{Bev2023, Bev2026} for ultracold atoms and the analogous study in Ref. \cite{Boyers2020} for nitrogen-vacancy centers).  The  known
contribution from the term $\tilde{A}(\Omega \, t) \, {\bf 1}$ must also be taken into account in Eq. \eqref{potint}.  
In the following, we analyze numerically the  behaviour of the two  (time-integrated)  terms  in Eq.  \eqref{balen}.

% We finally notice  that the Raman amplitude  $\frac{A(\Omega \, t)^2}{4  \Delta} $ in  Eq. \eqref{Hmodel_XY} defines  an {\it effective}
%time-dependent magnetic field with spin-independent coupling and amplitude
%\beq
%|{\bf B}_{\mathrm{eff}} (t)| = \frac{1}{g \mu_b} \, \frac{|A(\Omega \, t)|^2}{4 \Delta} \, ,
%\label{defBmt}
%\eeq
%where  $\mu_b$  is   the  Bohr  magneton  and  $g$   is  the  specific
%gyromagnetic factor of  the particles we consider  coupled to external
%radiation.  
%A close relation can
%be established with the slow  variation of the Poynting vector related
%to the fast mode in $\omega$: 
%\beq
%\frac{\mathrm{d} \langle {\bf S} \rangle (t)}{\mathrm{d} t}   = \frac{c}{\mu_0} \, \frac{1}{(g \mu_b)^2} \, \Big[ \hbar \, \frac{\omega \Omega}{2 \pi} \, \alpha \Big]^2  t \, \hat{\mathrm{S}} \, ,
%\label{Spump_mt}
%\eeq
%see more details in the Appendix~\ref{app:Poynting}.

 We finally notice  that the Raman amplitude  $\tilde{A}(\Omega \, t)$ defines  an {\it effective}
 electric field along an arbitrary direction with a time-dependent amplitude
 \beq
|{\bf E}_{\mathrm{eff}} (t)| = \frac{1}{|{\bf d}_{12} (p)|} \, \tilde{A}(\Omega \, t) \, ,
\label{defBmt}
\eeq
where 
${\bf d}_{12} (p)$ is an effective  electric-dipole moment matrix element between the states $\ket{E_1}$ and $\ket{E_2}$ (which depends on the effective polarization $p$ of ${\bf E}_{\mathrm{eff}}$).
A close relation can
be established with the slow  variation of the time-averaged Poynting vector related
to  plane-wave modes in $\omega$: 
\beq
\frac{\mathrm{d} \langle {\bf S} \rangle (t)}{\mathrm{d} t} = \frac{p}{z_0 \,  |{\bf d}_{12}(p)|^2} \, \tilde{A}(\Omega \, t) \, \frac{\mathrm{d} \tilde{A} (\Omega \, t)}{\mathrm{d} t} \, \hat{\mathrm{S}} \,  ,
\label{Spump_mt}
\eeq
where $z_0 = \sqrt{\frac{\mu_0}{\epsilon_0}}$  denotes the  vacuum impedance, $\epsilon_0$ and $\mu_0$ being the
electric and magnetic permeability of vacuum, respectively. Moreover, $p =1$ if the modes are linear-polarized (as for $H_{XZ}(t)$, the two linear modes coupling $\sigma_{x,z}$) 
and $p =2$ for circular polarization (as for $H_{XY}(t)$, this is the mode eliminated in the rotating frame, via the transformation in Eq. \eqref{vtransf2}).
See more details in the Appendix~\ref{app:Poynting}. Therefore, also
\beq
\frac{\mathrm{d} \langle {\bf S} \rangle (t)}{\mathrm{d} t}  = \frac{p}{z_0 \,  |{\bf d}_{12}(p)|^2} \,  \Big[ \hbar \, \frac{\omega \Omega}{2 \pi (1- \eta)} \, \alpha \Big]^2 \, t \, \hat{\mathrm{S}} \, , \quad \quad 0 \leq t \leq \tilde{T}^- \,  ,
\label{Spump_mt2}
\eeq
$\eta$ being defined as in Eq. \eqref{defA}.
Pumping energy  on the fast modes  in $\omega$ implies the  increase of
their average capability to transport  energy per unit of time (still intended
much larger than $T = \frac{2 \pi}{\omega}$\big). 

%Write $\rho$ in the instantaneous Floquet basis, with populations $N_\pm$ and Floquet polarization $p_F=N_+-N_-$. For an adiabatic ramp, $N_\pm$ are conserved. The coherences between the two Floquet states oscillate at the quasienergy difference, $(\epsilon_+-\epsilon_-)/\hbar$, so their contribution dephases over the ramp. These terms, and not the $\gamma$ terms, are the ones that average out. By the Floquet Hellmann–Feynman theorem, the period-averaged power is then
%
%$$\bar P_{\rm exc}=\Omega\sum_\pm N_\pm\,\partial_\phi\epsilon_\pm=\Omega\Big[\partial_\phi\tilde A+p_F\,\partial_\phi\epsilon_r\Big],\qquad \epsilon_r=\frac{\epsilon_+-\epsilon_-}{2},$$
%
%and the energy exchanged with the slow drive is
%
%$$\Delta E_{\rm exc}(\phi)=\underbrace{\tilde A(\phi)-\tilde A(0)}_{\text{light shift, state-independent}}\;+\;p_F\,\big[\epsilon_r(\phi)-\epsilon_r(0)\big].$$

\subsection*{Results for the adiabatic regime}

\begin{figure}[t]
\includegraphics[width=0.4\textwidth]{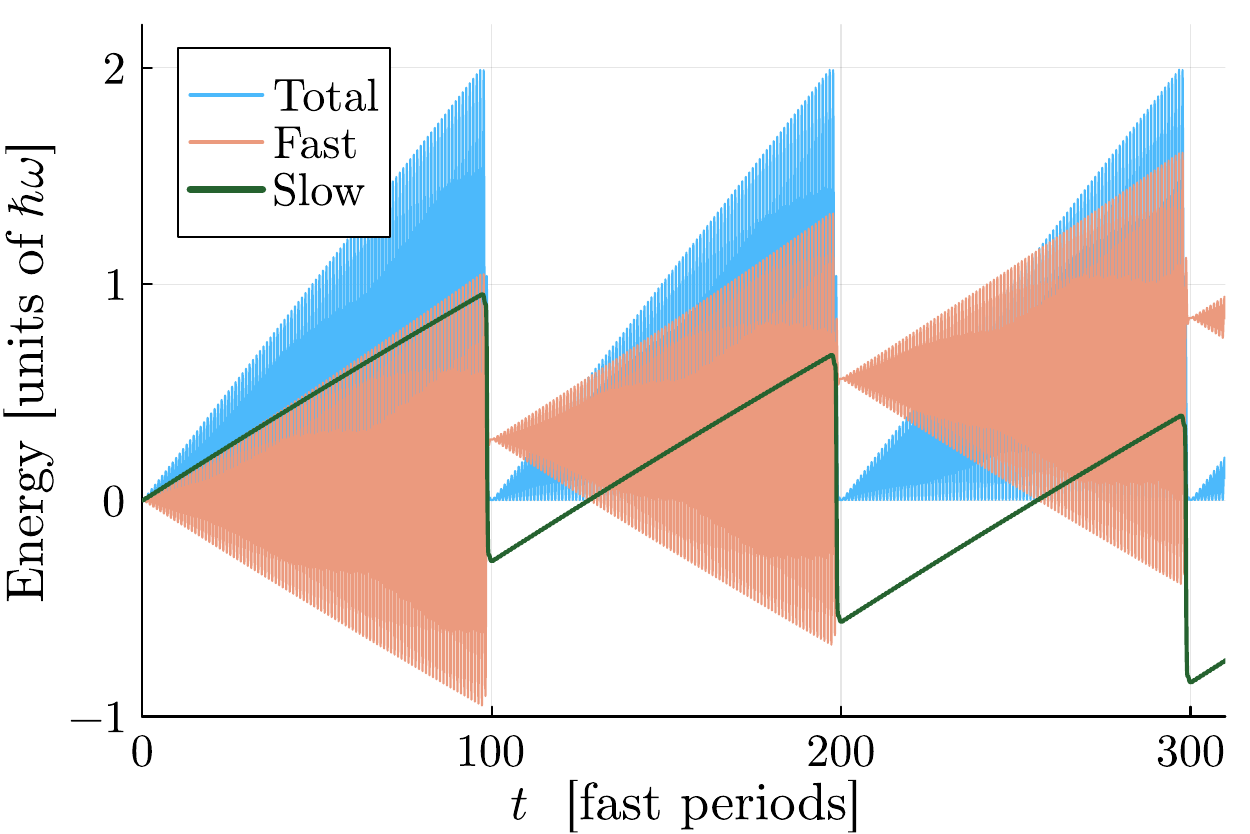}
\includegraphics[width=0.4\textwidth]{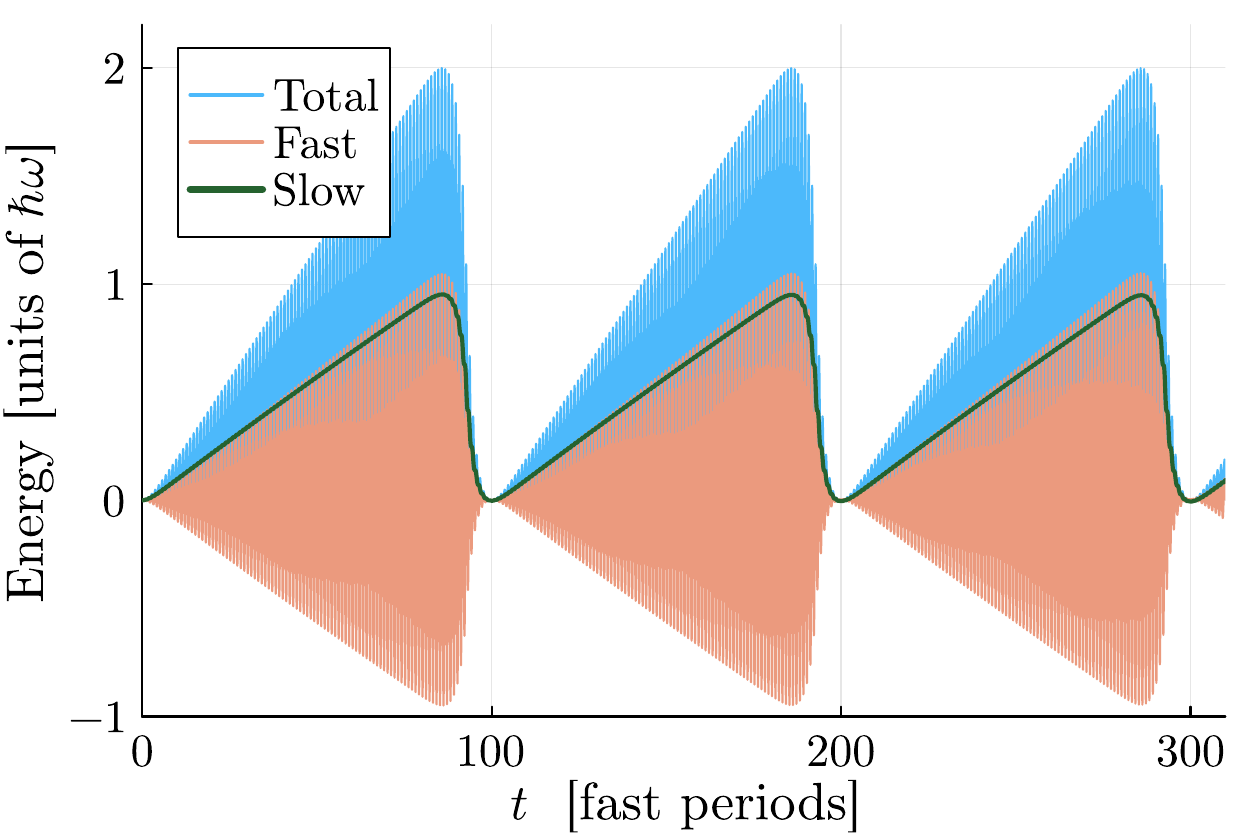}
\caption{ (\emph{left panel}) Integrated  pumped    energies     for    the   $H_{XZ} (t)$  Hamiltonian    in
  Eq.~\eqref{Hmodel_XZ}, starting from the initial state $\ket{\downarrow}$, with
  $\tilde{T} =  100 \, T$,
$\frac{\delta}{\hbar \omega} = 10.5$, $\alpha = 1$, and $\eta\approx 0.014$.
The orange line represents the time integration of the first term on the
right-hand side  in Eq.  \eqref{balen},  the green one  represents the
second term of the  same equation, and the blue line  the sum of these two contributions.  These colors will be maintained  in the following figures. (\emph{right panel}) corresponding plot for $\eta = 0.14$.}
\label{gpump}
\end{figure}

\begin{figure}[t]
 \includegraphics[width=0.35\textwidth]{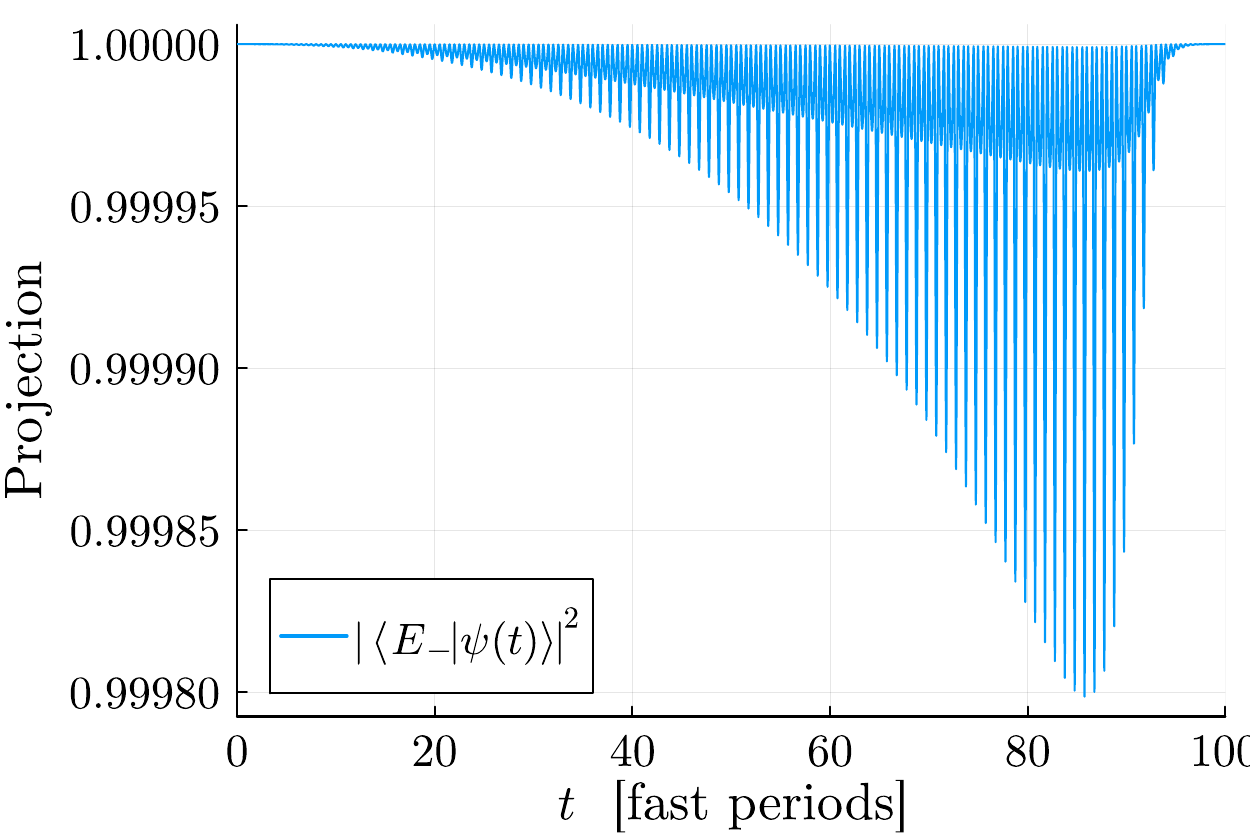}
\caption{Fidelities with the lowest instantaneous energy eigenstates during the time evolution displayed in the left panel of Fig. \ref{gpump}.}
    \label{figfid}
  \end{figure}

In the left panel of Fig. \ref{gpump},  we  plot the  time-dependent integrated  pumped
energy ("slow"  contribution) of the XZ model in Eq. \eqref{potint}  (green line) for initial state
$\ket{\psi\big(0 , \phi(0)\big)}  = \ket{\downarrow}$, $\tilde{T} =  100 \, T$,  $\alpha = 1$, $\eta = 0.014$, and 
$\frac{\delta}{\hbar  \omega}  = 10.5$.  From  the last ratio,  the time
evolution is expected to be in the  adiabatic regime for both $\omega$ and
$\Omega$: indeed,  $\delta$ roughly controls the  lowest instantaneous
gaps, both in  the energy and in the Floquet  instantaneous basis. This adiabatic condition entails that the system follows the instantaneous ground state, such that its energy equals $-\delta/2$ at each period $nT$ and the variation of its total energy vanishes stroboscopically (blue curve). 
 Adiabaticities in $\omega$ and  $\Omega$ up to $\tilde{T}^-$ are checked: the infidelity with the initial instantaneous Floquet state   
are found vanishing (within numerical errors) along an entire  cycle $[0, \tilde{T})$, while those 
with the instantaneous energy eigenstates are reported in Fig. \ref{figfid}. 
%Adiabaticities in $\omega$ and  $\Omega$ up to $\tilde{T}^-$ are checked:  in Fig. \ref{figfid}, 
%reporting the fidelities with the instantaneous Floquet states and energy eigenstates, for the time
%evolution along a  cycle $[0, \tilde{T})$.
Experimentally, the preparation of the initial state  is simplified by the fact that the amplitude $\tilde{A}(\Omega \, t)$ increases smoothly from zero. Therefore, it is sufficient to set 
the initial system in a specific populated spin state, to assure almost perfect overlap with a Floquet band at the initial time \cite{santoro2018}.
Finally, in the left panel of Fig. \ref{gpump} we also display the the "fast" contribution from the first term on the right-hand side of Eq. \eqref{balen} (orange line). Although we set $\omega = 100 \, \Omega$, our results are expected to be stable also out of the commensurable regimes \cite{halperin2017}.

The slow contribution of the pumped energy in Eq. \eqref{balen} for $t<\tilde{T}^-$ in this adiabatic regime corresponds to an averaged pumped power approaching:
\beq
\PP \big(\tilde{T}^- \big) = \alpha \, \hbar \frac{\Omega \, \omega}{2 \pi} \, .
\label{Pfin}
\eeq 
%{\color{blue} which corresponds to the pumped power in the full adiabatic limit ($\omega,\Omega \ll \delta/\hbar$) (see Appendix~\ref{app:Thouless} for the topological cases with 
%quantized values of $\alpha$). } \michele{(Non sono molto d'accordo perchè in Eq. \eqref{Pfin} il contributo è dato dal primo termine di Eq. \eqref{geomdecomp}, mentre nel caso topologico tutto è determinato dal secondo termine. Non so se esiste una trasformazione di gauge dipendente dal tempo che mischia le due cose. In realtà però ${B}$ sarebbe gauge-indipendente a meno di singolarità, quindi potrebbe non esistere. In conclusione, cancellerei proprio quest'ultima frase.}
We stress that  the integrated
pumped  energy $\Delta E_{\rm exc} (\tilde{T}^-)$ is no longer related to band topology, given the discontinuity of the parameter $\tilde{A} (\Omega t)$,  and can  assume also  non-quantized
values.  For this  reason,  we call  the resulting pumping \textit{ geometric} and not \textit{topological}. 

The fact that in general the system does not evolve back to the initial state after a full $\tilde{T}$-cycle is caused by 
the diabaticities along the ramp down between $\tilde{T}^-$ and $\tilde{T}$.  This will be justified more rigorously at the end of
the next section for the similar case of the $H_{XY}(t)$ Hamiltonian.  A  general  discussion  of  the time-evolution  in  the  instantaneous
Floquet basis is also reported in Appendix~\ref{app:floq:basis}.
 The perfectly cyclic time evolution, however, is recovered when  the full evolution of $\tilde{A}(\Omega t)$ is adiabatic also between $\tilde{T}^-$ and $\tilde{T}$. For winding numbers $w_i\neq 0$, this would correspond to a topological Thouless pumping.  In this case one could consider the fast oscillation in $\omega$   as   the   equivalent   of  the   real-space   lattice   in Ref.~\cite{thouless1983}, and the slow oscillation in $\phi(t)$ as the modulation of this lattice. In this fully adiabatic situation, the periodicity in $\phi$ of the Floquet eigenstates would guarantee that the system is not affected by a net energy transfer over a period $\tilde{T}$ such that the energy pumping between each of the two drives and the system compensate. More quantitative details are given in Eq. \eqref{bal0} of Appendix \ref{app:Thouless}.

The fully adiabatic scenario is displayed in the right panel of Fig. \ref{gpump} where a  large enough  value of  $\eta$ is assumed. The XZ model is characterized by a trivial topology of the Floquet bands in this limit, therefore both the green and the orange curves vanish at integer periods $n\tilde{T}$. 

%\michele{(Da rimuovere) \sout{The perfect adiabatic ciclicity imposes the constraint}
%\beq
%\int_0^{\tilde{T}} \mathrm{d} t^{\prime} \,  \frac{\mathrm{d}}{\mathrm{d} t^{\prime}}\bra{\psi \big(t^{\prime} , \phi(t^{\prime}) \big)} H_{XZ}  \big(t^{\prime}, \phi(t^{\prime}) \big) \ket{\psi \big(t^{\prime} , \phi(t^{\prime}) \big) } = 0 \, ,
%\label{bal0_mt}
%\eeq
%\sout{stating that the net  energy exchanged in total after a $\tilde{T}$-cycle by the  two modes must vanishes (see Appendix \ref{app:Thouless}).
%We observe indeed that the pumped energy from the slow mode (green curve) in the right panel returns to zero at each $\tilde{T}$-cycle, and also the red and blue lines follow the same behaviour. }}

\begin{figure}[h!]
\includegraphics[width=0.4\textwidth]{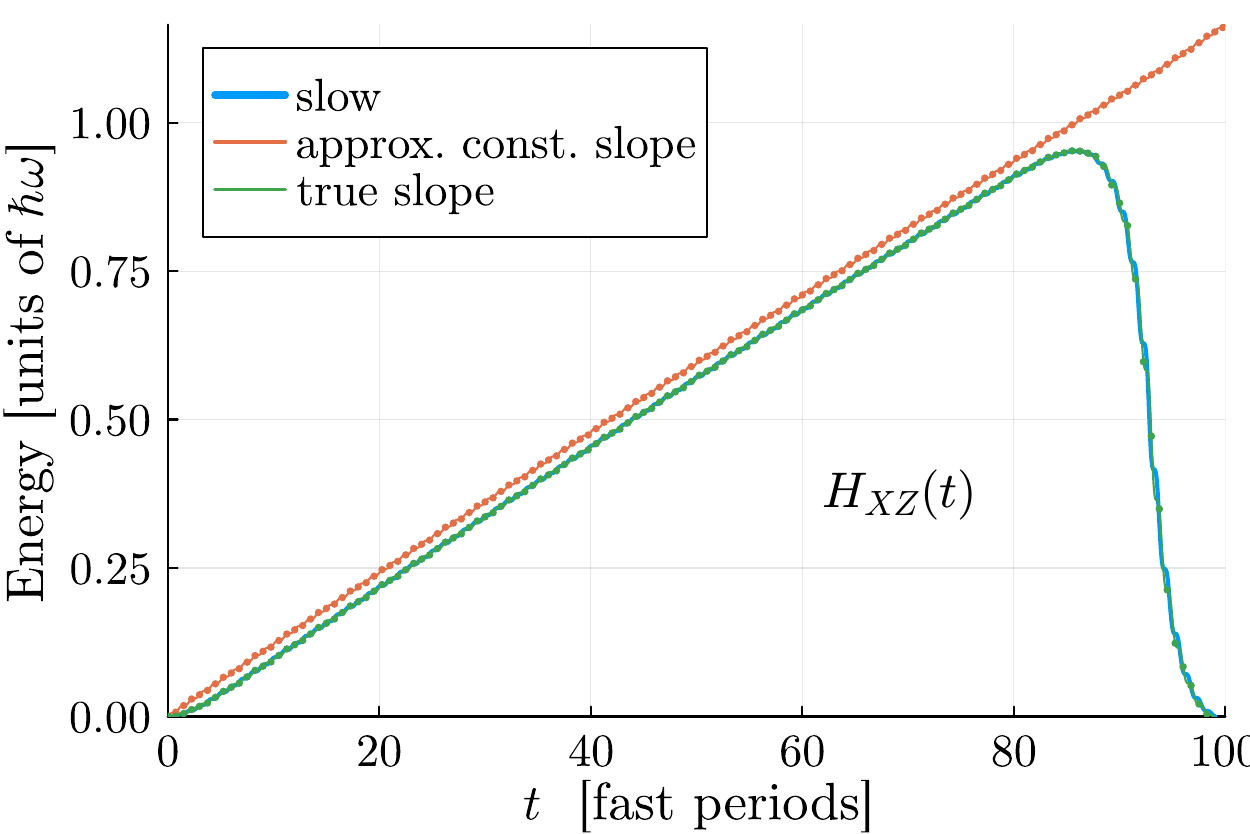}
\includegraphics[width=0.4\textwidth]{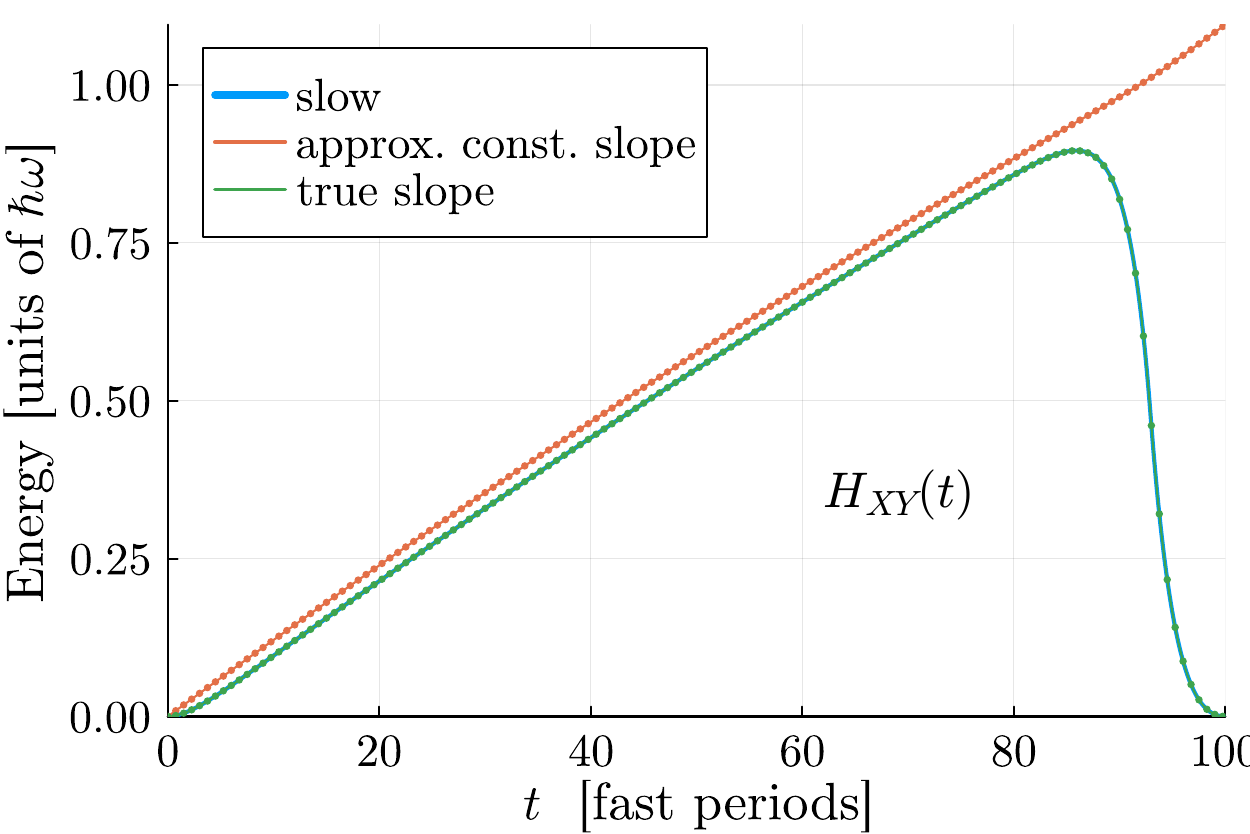}
\caption{{\color{black} (\emph{left panel}) Integrated slow contribution of the pumped energy for the $H_{XZ} (t)$ Hamiltonian  in
  Eq.~\eqref{Hmodel_XZ}, with  initial state  $ \ket{\downarrow}$,   $\tilde{T} =  100 \, T$, $\frac{\delta}{\hbar \omega} = 10.5$, $\alpha = 1$ and $\eta=0.14$. The orange line reproduces Eq. \eqref{eq:U:XZ:Pow:slow:fin_MT} for a linear ramp-up of $\tilde{A}(\Omega t)$, as in Eq. \eqref{defA}. The coinciding blue and green lines respectively represent the numerical data and the adiabatic limit in Eq. \eqref{eq:U:XZ:Pow:slow:fin_MT} obtained from the sawtooth function in Fig. \ref{sweep}. The evident and expected mismatch
close to $t = \tilde{T}$ is due to the loss of adiabaticity in the ramp down phase, the discrepancy between the orange curve and the others at $t<\tilde{T}^-$ is caused instead by the slightly not linear behavior of $\tilde{A}(\Omega t)$ around $t = 0$ (see App. \ref{app:sawtooth}). 
(\emph{right panel}) Analogous plots for the $H_{XY} (t)$ Hamiltonian in Eq.~\eqref{Hmodel_XY}. The orange and green lines are obtained based on the results in Section \ref{nonadiab}.}}
\label{compar}
\end{figure}

Precise expressions for the slow and fast contributions of the pumped power up to $\tilde{T}^-$ can be obtained in the adiabatic limit $\Omega \ll\omega \ll \frac{\delta}{\hbar}$,  where we can assume that the system remains in the instantaneous ground state at any time
(see details in the Appendix \ref{derivpump}):
\begin{subequations}
  \begin{align}
    \label{eq:U:XZ:Pow:fast:fin_MT}
    \langle  \partial_t H_{XZ} (t) \rangle
    &=       -\omega\tilde{A}(\phi) \sin (\theta(t) + \omega t) \, ,\\
    \label{eq:U:XZ:Pow:slow:fin_MT}
\Omega \,     \langle\partial_\phi H_{XZ} (t)\rangle
    &= \Omega \,  \frac{d\,\tilde{A}(\phi)}{d\phi}
      \left[  1 + \cos(\theta (t) +\omega t) \right] \, ,
  \end{align}
\end{subequations}
where again $\phi = \phi (t) = \Omega \, t$, and
\beq
 \tan \theta (t) =\frac{\tilde{A} (\phi) \sin\omega t}{\delta/2 +\tilde{A}(\phi)\cos\omega t} \, .
\eeq	
These expressions are probed against the numerical results (blue line) in the left panel of Fig. \ref{compar}, where we considered both the profile $\tilde{A}(\Omega t)$ displayed in Fig. \ref{sweep} (see App. \ref{app:sawtooth}) for $\eta=0.14$ (green line) and its linear approximation in Eq. \eqref{defA} (orange line).
An excellent agreement is observed, due to the deep adiabatic regime with $ \delta = 10.5 \hbar \omega$. Such agreement worsens for smaller values of $\hbar \omega / \delta$.

\begin{figure}[h]
  \centering
  \begin{minipage}[b]{0.32\textwidth}
    \centering
    \includegraphics[width=\textwidth]{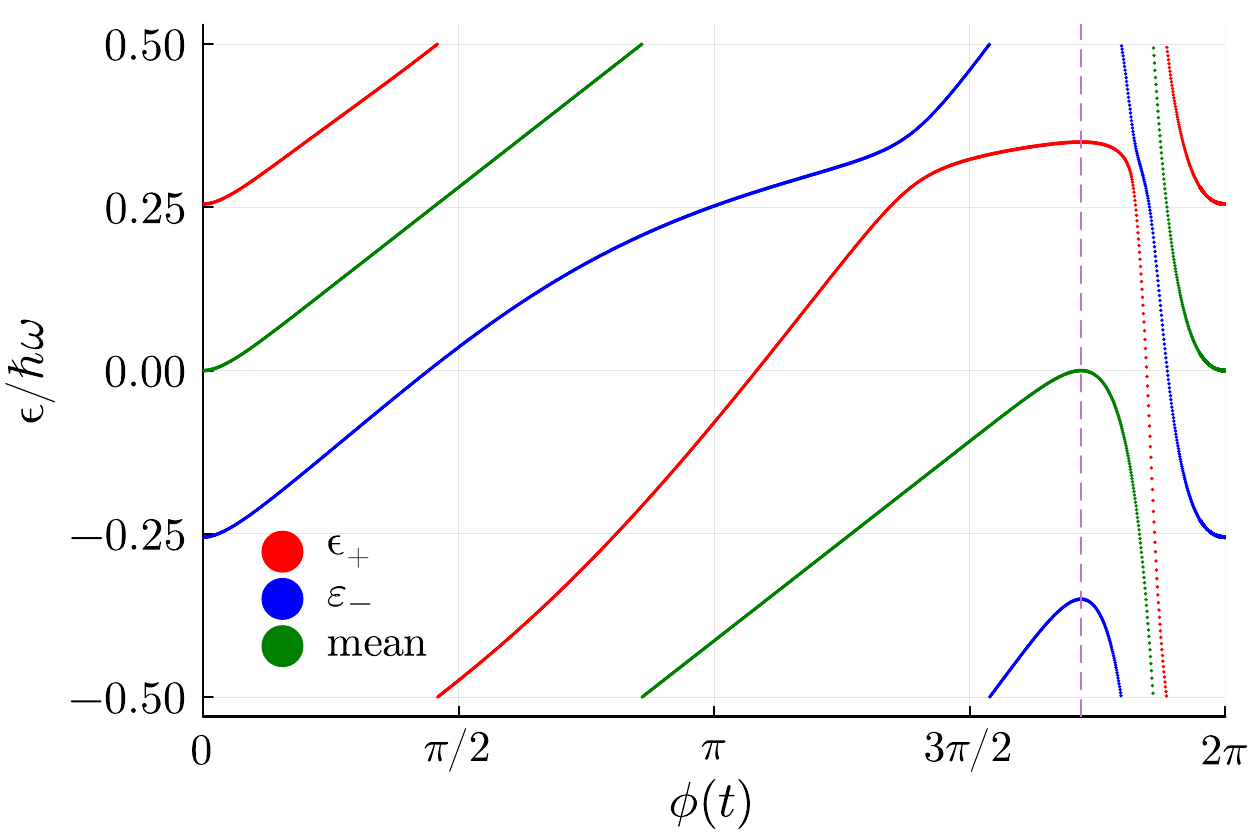}\\
    {\small Floquet bands}
  \end{minipage}\hfill
  \begin{minipage}[b]{0.32\textwidth}
    \centering
    \includegraphics[width=\textwidth]{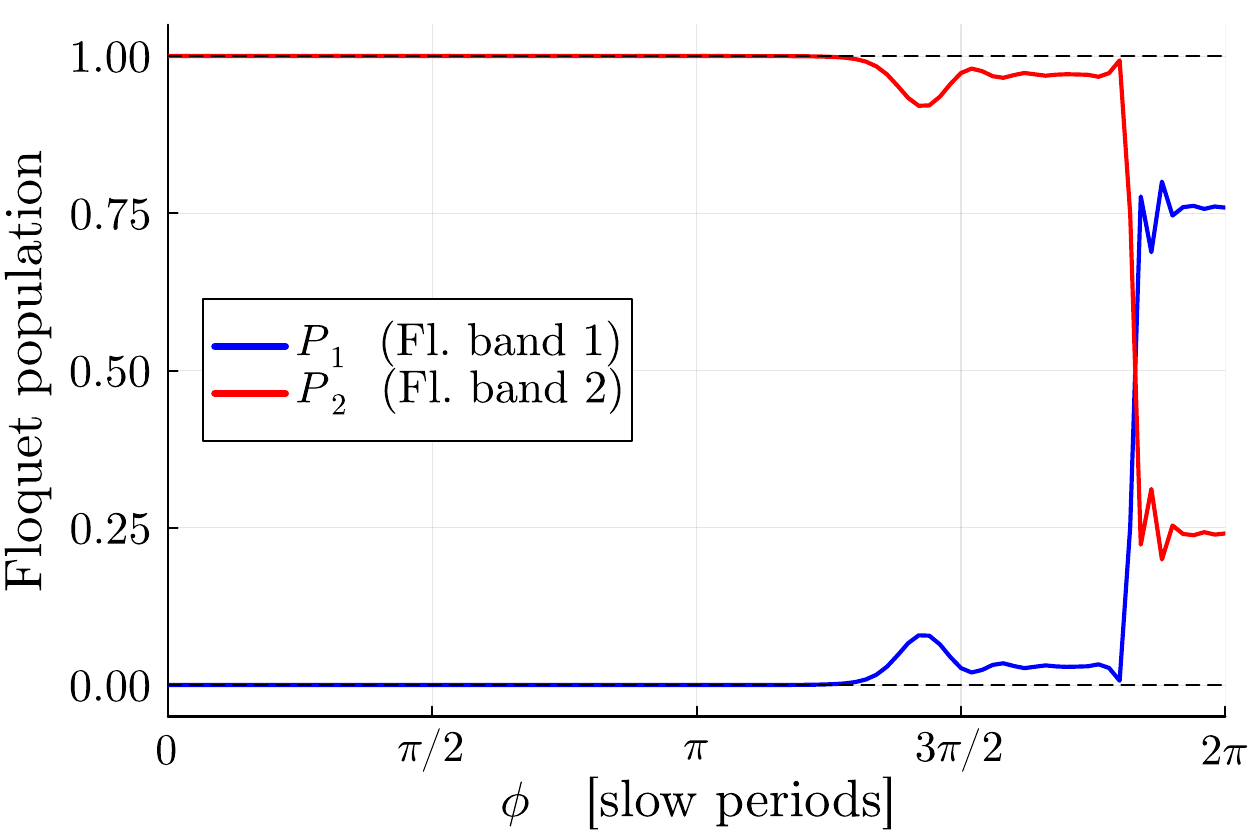}\\
    {\small Fidelities}
  \end{minipage}\hfill
  \begin{minipage}[b]{0.32\textwidth}
    \centering
    \includegraphics[width=\textwidth]{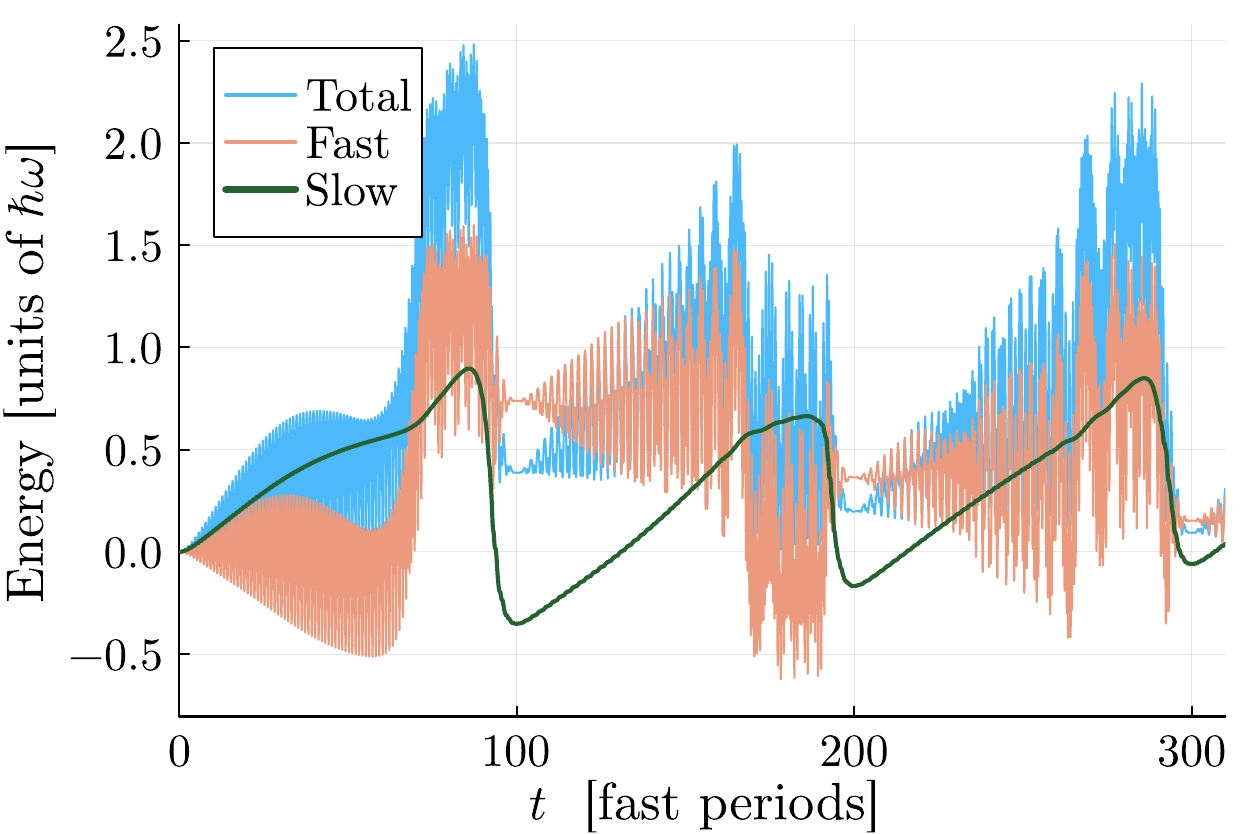}\\
    {\small Energies}
  \end{minipage}
		
    \caption{(\emph{left panel}) Floquet bands for  $H_{XZ} (t)$ Hamiltonian  in Eq.~\eqref{Hmodel_XZ}, with
      $\frac{\delta}{\hbar  \omega}   =  0.51$, $\alpha   =  1$ and $\eta=$0.014.  The vertical dotted lines are located at  $\phi = (1-\eta) \, 2 \pi$, where the maximum of the average occurs.
      (\emph{central panel}) Fidelity of the evolved state from $\ket{\downarrow}$  with   the  instantaneous  Floquet
      eigenstates, along the time evolution on a cycle $[0, \tilde{T})$, $\tilde{T} = 100 \, T$. 
      Notice the avoided crossing before $\phi = 3\pi/2$
       and the associated loss of adiabaticity.
      (\emph{right panel}) Corresponding integrated pumped energies.}
    \label{gpump2}
\end{figure}

\subsection*{Non-adiabatic regime in $\omega$}

When the ratio $\hbar \omega/\delta$ approaches 1, the adiabaticity of the fast $\omega$ modulation is lost, and
deviations from Eq. \eqref{Pfin} are  observed, with a possible dependence
on the initial state $\ket{\psi\big(0 , \phi(0)\big)}$.  For instance,
the linear behavior of the integrated power of the slow modes for $t<\tilde{T}^-$ in Fig.  \ref{gpump} (green curve) is deformed to more general winding functions.
There are two main effects of non-adiabaticities in the pumped energy that are clearly visible when observing the third panel of \ref{gpump2} (green curve), focusing on the first $\tilde{T}$ period. First of all, when $\hbar\omega$ approaches $\delta$, the eigenenergies $\epsilon_i(\phi)$ become progressively less linear, as clearly visible by comparing the blue and red curves of the left panel of Fig. \ref{gpump2} with the corresponding curves in the adiabatic regime, displayed in the left panel of Fig. \ref{fig3}. This implies that the derivatives $\partial_\phi \epsilon_i (\phi)$ in Eq. \eqref{potintFl} are no longer constant, such that the resulting integrated energy is no longer linear. This is indeed visible at intermediate times ($t \approx 50 \, T$) in the integrated power $\Delta E_{\rm exc}$ illustrated in the right panel of Fig. \ref{gpump2} (green curve) and will be discussed in more detail for the XY model in the following section. The second aspect is related to the transitions between the Floquet eigenstates: from their population during the time evolution (central panel), we observe that sizeable transitions between the two Floquet eigenstates occur when approaching the minimal gap between the Floquet quasienergies, at approximately $\phi\sim 4\pi/3$ (red and blue curves in the left panel). In particular, we observe that this minimal gap is of order $\Delta \epsilon \sim 0.05 \hbar\omega = 5 \hbar \Omega$, such that even the adiabaticity of the slow modes becomes compromised, thus enabling inter-Floquet-bands transitions. This, in turn, translates into a clear change in the trend of the integrated power of the slow modes in the right panel at around $t\sim 70 T$.
%\michele{(Stime da migliorare se facciamo uno zoom del terzo pannello)}

So far we have considered the non-adiabatic time evolution for $t<\tilde{T}^-$. When considering the following evolution,  the adiabaticity condition is further
violated during the steep suppression  (at $\eta \to 0$) of $\tilde{A} (\Omega \, t ) $ in the short interval
$\tilde{T}^- < t <  \tilde{T}$.  As commented in the previous subsections, such a violation implies that  the wavefunction of the system is not periodic in $\tilde{T}$ and causes the lack of periodicity of the pumped power in $\tilde{T}$. This also reflects  that the   Floquet  eigenstates  associated  with  the
$\tilde{T}$ time-periodic evolution $U(\tilde{T})$ do not coincide with the eigenstates
of $H_{XZ} \big(t,  \phi(t) \big) $ at $t=0$. As  a result, the pumped
energy acquires  a different  form in  each $\tilde{T}$  period (compare the green
curves in Figs. \ref{gpump} and \ref{gpump2}). More details will emerge in the next section.

%\michele{(Commento generale: secondo me qui sarebbe bello far vedere cosa succede quando abbiamo una miscela statistica dei due stati iniziali, e vedere se il pumping risultante a T infinita è regolare per via della curva verde media. Non ricordo cosa avevamo concluso, ma credo che la cosa dovrebbe essere così per via della media delle due equazioni \eqref{potint}. A questo riguardo, per ora ho commentato il paragrafo di Luca qui sotto, che potrebbe essere ripristinato ed esteso avendo i dati.)}

%However, a  clear pumping
%effect  is   always  observed.   As  described   above,  the  obtained
%qualitative robustness of  the pumping is a direct  consequence of the
%structure of the Floquet bands, and  in particular of the violation of
%Eq.   \eqref{relwind} by the Hamiltonian  term
%$\tilde{A} (\Omega \, t) \, \bf{1}$ in Eq. \eqref{Hmodel_XZ}.

%{\color{red} Sottosezione a sé ?}\\

 \subsection*{Evolution from an initial mixed state and infinite temperature limit}

 So far, we considered time evolutions from initial pure states. However, it is worth focusing also on 
initial mixed states, for instance due to temperature. Therefore we assume a generic initial density matrix $\rho(t=0) \equiv \rho_0$. 
When considering the adiabaticity condition for slow modes $\hbar \Omega \ll \left|\epsilon_+ - \epsilon_-\right|$, the density matrix in the basis of the Floquet eigenstates $\ket{\Phi_i(\phi)}$ is characterized by populations that remain unchanged, and, for thermal states, we have $\rho(\phi)=\rho_0$ for $t<\tilde{T}^-$.

%Therefore, we assume a generic initial density matrix $\rho(t=0) \equiv \rho_0$.

% For any $t \leq \tilde{T}$ we have:
% \beq
% \rho(t) = U(t) \, \rho_0  \, U(t)^{-1} \equiv \frac{1}{2} \big( {\bf 1} + \vec{m} (t) \cdot \vec{\sigma} \big) \, ,
% \label{evun}
% \eeq
% where
% \beq  
% U(t)   =  \mathcal{T}
% e^{-\frac{i}{\hbar}       \int_0^{t}       \mathrm{d}       t^{\prime}
%   H_{XZ}(t^{\prime})} \, 
% \label{evogen}
% \eeq
% in the case of the XZ model.

In order to evaluate the power exchanged with the slow drive, we introduce the related energy current operator. By averaging over a fast period $T$, the contributions of its off diagonal terms average to zero; therefore, we will neglect them. Its diagonal terms are given by Eq. \eqref{energycurrent}:
\begin{equation}
I(\phi) = \Omega \begin{pmatrix} \partial_\phi \epsilon_+(\phi) & 0 \\ 0 & \partial_\phi \epsilon_-(\phi) \end{pmatrix} = \Omega\frac{d\tilde{A}(\phi(t))}{d\phi (t)} {\bf 1} + \Omega \,\partial_\phi \epsilon_r(\phi) \,  \tau_z\,,
\end{equation}
where, in the second equality, we separated the light shift contribution, which is equal for both Floquet eigenstates, and the relative contribution given by $\epsilon_r \equiv \left(\epsilon_+ -\epsilon_-\right)/2$. The Pauli matrix $\tau_z$ refers to the Floquet eigenbasis. By defining the Floquet polarization $p_F=\mathrm{Tr}\left[\rho_0 \tau_z\right]$, and considering the linear ramp up in Eq. \eqref{defA}, we obtain the following expression for the exchanged power with the slow modes:
\begin{equation} \label{PPmixed}
\PP(\phi) = \alpha\,\frac{\hbar\omega\Omega}{2\pi}
 + p_F\, \Omega \, \partial_\phi \epsilon_r(\phi) \,, \quad \text{for } 0 \le t < \tilde{T}^-\,.
\end{equation}
Therefore, the related integrated energy results:
\begin{equation} \label{DeltaEmixed}
\Delta E_{\rm exc} (\phi) = \tilde{A}(\phi) - \tilde{A}(0) + p_F \left[\epsilon_r(\phi) -\epsilon_r(0) \right]\,,
\end{equation}
which generalizes Eq. \eqref{potintFl}.
%
% The instantaneous power exchanged with the slow modes is thus given by:
% \beq
% \PP(t) = \Omega\,\mathrm{Tr}\Big[\rho(t)\,
% \frac{\partial H_{XZ}\big(t,\phi(t)\big)}{\partial\phi(t)}\Big]
% = \Omega\,\frac{d\tilde{A}(\phi(t))}{d\phi (t)} \left[1 + m_x(t)\sin\omega t + m_z(t)\cos\omega t \right].
% \label{pumpmat}
% \eeq
%
%Therefore, due to $\gamma_0(t)$, by integrating the last expression on a $\tilde{T}$ period, we find the general result
%\beq
%\Delta E_{\rm exc}(\tilde{T}) \neq 0\,.
%\eeq
%The pumped energy after a $\tilde{T}$-period is not vanishing for generic initial states.
%
 Equivalently, in the spin basis $\{ \ket{\uparrow}, \ket{\downarrow} \}$ the evolved density matrix reads
\beq
\rho(t) = U(t) \, \rho_0  \, U(t)^{-1} \equiv \frac{1}{2} \big( {\bf 1} + \vec{m} (t) \cdot \vec{\sigma} \big) \, ,
\label{evun}
\eeq
so that
\beq
\PP(t) = \Omega\,\mathrm{Tr}\Big[\rho(t)\,
\frac{\partial H_{XZ}\big(t,\phi(t)\big)}{\partial\phi(t)}\Big]
= \Omega\,\frac{d\tilde{A}(\phi(t))}{d\phi (t)} \left[1 + m_x(t)\sin\omega t + m_z(t)\cos\omega t \right]\, .
\label{pumpmat}
\eeq

In the infinite temperature limit, the Floquet eigenstates are equally populated, then $p_F=0$ and $\vec{m} (t)=0$. Therefore, only the first terms in Eqs. \eqref{PPmixed} and \eqref{DeltaEmixed} contribute, as well as the first one on the right-hand side of Eq. \eqref{pumpmat}. Hence we find
\beq
\PP(t) 
%= \Omega\,\mathrm{Tr}\Big[\rho(t)\, \frac{\partial H_{XZ}\big(t,\phi(t)\big)}{\partial\phi(t)}\Big]
= \Omega\,\frac{d\tilde{A}(\phi(t))}{d\phi (t)}
= \alpha\,\frac{\hbar\omega\Omega}{2\pi}
\quad \text{for } 0 \le t < \tilde{T}^- \, .
\label{Pinf}
\eeq
Furthermore, since the density matrix is proportional to the identity, it commutes with any Hamiltonian, and is thus left invariant by the time evolution, independently of the specific profile of
$\tilde{A}(\Omega t)$ and the adiabaticity of the evolution, including its evolution during the diabatic downward reset. The energy exchanged with the slow drive is thus
$\Delta E_{\rm exc}(t) = \tilde{A}(\Omega t) - \tilde{A}(0)$, which grows
linearly during the ramp, reaching
$\Delta E_{\rm exc}(\tilde{T}^-) = \tilde{A}^{\rm max} \approx \alpha\hbar\omega$,
and returning exactly to zero at $t = \tilde{T}$, for any value of $\eta$. 

Therefore, in the infinite temperature limit the energy absorbed from the slow drive during
the ramp is entirely released during the ramp-down regime, and the atoms do not mediate any net energy transfer between the two drives on a period $\tilde{T}$. By linearity,
this result coincides with the average pumped energy obtained during the evolutions starting from the orthogonal states
$\ket{\Up}$ and $\ket{\Dn}$; it is thus dictated by the average of their quasienergies (see, for instance, the green curves in Fig. \ref{fig3} and the left panel of Fig. \ref{gpump2}).

For generic states, instead, due to the diabatic evolution during the downward reset of the Raman amplitude, the state at $t=\tilde{T}$ does not match the initial density matrix $\rho_0$, and the total energy exchange during a full cycle is determined by $p_F(\tilde{T})$. %{\color{blue} if $\tilde{T}$ is still a multiple integer of $T$}. \michele{(Secondo me non è necessario perchè per $t=n\tilde{T}$ $\tilde{A}$ è nullo...)}

 Finally, we mention that the time evolution we considered is unitary. One could consider instead a non-unitary evolution, as in the presence of decoherence (dephasing and relaxation), ruled for instance by a Lindblad evolution. In case of a non-unitary trace preserving Lindbladian evolution,  trace conservation holds,  leading to an evolved density matrix $\rho (t)$ where also its diagonal populations may evolve; the exchanged power with the slow modes becomes $\PP(\phi)= \mathrm{Tr}\left[\rho(\phi)I(\phi) \right]$ and Eq. \eqref{Pinf} remains valid. In the presence of leakage or atom losses, instead, the evolution of the density matrix is more general and the dynamics must be addressed accordingly.

\section{Beyond adiabaticity in $\omega$: the XY model}
\label{nonadiab}

The study of the dynamics of the $H_{XY} (t)$ Hamiltonian in Eq.~\eqref{Hmodel_XY} is 
simplified by the possibility  of recasting it into
a   single-frequency    Hamiltonian   via    the   unitary    mapping   in
Eq.~\eqref{vtransf2}  onto  a rotating  frame.   This  also allows us  to
derive, even analytically, the behavior of the pumped energies beyond
the   linear   approximation   encoded  in   Eq.~\eqref{Pfin},   where
adiabaticity with respect to both the timescales $T$ and $\tilde{T}$ is required.  In  the rotating
frame, the  pumping can be  interpreted as an energy  exchange between
the  Hamiltonian in  Eq.~\eqref{Hconst} and a generic external
environment.

The  pumped energy  can be  estimated within  the first  period $\tilde{T}$  by
considering that, in  the slow-ramping regime,  i.e., for  $t < \tilde{T}^-$,  the rotated
Hamiltonian is approximated as 
\beq
\bar{H}^{\prime}_{XY}(t) = (\beta t - \frac{\hbar\omega}{2}) \mathbf{1}
+ \beta t \, \sigma_x
+ \frac{\delta^{\prime}}{2} \, \sigma_z \, ,
\label{Hconst2}
\eeq
with $\beta = 
\PP\big(\tilde{T}^- \big) = \alpha  \frac{\hbar \omega \Omega}{2 \pi}$
(cfr. Eq.~\eqref{Pfin}).
For $\delta > 0$, the instantaneous eigenstates of $H'_{XY}(t)$ are 
\begin{align}
&\ket{\Psi_E(t)} = \cos\left[ \theta(t)/2\right] \ket{\Up} + \sin\left[ \theta(t)/2\right] \ket{\Dn}\,, \label{psiE}\\
&\ket{\Psi_G(t)}
 = -\sin \left[ \theta(t)/2\right]\ket{\Up} + \cos\left[ \theta(t)/2\right] \ket{\Dn}\,, \label{psiG}
\end{align}
with 
\begin{equation}
\theta(t) = \arctan\left(\frac{\beta t}{\delta^{\prime}/2} \right)\,.
\end{equation}
Notice  that,  due to  the form of the  transformation in  Eq. \eqref{vtransf2},  the
instantaneous eigenstates  of $H_{XY}  (t )$ in  Eq. \eqref{Hmodel_XY}
and of $H^{\prime}_{XY}(t)$ in Eq. \eqref{Hconst} coincide at $t = 0$.  

\begin{figure}[htb]
    \centering
    \begin{minipage}[b]{0.3\textwidth}
      \includegraphics[width=\textwidth]{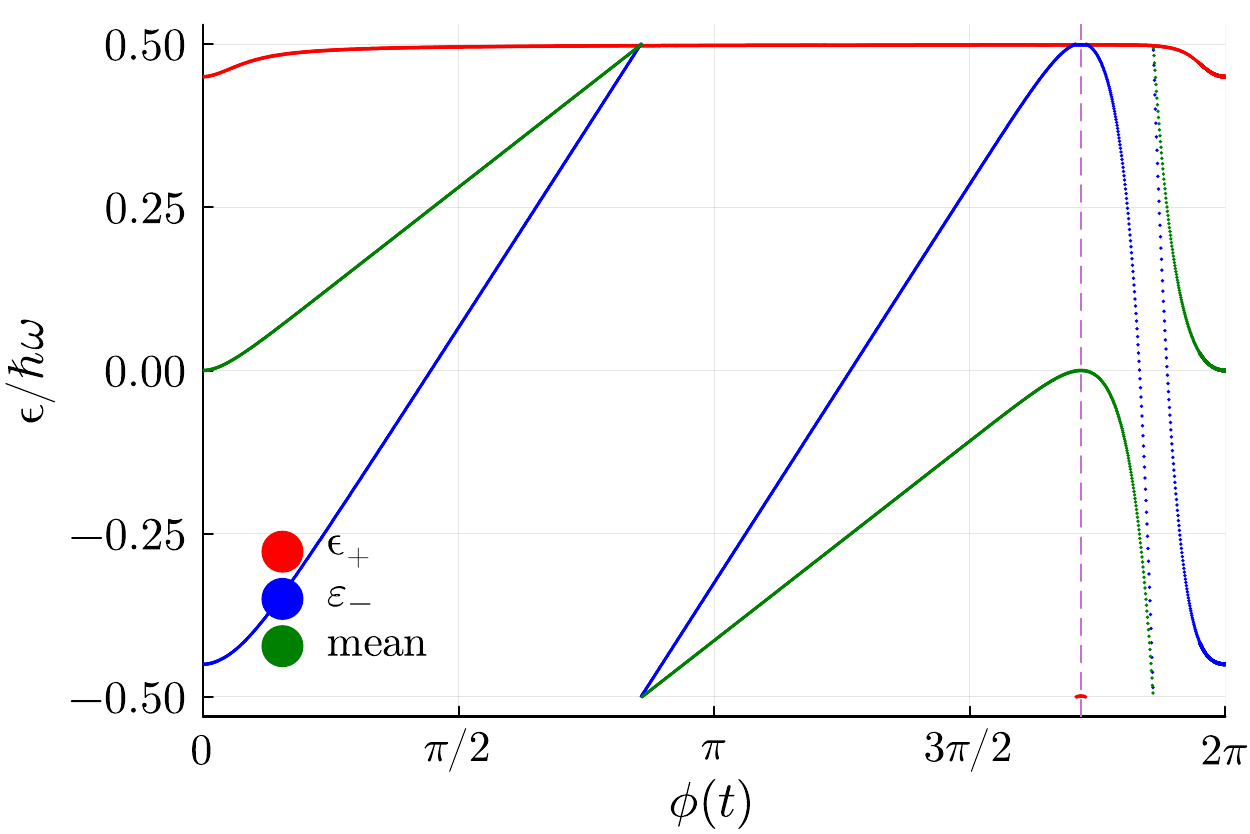}
      {\small Floquet bands}
 %     \label{gpump4:sub1}
    \end{minipage}
    \hfill
    \begin{minipage}[b]{0.3\textwidth}
      \includegraphics[width=\textwidth]{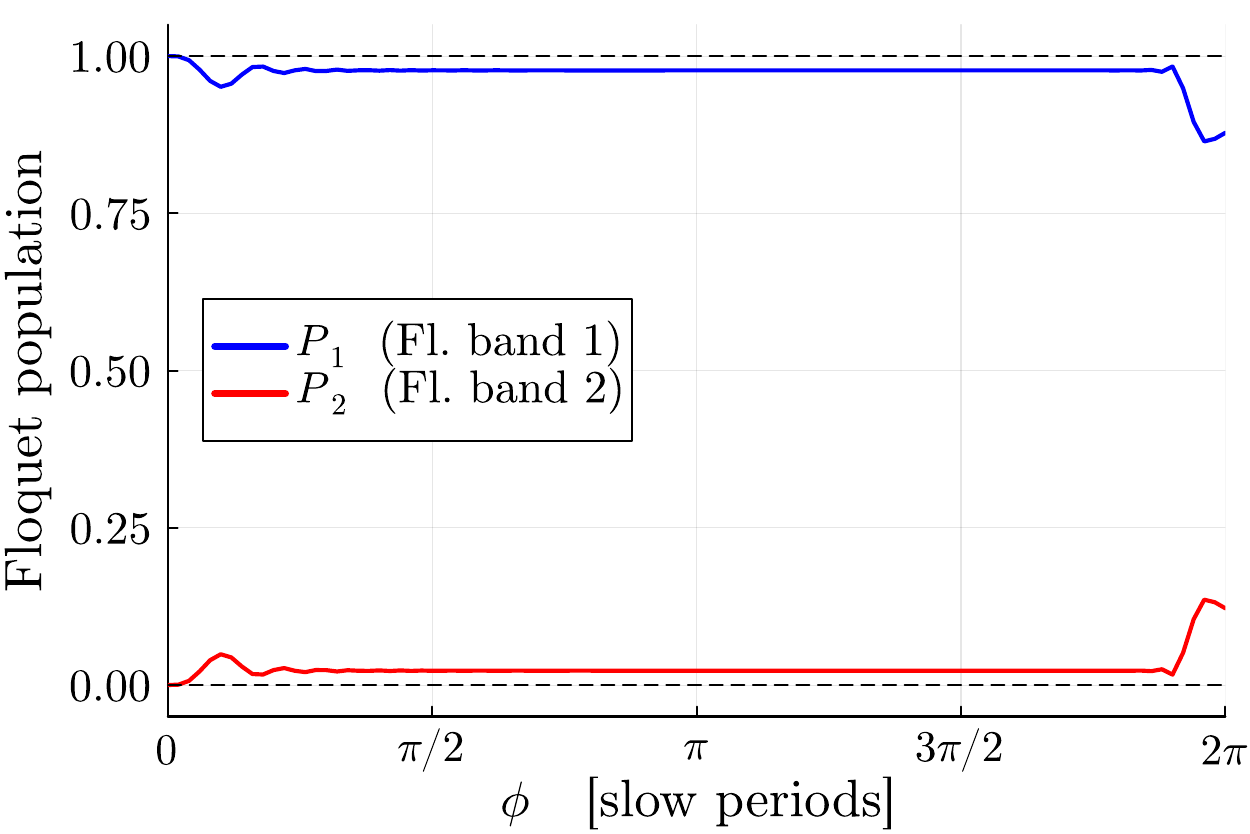}
      {\small Fidelities}
  %    \label{gpump4:sub2}
    \end{minipage}
    \hfill
    \begin{minipage}[b]{0.35\textwidth}
      \includegraphics[width=\textwidth]{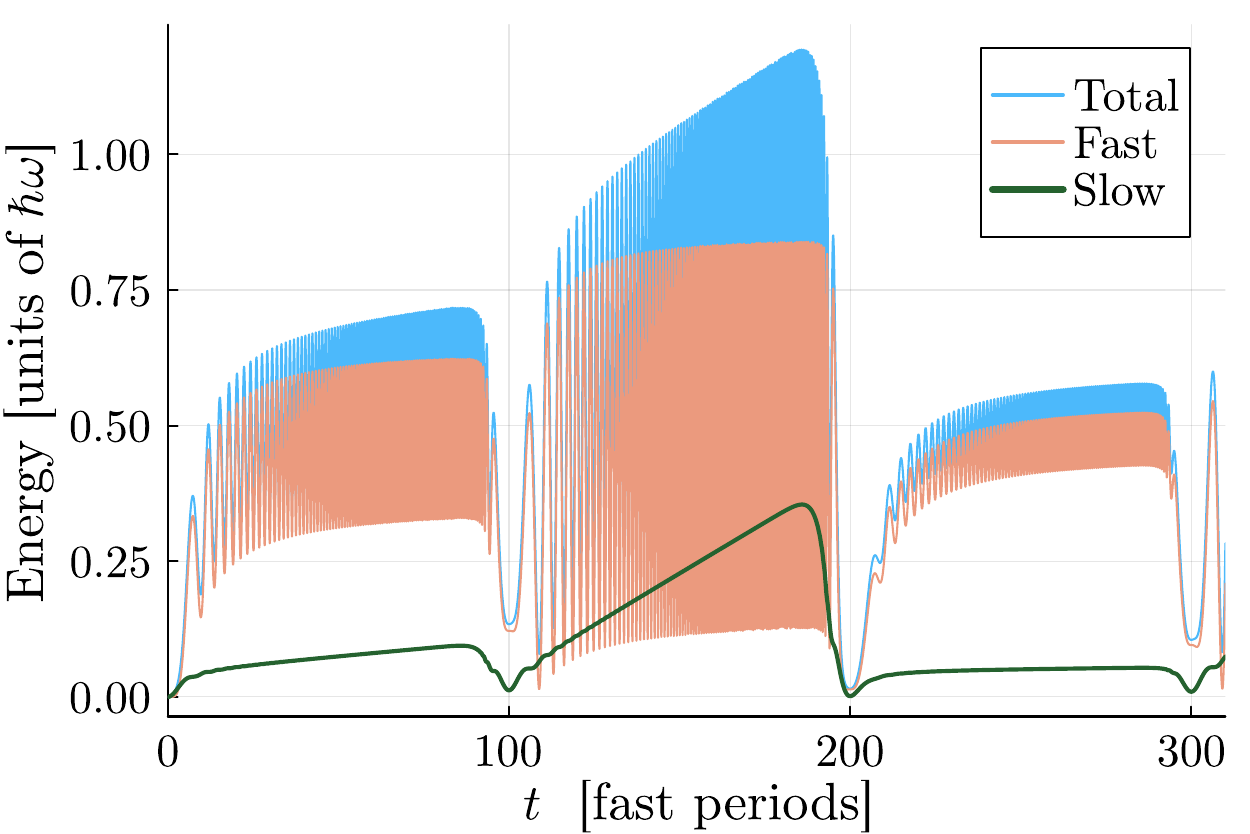}
      {\small Energies}
  %    \label{gpump4:sub3}
    \end{minipage}
    \caption{(\emph{left panel}) Floquet bands for the $H_{XY} (t)$ Hamiltonian in Eq.~\eqref{Hmodel_XY}, with
      $\frac{\delta}{\hbar  \omega}   =  1.1$, $\eta = 0.14$  and  $\alpha   =  1$.  The vertical dotted line is located at  $\phi = (1-\eta) \, 2 \pi$, where the local maximum of the average occurs.
      (\emph{central panel}) Fidelity of the evolved state from $\ket{\downarrow}$ with  the  instantaneous   Floquet
      eigenstates, along the time evolution on a cycle $[0, \tilde{T})$, 
      for $\tilde{T} = 100 \, T$.
     (\emph{right panel})  Corresponding integrated pumped energies.}
     \label{gpump4}
\end{figure}

Let us consider the time evolution  from the system initialized in the
instantaneous ground state $\ket{\psi(t=0), \phi(t=0)}=\ket{\Dn}=\ket{\Psi_G(t=0)}$,  for $\hbar \Omega \ll \delta^{\prime}$.
The numerical   simulations  are  reported  in Figs.   \ref{compar} (right panel)  and
\ref{gpump4} for the adiabatic and the diabatic case, respectively. 
{\color{black} Energy pumping can be obtained on the first  $\tilde{T}$-period calculating
the   analytical    evolution   in    the   rotated    frame.}    Since 
 $\bra{\Psi_G(t)}\partial_t \Psi_G(t)\rangle=0$, we obtain the following (slow contribution of the) pumping
power (cfr. Eq. \eqref{balen}):
\beq
\PP(t) = {\Omega \langle \psi(t)| \frac{\partial H_{XY}(t)}{\partial \phi(t)} |\psi(t) \rangle }
 = \langle \psi(t)| \frac{d H^{\prime}_{XY}(t)}{dt} |\psi(t) \rangle =   \beta  \big(1-\sin  \theta(t) \big)  =  \beta  \left[1-\frac{\beta
     t}{\sqrt{(\beta t)^2+\delta^{\prime \, 2}/4 }} \right] \, . 
 \label{PP2}
\eeq
A similar derivation is performed for the adiabatic limit in $\Omega$ in the Appendix \ref{derivpump}. 
%There, is also found that for the fast contribute of the pumped energy (cfr. Eq. \eqref{balen}, first addendum in the right-hand side), 
%related with the decoupled $\omega$ mode, vanishes:
%\beq
%\PP^{(\mathrm{fast})}(t) = \langle \psi(t)| \frac{\partial H^{\prime}_{XY}(t)}{ \partial t} |\psi(t) \rangle = \langle \psi(t)| \frac{\partial H_{XY}(t)}{\partial t} |\psi(t) \rangle 
% =  0 \, . 
% \label{PP2fast}
%\eeq
%We explicitly checked the latter results in our numerical simulations, finding optimal agreement up to $t = \tilde{T}^-$.

Integrating the expression in Eq. \eqref{PP2}, we obtain the exchanged  energy between  the
rotated system and the external environment: 
\beq
\Delta E(t)= \beta t+\delta^{\prime}/2 -\sqrt{\beta^2  t^2+\delta^{\prime \, 2}/4} \, .
\label{DeltaE2}
\eeq
The  linear  behavior  corresponding  to  the  geometric  pumping  in
Eq.   \eqref{Pfin}   is   recovered   if $\beta          \tilde{T}          \ll         \delta^{\prime}$,   or   if 
$   \hbar  \Omega   \ll   \hbar   \omega \ll \delta^{\prime} $.  This   would correspond to  the  adiabatic regime  considered   in
\cite{thouless1983,halperin2017}.   However,   Eqs.  \eqref{PP2}   and
\eqref{DeltaE2}  capture the  pumped energy  also  in  the intermediate
regime  $\hbar  \Omega  \ll \delta^{\prime}  \lesssim  \hbar  \omega$,   where  the micro-motion  with  frequency
$\omega$  is not  required  to  be adiabatic.  Hence, Eq.  \eqref{DeltaE2}
describes   also   the   non-adiabatic   corrections   determined   by
$\hbar\omega \gtrsim |E_1-E_2|$. The analogous calculation -- based on assuming the excited state $\ket{\Psi_E(t)}$ as the initial state --
instead returns $\Delta     E(t)=     \beta     t-\delta^{\prime}/2+\sqrt{\beta^2     \,
t^2+\delta^{\prime \, 2}/4}$.

\begin{figure}[t]
  \centering
  \includegraphics[width=0.45\textwidth]{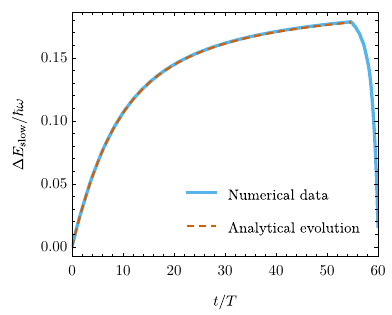}\hfill
  \includegraphics[width=0.45\textwidth]{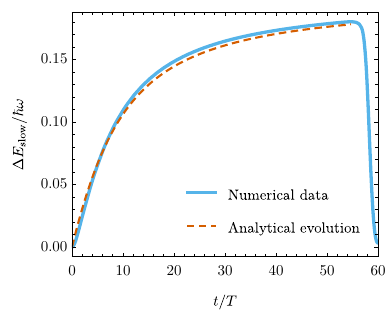}
  \caption{Slow contribution $\Delta E_{\rm slow}$ of the exchanged energy for the
  $H_{XY}(t)$ Hamiltonian in Eq.~\eqref{Hmodel_XY}, starting from the initial state
  $\ket{\downarrow}$, with $\delta/\hbar\omega = 1.4$, $\tilde{T} = 60\,T$ and
  $\alpha = 1$: numerical data (light blue) and analytical evolution in
  Eq.~\eqref{DeltaE2} (red, dashed), shown up to $\tilde{T}^-$.
  (\emph{Left panel}) Linear ramp-up of $\tilde{A}(\Omega t)$ in Eq.~\eqref{defA}.
  (\emph{Right panel}) Smooth ramp-up of Appendix~\ref{app:sawtooth}, with $\eta = 0.09$.}
  \label{comp33}
\end{figure}

 Eq. \eqref{DeltaE2} is displayed by the orange line in the right panel of Fig. \ref{compar} for the adiabatic case $\hbar \omega \ll \delta'$. The discrepancy with numerical data (blue line) is caused by the adopted smooth ramping of $\tilde{A}(\Omega t)$ instead of the linear $\beta t$ dependence. This can be verified by  replacing the linear slope with the profile in Fig. \ref{sweep} in the previous calculations. An excellent agreement is observed (green points). An example of the more general non-adiabatic scenario is shown instead in Fig. \ref{comp33}, where the two panels display numerical results for the linear and smooth ramping profiles. Good quantitative agreement is observed.

% \begin{figure}[h!]
% %\includegraphics[width=0.35\textwidth]{Form33_1}
% %\includegraphics[width=0.35\textwidth]{Form33_2}
% \includegraphics[width=0.35\textwidth]{fig_slow_2.png}
% \includegraphics[width=0.35\textwidth]{fig_slow_1.png}
% \caption{ (\emph{left panel}) Comparison between the numerical evaluation of the slow energy pumping  and Eq. \eqref{DeltaE2}, for the $H_{XY} (t)$ Hamiltonian in Eq.~\eqref{Hmodel_XY}, for the initial state $\ket{\downarrow}$, $\frac{\delta}{\hbar \omega} = 1.4$,  $\tilde{T} = 60 \, T$, and the linear ramp up of $\tilde{A}(\Omega t)$ in Eq. \eqref{defA}  for $\alpha=1$.   (\emph{right panel}) Same comparison for the smooth ramp up in Appendix \ref{app:sawtooth} for $\eta = 0.09$.} 
% %In this second case, where the ramp-down regime is sharper, the quantitative agreement is slightly less accurate.
% %{\color{red} $\eta = 0.9$ and up to $\tilde{T}^-$.}
% \label{comp33}
% \end{figure}

\subsection*{Multiple periods $\tilde{T}$}
The previous  analysis relies on the adiabaticity of the ramp  of the
Raman amplitude $A(\Omega t)$ over the timescale $\tilde{T}$ ($\hbar \Omega \ll \delta^{\prime}$), in such a way that
transitions between the eigenstates of $H^{\prime}_{XY}(t)$ in Eq. \eqref{Hconst} are suppressed for $0\le t <
\tilde{T}^-$.

In order to  describe the time evolution during a  full time cycle, we
adopt the  instantaneous eigenbasis in  the rotating frame  defined by
the  wavefunctions   in  Eqs.~\eqref{psiE}  and   \eqref{psiG}.   For
$0<t<\tilde{T}^-$ and in the  adiabatic limit, the
time evolution is diagonal in this basis.  
Therefore,  we can  describe the time  evolution starting from a generic
initial state  $\ket{\psi(0)}$
separating a  dynamical phase  contribution, $\gamma_{\rm dyn}$,  and a
phase contribution from the Berry connection in the rotating frame, $\gamma_{\rm B}$. For a generic initial state $\ket{\psi(0)}=c_\Up \ket{\Up} + c_\Dn \ket{\Dn}$, we obtain
\begin{equation}
\ket{\psi(t<\tilde{T}^-)} = {\rm e}^{i\left(\gamma_{\rm dyn}+ \gamma_{\rm B}\right)}c_\Up \ket{\Psi_E(t)} + {\rm e}^{-i\left(\gamma_{\rm dyn}+ \gamma_{\rm B}\right)}c_\Dn \ket{\Psi_G(t)} \,. \end{equation}
Due  to  our   choice  of  the  eigenbasis in Eqs. \eqref{psiE} and  \eqref{psiG},  
the Berry connection vanishes, $\bra{\Psi_a(t)}\partial_{\theta}  \ket{\Psi_a(t)}=0$  for  both  $a=G,E$,
such  that   $\gamma_{\rm  B}=0$,  and  the
adiabatic time evolution  during the ramp-up regime at  $t<\tilde{T}^-$ is
dictated  exclusively  by  the  dynamical phase  $\gamma_{\rm  dyn}  =
-\int_0^t \sqrt{\delta^{\prime \, 2}/4 +\beta^2 \tau^2} \, d\tau/\hbar$. 
Therefore, the Floquet operator $U(\tilde{T})$ acquires a non-diagonal
form in the basis of  Eqs. \eqref{psiE} and  \eqref{psiG} exclusively
due    to    the    non-adiabatic   evolution    in    the    interval
$\tilde{T}^- <  t < \tilde{T}$. 

 To estimate  the effect of  the steep
suppression of  the Raman amplitude  in this interval, we  consider the
full diabatic approximation,  corresponding to the regime $\tilde{T} \omega, \frac{\tilde{T} \delta}{\hbar} \ll \eta^{-1}$ (cfr. Eq. \eqref{defA}).
In this  case, the steep  ramping down  regime corresponds to  a sudden
quench         of         the         system         such         that
$\ket{\psi(\tilde{T})}=\ket{\psi(\tilde{T}^-)}$;   the  related   time
evolution can thus be described in  terms of a non-Abelian  Berry operator
\cite{wilczek1984} (see more details in  Appendix \ref{app:floq:basis}), by  considering the  discontinuity  in
the instantaneous  eigenbasis of $H^{\prime}_{XY} (t)$ in Eq. \eqref{Hconst} at  $\tilde{T}$. Therefore,  within this
approximation, we obtain 
\begin{equation}
  \ket{\psi(\tilde{T})} =
   \begin{pmatrix} \cos\frac{\theta_f}{2} & -\sin\frac{\theta_f}{2}\\
    \sin\frac{\theta_f}{2} & \cos\frac{\theta_f}{2}
  \end{pmatrix}  \, \e^{i \sigma_z \gamma_{\rm dyn}}  \ket{\psi(0)}
    \equiv U(\tilde{T}) \ket{\psi(0)}\,,
\end{equation}
where  we  introduced  the   angle  $\theta_f  =  \theta(\tilde{T})  =
\arctan\left(\frac{\alpha       \hbar       \omega}{\delta^{\prime}/2}
\right)$. Thus, the 
global Floquet operator in the basis $(\ket{\Up},\ket{\Dn})$ reads (if $\tilde{T}$ is a multiple of T): 
\begin{equation}
  U(\tilde{T}) =
  \begin{pmatrix} {\rm e}^{i  \gamma_{\rm dyn}} \cos\frac{\theta_f}{2} & -{\rm e}^{-i \gamma_{\rm dyn}}\sin\frac{\theta_f}{2}\\
{\rm e}^{i  \gamma_{\rm dyn}}\sin\frac{\theta_f}{2} & {\rm e}^{-i \gamma_{\rm dyn}}\cos\frac{\theta_f}{2}
 \end{pmatrix} .\label{floquetfin}
\end{equation}

From the equations above, we conclude 
that, by initializing the system in the $\ket{\Dn}$  state, the average energy difference
after one cycle (then at the beginning of the second one) in the rotating frame is given   by
\beq
G' (\tilde{T}) =  \frac{\delta^{\prime}}{2} \, (1-\cos \theta_f) \, .
\label{endiff}
\eeq  
This result is proportional to the solid angle $2\pi(1-\cos\theta_f)$ spanned in the Bloch sphere by the instantaneous ground state of $H_{XY}(t)$ in the original frame and during the first $\tilde{T}$ cycle. In the original laboratory frame, the corresponding energy acquired during the first cycle is $G (\tilde{T}) =  \frac{\delta}{2} \, (1-\cos \theta_f)$, and it amounts to the sum of the energy $G' (\tilde{T})$ acquired from the slow pump and the geometric contribution $ \frac{\hbar \omega}{2} \, (1-\cos \theta_f)$ of the energy exchanged with the fast drive (see Appendix \ref{derivpump}). In particular, we have $G(\tilde{T})= \frac{\delta' + \hbar \omega}{2\pi} \mathcal{B}$, where $\mathcal{B}$ is the flux of the Berry curvature  $B(t , \phi)$ in the cylindrical portion of the Floquet torus spanned by the ground state for $0<t<\tilde{T}^-$, as described in Eq. \eqref{geomdecomp}. 

Finally, the evolution in the following  periods can  be determined  by considering
multiple   applications   of   the  global   Floquet   operator in Eq. \eqref{floquetfin}. 
%In the original frame, this energy difference becomes $G (\tilde{T}) =  \frac{\delta}{2} \, (1-\cos \theta_f)$, where the difference $ \frac{\hbar \omega}{2} \, (1-\cos \theta_f)$ corresponds to the energy exchanged with the fast drive (see Appendix \ref{derivpump}). 

%The energy difference in Eq. \eqref{endiff} is shown for $H_{XZ}(t)$ in the left panel of Fig. \ref{gpump}.

\section{Conclusions}
\label{concl}

%In this work, we considered examples of two-frequency driven atomic systems where the
%shape of the emerging Floquet bands can be controlled by external fields, 
%via the tuning of Raman amplitudes.  Both toy- and
%realistic examples have been described, as well as the physical consequences
%of  the described  external tuning. 
%In particular, we considered the simplest scenario of effective two-level models where multi-frequency drives allow us to mimic topological Floquet systems, even in the absence of real-space lattices. We targeted energy pumping phenomena, robust against the simultaneous population of both the Floquet bands. Therefore, the pumping results amenable to experimental observation, even in the presence of errors in the preparation of the initial states and of non-adiabatic or interaction effects, leading to an effective infinite temperature scenario at long times.
%
%
%The main ingredient to obtain such results is the introduction of a controlled non-adiabaticity in our periodic drive, 
%which breaks the time continuity of the state wavefunction during the time evolution and enables a net energy pumping. 
%For this reason, the pumping schemes that we considered are not related to topological features but rather display a geometric nature,
%and display a close link  with the total Poynting vector of the fast driving. 

In this work, we considered two-frequency driven atomic systems in which
the shape of the emerging Floquet bands can be controlled through the
tuning of Raman amplitudes. In effective two-level models, the
Floquet-Thouless energy pump is constrained by an effective particle-hole
symmetry, which forces the two Floquet bands to exchange opposite amounts
of energy with each drive, such that the pumping cancels when both bands
are equally populated. We showed that a slowly modulated light-shift,
naturally available in optical Raman $\Lambda$-schemes, breaks this
symmetry, and that a sawtooth modulation with a fast reset breaks 
the continuity of the Floquet bands along the slow drive in a controlled way.

During the ramp, the energy exchanged with the slow drive is continuously set
 by the modulation amplitude rather than by topological
invariants. This exchange has a geometric nature: as long as the ramp is
adiabatic, it depends only on the values swept by the light-shift, and in
particular on its maximum amplitude; it does not depend on the speed of the
modulation or on the details of its profile, in analogy with geometric
charge pumping \cite{brouwer1998}.  This energy exchange is composed of two contributions. The first
differs between the two bands, depends on the Berry curvature of the state of the system, and is
accessible through the magnetization dynamics; the second originates from
the light-shift, is common to both bands, and also survives when they are
equally populated. In the latter case, however, the energy absorbed
during the ramp is entirely returned at the downward reset. A net energy change
per cycle arises instead from the reset itself, which acts as a
controlled quench. We derived the corresponding one-cycle Floquet
operator in closed form, showing that the resulting energy change depends
on the initial state and vanishes for a fully mixed state. We analyzed
these effects both in the adiabatic case, where the energy exchange rate displays a direct link with the effective Poynting vector of the fast drive, 
and in the non-adiabatic regime of the same drive.

Further developments concern the identification of other relevant time
profiles for the modulated Raman amplitude $\tilde{A}(\Omega t)$. For
instance, suitable extensions of the laser schemes with adequate
modulations can also provide a tool to engineer a two-frequency
topological pumping in the spirit of Ref.~\cite{halperin2017}. This
requires extending the Hamiltonian in Eq.~\eqref{Hmodel_XZ} to include
 the third Pauli matrix as well, in such a way that the instantaneous
eigenstates can span the whole Bloch sphere. Other extensions of the
present method concern driven systems with a larger number of energy
levels and/or more drives. In particular, the described $\Lambda$-scheme
for AC-Stark shifts can be generalized to multiple, both ground and
excited, energy levels, see e.g.~\cite{grimm2000}, offering the
possibility to apply our driving schemes to multilevel systems. Further applications may include more frequency drivings in nonlinear \cite{Jiangbin2023} or momentum-space models \cite{Jiangbin2012, Jiangbin2018, Motsch2026, Giulio2026}.\\

{\bf  Acknowledgments --}   
L. L. is particularly grateful to Davide Rossini for support and insightful correspondence. All the authors are also pleased to thank Ennio Arimondo, Valerio
Biancalana, Alessio  Celi, Stefano Gherardini,  Riccardo  Mannella, and Georgios Theologou for useful discussions.

L.L. and S.W. acknowledge financial support by a project funded under
the National Recovery and Resilience  Plan (NRRP), Mission 4 Component
2 Investment  1.3 - Call for  tender No. 341 of  15/03/2022 of Italian
Ministry of  University and  Research funded by  the European  Union –
NextGenerationEU, award  number PE0000023, Concession Decree  No. 1564
of  11/10/2022  adopted by  the  Italian  Ministry of  University  and
Research, CUP D93C22000940001, Project title "National Quantum Science
and  Technology Institute"  (NQSTI). S.W. is furthermore  grateful to  
the Q-DYNAMO  collaboration  (EU   HORIZON-MSCA-2022-SE-01)  
with  project No. 101131418.

\bibliographystyle{apsrev4-2}
\bibliography{floq_biblio}

\newpage
\onecolumngrid
\appendix

\section{Floquet "one dimensional" topology}
\label{introtop}

We recall some basic facts about the Floquet bands and the definition of a topology for them. For a  more extensive review in our context,  see e.g. ref. \cite{demler2010}. 

We consider a periodic Hamiltonian
\beq
H(t) = H (t + T) \, .
\eeq
The related time-evolution unitary operator reads
\beq
U(t) = \mathcal{T} \, \e^{-\frac{i}{\hbar} \int_0^{t} \mathrm{d} t^{\prime} H(t^{\prime})} \, ,
\label{evo2}
\eeq
$\mathcal{T}$ denoting the time-ordering.
Since $H(t)$ is periodic, this operator can be recast as (see e.g. \cite{vieban2020})
\beq
U(t)  =  
K(t) \, \e^{-\frac{i}{\hbar} H_F t} \, ,
\label{evo1}
\eeq
with  $K(0)  =  K (T)  =  {\bf  1}$.  Exploiting  a basis  of  states  that
diagonalize  the (time-independent) Floquet  Hamiltonian $H_F$,  we
obtain  
\beq	
U(t) = \sum_{\nu} e^{-\frac{i}{\hbar} \epsilon_{\nu} t} \, \ket{k_{\nu} (t)} \bra{k_{\nu} (0)} \, ,
\label{defU}
\eeq
with $\ket{k_{\nu} (T)} =  \ket{k_{\nu} (0)}$. The last expression is  the analogue of
Bloch's theorem for  a real-space lattice. Indeed,  here the (effective)
lattice that  we consider  is in time, with lattice step $T$.   By construction,  the Floquet
quasienergies  $\epsilon_{\nu}$  are  constrained   in  the  semi-compact  interval
$ \big[-\frac{\hbar \pi}{T} , \frac{\hbar \pi}{T} \big)$, the (folded) Floquet Brillouin zone.

In the following, we will consider a slightly more general Hamiltonian
$H(t, \phi)$,  periodic in both $t$  and  $\phi \in [-\pi, \pi)$.  This observable
phase  can be  introduced, for  instance, by  two shifted  drivings with
commensurate frequencies. No further lattice in real space is assumed;
however the next discussion can be easily adapted to those cases.

\begin{figure}[h!]
\includegraphics[scale=0.19]{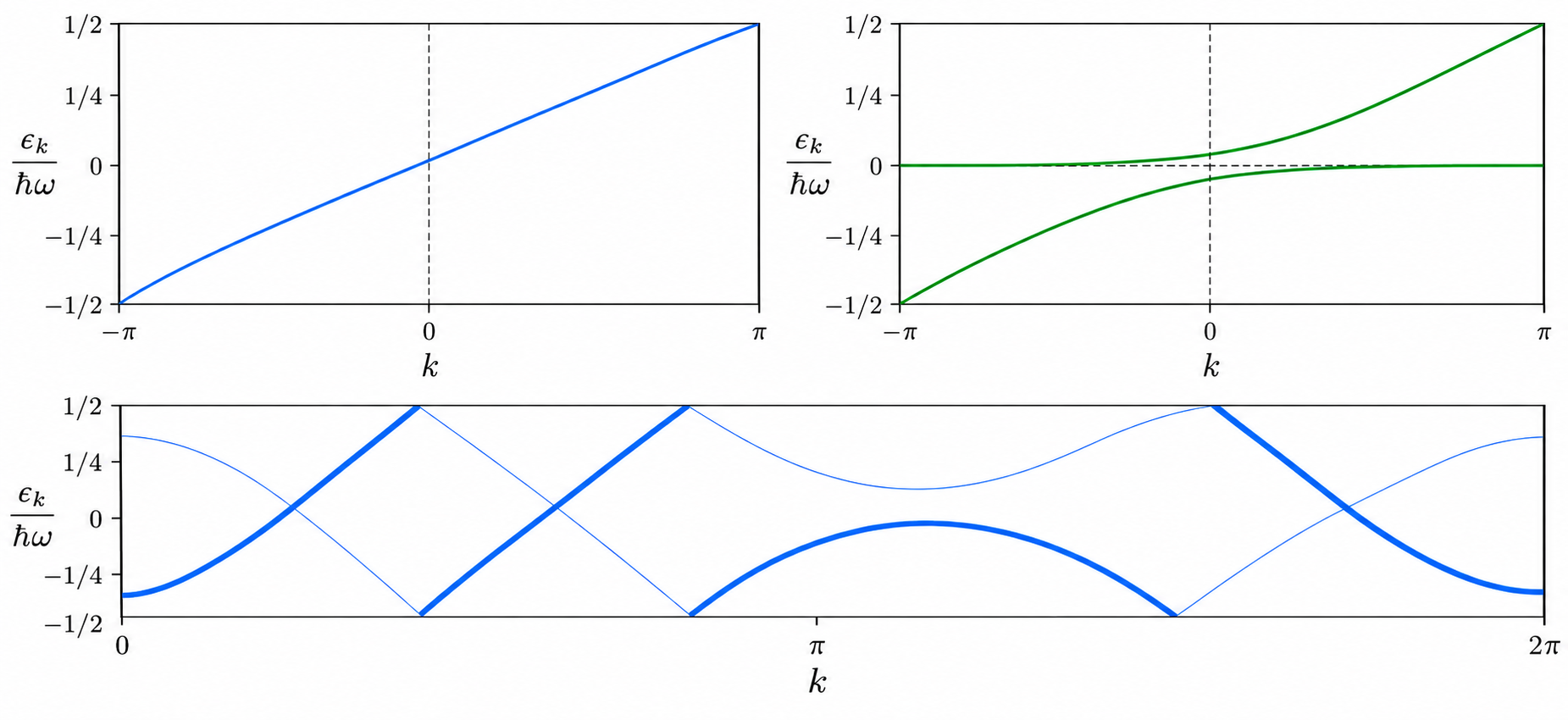}
\caption{(\emph{upper panels}) Examples of quasienergies crossing the boundary of the Floquet Brillouin zone at quasimomenta $k=\pm \pi$. (\emph{lower panel}) Example of Floquet quasienergies crossing multiple times the edge of the Floquet Brillouin zone. 
In all the panels, the quasi momentum $k$ plays the role of the slow varying phase $\phi$.} 
\label{fig1}
\end{figure}

Since $H(t , \phi) = H (t , \phi + 2 \pi)$, also $\epsilon_{\nu} (\phi)$ and $\ket{k_{\nu} (t, \phi)}$ are periodic in
$\phi$,  which assumes  the role  of an  effective lattice  quasimomentum.
Therefore,    as    outlined    in   Ref. \cite{demler2010}    (see    also
Ref. \cite{citro2022}),       the       parallel       periodicity       of
$\epsilon_{\nu} (\phi) \in \big[-\frac{\hbar \pi}{T} , \frac{\hbar \pi}{T} \big)$ allows to define a new type of time-band topology,
encoded in the  first homotopy class \cite{Nakahara,coleman1,coleman2}
of the map
\beq \epsilon_{\nu} (\phi): \phi \in \big[-\pi , \pi \big) \to \Big[-\frac{\hbar \pi}{T} , \frac{\hbar \pi}{T} \Big) \, .
\label{map}
\eeq
This  class  is   characterized,  for  one-dimensional  (semi-)compact
spaces,  by a  set  of  integer winding  numbers  $\mathrm{w}_{\nu}$ \cite{Nakahara,coleman1,coleman2}.   As stated  by
Eq. \eqref{map},  these topological  (quantized) numbers  classify (for
each Floquet  band) how  many times  $\epsilon_{\nu} (\phi)$  winds around  the Floquet
Brillouin     zone    as     $\phi$     spans     once    the     interval
$\big[- \pi  , \pi  \big)$. Due  to the  periodicity of  the eigenenergies, a non-vanishing
$\mathrm{w}_{\nu}$ requires  the eigenenergy $\epsilon_\nu$ to cross the boundary of the Floquet Brillouin zone at $\pm \frac{\hbar \pi}{T}$ for some value of $\phi$. These crossings correspond to the discontinuous jumps in the lower panel of Fig. \ref{fig1}. Indeed,
$\mathrm{w}_{\nu}$     counts    the     total     number     of    crossings from
$\frac{\hbar \pi}{T}$ to $-  \frac{\hbar \pi}{T}$, minus the ones on the opposite direction.   Such discontinuities are avoided by  a proper  repetition  (unfolding) of  the
Floquet Brillouin zone beyond the interval $\big[-\frac{\hbar \pi}{T} , \frac{\hbar \pi}{T} \big)$.

Accordingly  to  \cite{demler2010},  a topological  Floquet  phase  is
defined in terms of the time-band  invariants $\mathrm{w}_{\nu}$ by the sum 
\beq \mathrm{w} = \frac{1}{2 \pi} \int_{0}^{2 \pi} \mathrm{d} \phi \, \, \mathrm{Tr} \big[ U_{\phi}^{-1} (T) \, i \partial_{\phi} \, U_{\phi} (T) \big] =\sum_{\nu} \mathrm{w}_{\nu} \, ,
\label{invtot}
\eeq
where  $U_{\phi} (T)$  is the  time-evolution operator  on a  period $T$  from
$H(t, \phi)$, analogous  to Eq. \eqref{defU}. This is nothing  but a Berry
matrix-invariant \cite{bernevigbook}  on the entire  Floquet Brillouin
zone.   It is  clear that  the topology  of the  Floquet phase  can be
trivial, $\mathrm{w} =  0$, even if those for the individual time-bands are not.  However,
the topologies of the single bands  can also manifest separately, upon proper
state preparation and time evolution, as discussed in the next Appendix.

We  mention finally  that the  described topology  can be properly generalized
 to multi-driven  systems,  resulting possibly nontrivial if  the  number  of the
independent phases $\phi_i$ is odd \cite{demler2010}.

\section{ Revealing the Floquet topology via Thouless
  time-pumping}
\label{app:Thouless}

In the main text, we discuss the possibility of obtaining a non-quantized geometric energy pumping by introducing suitable diabatic discontinuities of the Floquet wavefunctions in the pumping protocols. Here, instead, we review a derivation of the Thouless  pumping \cite{thouless1983,Niu1984} relying on  a nontrivial topology for continuous Floquet bands,  based on the formalism described  in  the Appendix \ref{introtop}. In particular, we focus on the variant of the Thouless pumping related to the pumping of energy or photons  between two drives \cite{halperin2017}, and we consider a general  state
$\ket{\psi \big(t  , \phi(t)  \big) }$ subject to the dynamics ruled  by $H(t, \phi(t))$.  As  in the main text,  in the following, we  single   out  the   dependence   of  this Hamiltonian and  its instantaneous 
eigenstates on $\phi(t)  = \Omega  \,  t$ ($\Omega = \frac{2\pi}{\tilde{T}}$), in order to  separate it  explicitly from  the
dependence on $\omega  \, t$.  Equivalently, we separate the dependence on the
two time-scales $T$ and $\tilde{T}$, with $T \ll \tilde{T}$.
 Finally, we stress that our derivation is general, without any assumption on the Hamiltonian form and parameters, as, for instance, the time-profiles $\tilde{A}(\Omega t )$ in Eq. \eqref{Hmodel_XY}.

The central quantity that we consider  is the variation of the average
energy                             in                            time,
$\frac{\mathrm{d}}{\mathrm{d} t} \bar{E}\big(t , \phi(t) \big)$, that is
\begin{equation}
  \begin{split}
  \frac{\mathrm{d}}{\mathrm{d} t}\bra{\psi  \big(t , \phi(t) \big)}
  H \big(t , \phi(t) \big) \ket{\psi \big(t , \phi(t) \big) }
  = \, 
   & \bra{\psi \big(t , \phi(t) \big)}
     \frac{\partial}{\partial t} H \big(t
     , \phi(t) \big) \ket{\psi \big(t , \phi(t) \big) }  \, + \\
   &  \frac{\partial
     \phi(t)}{\partial   t}    \bra{\psi   \big(t   ,    \phi(t)   \big)}
     \frac{\partial H  \big(t , \phi(t) \big)}{\partial  \phi(t)} \ket{\psi
     \big(t , \phi(t) \big) } 
%    +  {\color{blue}  \, 2 \, \mathrm{Re} \,  \bra{\psi \big(t , \phi(t) \big)}
 %    H \big(t
  %   , \phi(t) \big)  \frac{\partial}{\partial t}|\psi \big(t , \phi(t) \big) \rangle} 
		\, ,
     \label{split}
\end{split}
\end{equation}
obtained using  explicitly the  Schr\"odinger equation to  cancel the terms
with the time derivatives of  $\ket{\psi \big(t , \phi(t) \big)}$. 
We also set  $\tilde{T} = m \, T$ (commensurate case, $m \gg 1$).
 In a fully adiabatic regime for both
 $\omega$ and $\Omega$ ($\hbar \Omega \ll \hbar \omega \ll \delta$, $\delta$ denoting the minimum energy gap, as in the main text)
along the \emph{entire} evolution on a $\tilde{T}$-cycle, one has
\beq
\int_0^{\tilde{T}}   \mathrm{d}   t  \,   \frac{\mathrm{d}}{\mathrm{d}
  t}\bra{\psi  \big(t  ,  \phi(t)  \big)} H  \big(t  ,  \phi(t)  \big)
\ket{\psi \big(t , \phi(t) \big) } = 0 \, , 
\label{bal0}
\eeq
due to the fact that the system remains on the same instantaneous eigenstate during the full evolution. Therefore
\beq
-  \frac{1}{\tilde{T}} \int_0^{\tilde{T}}  \mathrm{d}  t \,  \bra{\psi
  \big(t  ,  \phi(t) \big)}  \frac{\partial}{\partial  t}  H \big(t  ,
\phi(t)    \big)   \ket{\psi    \big(t   ,    \phi(t)   \big)    }   =
\frac{\Omega}{\tilde{T}} \int_0^{\tilde{T}} \mathrm{d}  t \, \bra{\psi
  \big(t  ,   \phi(t)  \big)}   \frac{\partial  H  \big(t   ,  \phi(t)
  \big)}{\partial \phi(t)}  \ket{\psi \big(t , \phi(t)  \big) } \equiv
\PP(\tilde{T})  \, .
\label{bal1}
\eeq
The left-hand side  concerns the energy exchanged by  the system with
the $\omega$-driving,  while the  right-hand side concerns  the energy
exchanged     with      the     slow      $\Omega$-driving.     Indeed
$\PP(\tilde{T})$  is   a  $\tilde{T}$-averaged  energy
power.   In the  assumed commensurate limit $\frac{\Omega}{\omega}  \to 0$,  the last  term
also amounts to the  energy  released  by  the  system over  a  period
$\tilde{T}$.

A completely equivalent expression to Eq. \eqref{bal1} reads for our conditions 
\begin{equation}
\begin{split}  
  \PP\big(\tilde{T}\big)
  & =  - \frac{1}{2 \,  \pi m \, T} \int_{-\pi}^{\pi}
    \mathrm{d} \phi \int_0^{m  T} \mathrm{d} t \,
    \bra{\psi     \big(t    ,     \phi    \big)}
    \frac{\partial}{\partial t} H  \big(t , \phi
    \big) \ket{\psi \big(t , \phi \big) } = \\
  &= \frac{\Omega \, \omega}{2 \pi} \int_{-\pi}^{\pi} \frac{\mathrm{d}
    \phi}{2 \pi} \, \frac{1}{m} \int_0^{m T} \mathrm{d} t \, \bra{\psi
    \big(t   ,   \phi   \big)}   \frac{\partial  H   \big(t   ,   \phi
    \big)}{\partial \phi} \ket{\psi \big(t , \phi \big) } \, . 
\label{defep}
\end{split}
\end{equation}
The right-hand side of the last  equation  can be rewritten in a way analogous to the analysis of charge pumping in one dimensional systems (see, for instance, Refs. \cite{Russomanno2011,santoro2018,Athanasiou2024}):
\beq
\frac{1}{m}\int_0^{m T} \mathrm{d} t \, \bra{\psi \big(t , \phi \big)} \frac{\partial H \big(t , \phi \big)}{\partial \phi}  \ket{\psi \big(t , \phi \big) } = T \,  \sum_{\nu} N_{\nu}  \, \partial_{\phi} \epsilon_{\nu} (\phi) \, ,
\eeq
$N_{\nu} \equiv  |\bra{k_{\nu} (\phi(0)  = 0)} \psi  (0, \phi(0)  = 0)
\rangle|^2$ being instantaneous occupation numbers of the Floquet bands. Inserting  this expression back into  Eq. \eqref{defep} and considering the definition of the winding numbers in Eq. \eqref{winding0} of the main text, we obtain:
% \michele{\sout{and
% assuming  for simplicity  discontinuities  in $\epsilon_{\nu}  (\phi)$
% only  at  the  border  of   the  Floquet  Brillouin  zone  (where  the
% integration in d$\phi$ is assumed with the principal value),}} we obtain
\beq
\PP\big(\tilde{T}\big) =  \hbar \frac{\Omega \, \omega}{2 \pi} \sum_{\nu} N_{\nu} \, \mathrm{w}_{\nu} \, .
\label{deftop}
\eeq
We have found that the net effects of the Floquet topology is that the
system   exchanges with the slow $\Omega$ drive an  amount  of energy    which is quantized in units of $\hbar \omega$ per long cycle $\tilde{T}$ as long as only one Floquet mode is populated, $N_\nu = \delta_{\nu,a}$. For generic populations $N_\nu$, instead, this power
vanishes if $\mathrm{w}_{\nu} = 0 \, \, \forall \,\nu$, namely  if  all  the  Floquet  bands  have  a trivial topology.

The described phenomenon is the  time analog of the charge Thouless
pumping on  a real-space  lattice \cite{thouless1983}. In  the present
case, the lattice  is temporal with lattice spacing $T = \frac{2 \pi}{\omega}$, and  $\phi$ is analogous
to the  phase controlling  the periodic (with period $\tilde{T}$) deformation of  the real-space lattice  shape  \cite{Niu1984}.   

%\michele{\sout{This  energy  pump  between different  modes  has  also  discussed  for  multi-driven  systems  in \cite{halperin2017}. See also ref. \cite{citro2022} for a review.}}

%\michele{\sout{The number  $\sum_{\nu} N_{\nu} \, \mathrm{w}_{\nu}$  is not quantized in  general, although  $\mathrm{w}_{\nu}$  are, due  to the  generally continuous $0  \leq N_{\nu} \leq  1$. }}

The quantization of the topological pumped power is recovered if the system  is initialized in a  Floquet eigenstate, a task which may prove not easy in general.  In  Ref. \cite{santoro2018} it  has been  shown
that, in  the the adiabatic limit  $\hbar \omega \ll \delta$,
the lowest Floquet  energy at $t = 0$, $\ket{k_0(\phi(0)  = 0)}$ has a
tending-to-$1$  overlap  with   the  lowest  instantaneous  eigenstate
$\ket{E_0(0,  \phi(0) =  0)}$. For $\hbar \Omega \ll \hbar \omega$,
the time evolution is fully adiabatic, and we get
\beq 
\PP\big(\tilde{T}\big) = \frac{\Omega \, \omega}{2 \pi} \int_{-\pi}^{\pi}
\frac{\mathrm{d} \phi}{2 \pi} \, \frac{1}{m} \int_0^{m T} \mathrm{d} t
\,  \bra{\psi \big(t  , \phi  \big)}  \frac{\partial H  \big(t ,  \phi
  \big)}{\partial \phi} \ket{\psi \big(t ,  \phi \big) } \to \nonumber
\eeq   \beq  \to   \,  \hbar   \,  \frac{\Omega   \,  \omega}{2   \pi}
\int_{-\pi}^{\pi} \frac{\mathrm{d} \phi}{2  \pi} \int_0^{T} \mathrm{d}
t  \,   i  \Big[  \bra{\partial_{\phi}   E_0  \big(t  ,   \phi  \big)}
\partial_tE_0  \big(t  ,  \phi \big)\rangle  -  \bra{\partial_{t}  E_0
  \big(t , \phi \big)} \partial_{\phi}  E_0 \big(t , \phi \big)\rangle
\Big] \equiv \hbar \, \frac{\Omega \, \omega}{2 \pi} \, C \, ,
\label{cformula}
\eeq
$C=\textrm{w}_0$  being  the Chern  number \cite{Nakahara} of the lowest band and matching the winding number $\textrm{w}_0$ of the lowest Floquet state.

% The
% last  formula  was   originally   written  by   Thouless  for   the
% space-lattice  pumping  \cite{thouless1983}  and  previously  for  the
% transverse   resistivity   of   the  integer   quantum   Hall   effect
% \cite{thouless1982} (indeed quantized  by $C$  in terms  of the  Von Klitzing
% resistance $\frac{\hbar}{e^2}$  \cite{vonk1980}). 
% The last  expression in
% Eq. \eqref{cformula} has been  also derived in \cite{halperin2017} for
% general for  multi-driven systems,  exploiting the concept  of Floquet
% lattice, as  well as  a parallelism exactly  with the  integer quantum
% Hall effect on the Floquet lattice. There, commensurability between the
% driving  \big($\frac{\omega}{\Omega} =  n$ integer\big)  has not  been
% assumed:  in this  conditions,  derivation by  energy  balance, as  in
% Eqs.  \eqref{bal0}   and  \eqref{bal1}  looks  subtle.   However,  the
% robustness of the result  in Eq. \eqref{cformula} with the respect to 
% commensurability and/or adiabaticity is confirmed.

% Comparing Eq. \eqref{cformula} with  Eq. \eqref{deftop}, we obtain that
% \beq
%  \sum_{\nu} N_{\nu} \, \mathrm{w}_{\nu}  \to \mathrm{w}_{0} =   C \, . 
%  \label{defC}
% \eeq
% in the adiabatic limit.

\section{geometric time-pumping and Poynting vector} \label{app:Poynting}

The geometric time-pumping in the main text (sections \ref{Lambda} and \ref{geometric}) 
also has a natural manifestation in terms of
the "slow"  time-variation (in $\Omega$) of  the (short time-averaged)
Poynting    vector   for     "fast"    oscillating   modes  in
$\omega \gg  \Omega$.  In particular, it is useful  to notice
first  that   the  energy   amplitude  $\tilde{A}(\Omega  \,   t)$  in
Eq.   \eqref{Hmodel_XZ}  sets  the   effective
slow-varying  electric field amplitude $|{\bf E}_{\mathrm{eff}}|$ in Eq. \eqref{defBmt},
% \beq
% |{\bf E}_{\mathrm{eff}} (t)| = \frac{1}{e} \, \tilde{A}(\Omega \, t)
% \, ,
% \label{defB}
% \eeq
% where $e$ denotes the electron charge.    
%In   terms   of   the  effective   electric  field   in
%Eq.   \eqref{defB},   
then the slow  time-variation   of   the  related (short
time-averaged)  Poynting vector for plane-wave modes reads: 
\beq
\frac{\mathrm{d} \langle {\bf S} \rangle (t)  }{\mathrm{d} t} = \frac{\mathrm{d} \langle |{\bf S}| \rangle (t) }{\mathrm{d} t} \, \hat{\mathrm{S}} = \frac{p}{2 z_0} \, \frac{\mathrm{d} |{\bf E}_{\mathrm{eff}} (t)|^2}{\mathrm{d} t} \, \hat{\mathrm{S}} = \frac{p}{z_0} \, |{\bf E}_{\mathrm{eff}} (t)| \, \frac{\mathrm{d} |{\bf E}_{\mathrm{eff}} (t)|}{\mathrm{d} t} \, \hat{\mathrm{S}} =  \frac{p}{z_0 \, |{\bf d}_{12} (p)|^2} \, \tilde{A}(\Omega \, t) \, \frac{\mathrm{d} \tilde{A} (\Omega \, t)}{\mathrm{d} t} \, \hat{\mathrm{S}} \, ,
\label{tvarS}
\eeq 
where $\langle \dots \rangle$ denotes  indeed a time-average on a time much  longer  than  $T = \frac{2   \pi}{\omega}$, ${\bf d}_{12} (p)$ is the electric-dipole moment matrix element between the states $\ket{E_1}$ and $\ket{E_2}$ (depending on the polarization $p$ of ${\bf E}_{\mathrm{eff}}$), and $z_0 = \sqrt{\frac{\mu_0}{\epsilon_0}}$  denotes the  vacuum impedance, $\epsilon_0$ and $\mu_0$ being the
electric and magnetic permeability of vacuum, respectively.  Moreover, $p =1$ if the modes are linear-polarized (as for $H_{XZ}(t)$, the two linear modes coupling $\sigma_{x,z}$) and $p =2$ for circular polarization (as for $H_{XY}(t)$, this is the mode eliminated in the rotating frame, via the transformation in Eq. \eqref{vtransf2} of the main text).
 
 The slow time-variation profile
assumed in the main text   for    $\tilde{A}   \big(\Omega    \,    t\big)$
\big($[0, \alpha  \, \hbar  \omega)$ in  $\tilde{T}^-$, with  a sawtooth
wave profile) implies
that:
\beq
\frac{\mathrm{d} |{\bf E}_{\mathrm{eff}} (t)|}{\mathrm{d} t}
= \frac{p}{|{\bf d}_{12} (p)|} \,   \frac{\alpha \, \hbar \omega}{\tilde{T}^-}  =
  \frac{p}{|{\bf d}_{12} (p)|} \, \hbar \, \frac{\omega \Omega}{2 \pi (1- \eta)}  \,  \alpha \, , \quad \quad 0 \leq t \leq \tilde{T}^- \, ,
\eeq
with $\eta$ defined as in Eq. \eqref{defA} of the main text.
Inserting the latter expression in Eq. \eqref{tvarS}, we obtain:
\beq
\frac{\mathrm{d} \langle {\bf S} \rangle (t)}{\mathrm{d} t}  = \frac{p}{z_0} \, \frac{1}{|{\bf d}_{12} (p)|^2} \, \Big[ \hbar \, \frac{\omega \Omega}{2 \pi (1-\eta)} \, \alpha \Big]^2  t \, \hat{\mathrm{S}} \,  , \quad \quad 0 \leq t \leq \tilde{T}^- \, .
\label{Spump}
\eeq

\section{The sawtooth function} \label{app:sawtooth}

The       sawtooth       behavior        of       the       amplitude
$\tilde{A}  \big(\Omega  \,  t\big)$  {\color{black} in Eq. \eqref{defA} of the main text} can be  achieved  by  parametric
functions $h_m (\phi)$, where $m \sim \eta^{-1}$ primarily controls
the  downward jump  such that  $h_m  (\phi) \to  \tilde{A} (\phi) = \hbar \omega \, h(\phi)$  if
$m \to \infty$  (with a rapid-enough convergence).  Examples  of profiles for
different  values   of  $\eta  (m)  $   are  shown  in
  Fig. \ref{sweep}.

The  slowly-varying amplitude  envelopes  $h (\phi)$ are  required to  be
$2\pi$-periodic,   non-negative,    and   to   sweep    the   interval
$[0,  \alpha)$,  with a  near-discontinuous  drop  back to  zero  near
$\phi = 2\pi$.   We present a possible smooth construction of $h(\phi)$ in three steps:
\begin{enumerate}
\item[a)]
define the auxiliary shape function:
\begin{equation}
  f(x,m) = x\!\left(1 - x^{2m}\right),
  \qquad x\in[-1,1],\quad m\in\mathbb{N}^+.
\end{equation}
This function vanishes at $x\in\{-1,0,1\}$ and attains its unique
maximum in the open interval $(0,1)$ at
\begin{equation}
  x^*(m) = \frac{1}{\left(1+2m\right)^{1/(2m)}} \, ,
\end{equation}
with peak value $
  f_{\max}(m) \equiv f\!\left(x^*(m),\,m\right)$.
%   = x^*(m)\left(1-\left[x^*(m)\right]^{2m}\right).
% \end{equation}
As $m\to\infty$, one has $x^*(m)\to 1$, and the profile becomes
increasingly asymmetric, making the reset near $x=1$ steeper.
Clearly, $\eta(m) = 1 - x^{*}(m) \approx \frac{\ln(2m)}{2m}$ as $m \rightarrow \infty $.

\item[b)]
 the auxiliary function  $f(x,m) $ is lifted to a smooth periodic extension
\begin{equation}
  g(x,m) = \frac{1}{2}
  \left(
    1 + \frac{f\!\left(\mathrm{mod}(x,\,2)-1,\;m\right)}{f_{\max}(m)}
  \right) \, .
\end{equation}
By construction, $g(x,m)$ is continuous on $\mathbb{R}$,
rises from $0$ to $1$ over each period $[0, 2 )$, and it develops an increasingly sharp drop at even integers as $m$ grows.

\item[c)] 
composing with the affine map $\phi\mapsto \phi/\pi - x^*(m) - 1$
yields the final envelope
\begin{equation}
  \label{eq:h_phi}
  h_m(\phi)
  \;=\;
\alpha \,   g\!\left(\frac{\phi  }{\pi} - x^*(m) - 1,\;m\right),
  \qquad \phi\in\mathbb{R},
\end{equation}
which is $2\pi$-periodic in $\phi$, it satisfies $h_m(0)=0$, and it sweeps
the range $[0,\alpha)$ over each period.
\end{enumerate}

In the limit $m\to\infty$, the function converges pointwise to the
ideal sawtooth wave
\begin{equation}
  h(\phi) = \alpha \, \frac{\phi}{2\pi}  \, ,
  \qquad \phi\in[0,2\pi) \, ,
\end{equation}
extended by periodicity to all  $\mathbb{R}$.
For finite $m$, the discontinuity at $\phi = 2\pi$ is regularized:
the drop occupies a window of width $\Delta\phi \sim \pi \, \frac{\ln m}{m}$ around
$\phi=2\pi$.

\section{Standard  $\Lambda$-scheme and adiabatic elimination of a level}
\label{app:Lambda:system}

In this appendix, we discuss the three-level $\Lambda$-scheme adopted in the section \ref{Lambda} of the main text.

We consider a three-level Hamiltonian of the general form 
\begin{equation}
H(t) = \begin{pmatrix}
\Delta & f_{31}(t) & f_{32}(t) \\
f_{31}^*(t) & E_1 & 0 \\
f_{32}^*(t) & 0 & E_2
\end{pmatrix},
\label{eq:H3level}
\end{equation}
acting on the state
$|\psi(t)\rangle    =    c_3(t)|3\rangle     +    c_1(t)|1\rangle    +
c_2(t)|2\rangle$, where the level $|3\rangle$ plays the role of an excited
(or otherwise off-resonant) state coupled to the two ``ground'' levels
$|1\rangle,|2\rangle$ (it is assumed $E_2< E_1$) via the  possibly time-dependent matrix elements
$f_{3j}(t)$. Setting $\hbar=1$, the  corresponding Schr\"odinger equation reads in components:
\begin{align}
i\dot c_3 (t) &= \Delta\, c_3 (t) + f_{31}(t)\, c_1(t) + f_{32}(t)\, c_2(t) \, , \label{eq:c3dot}\\
i\dot c_1(t) &= f_{31}^*(t)\, c_3(t) + E_1\, c_1(t) \, , \label{eq:c1dot}\\
i\dot c_2 (t)&= f_{32}^*(t)\, c_3 (t) + E_2\, c_2(t) \, . \label{eq:c2dot}
\end{align}

Following  the  standard procedure  reviewed in Ref.
\cite{brion2007} (see  also the  hierarchical formulation  in Ref. \cite{paulisch_beyond_2014}),  one   eliminates 
$c_3 (t) $ by assuming static population, such that
\begin{equation}
\dot c_3(t) \approx 0 
\end{equation}
in Eq.~\eqref{eq:c3dot}.
Solving  algebraically the same equation for $c_3 (t) $ under the latter assumption gives
\begin{equation}
c_3(t) \;\approx\; -\frac{f_{31}(t)\,c_1(t) + f_{32}(t)\,c_2(t)}{\Delta} \, .
\label{eq:c3_rough}
\end{equation}
Replacing          \eqref{eq:c3_rough}           back          into
\eqref{eq:c1dot}--\eqref{eq:c2dot} yields a closed $2\times2$ system, 
\begin{equation}
  i\,\partial_t \begin{pmatrix} c_1 \\ c_2\end{pmatrix}
  = H_{\rm eff}(t) \begin{pmatrix} c_1 \\ c_2\end{pmatrix},
\end{equation}
with the effective ground-manifold Hamiltonian
\begin{equation}
H_{\rm eff}(t) =
\begin{pmatrix}
E_1 - \dfrac{|f_{31}(t)|^2}{\Delta} & -\dfrac{f_{31}^*(t)\,f_{32}(t)}{\Delta} \\[2mm]
-\dfrac{f_{32}^*(t)\,f_{31}(t)}{\Delta} & E_2 - \dfrac{|f_{32}(t)|^2}{\Delta}
\end{pmatrix}.
\label{eq:Heff_rough}
\end{equation}

\emph{Interpretation --}
The  diagonal terms  $-|f_{3j}(t)|^2/\Delta$  are  the familiar  AC-Stark
(light)  shifts for the  levels  $|1\rangle,|2\rangle$,  induced by  virtual
off-resonant  transitions through the level $|3\rangle$.  The off-diagonal
term defines an effective two-photon (Raman-type) coupling between the
ground levels, 
\begin{equation}
\Omega_{\rm eff}(t) \equiv -\frac{f_{31}^*(t)\,f_{32}(t)}{\Delta},
\end{equation}
mediated by the (only) virtually populated excited state.\\

\emph{Validity conditions --}
The ansatz $\dot c_3\approx 0$ is legitimate provided that:
\begin{enumerate}
\item[(i)] $|\Delta|$  is much  larger than $|f_{31} (t)|,|f_{32} (t)|$  and 
  $|E_1-E_2|$, so that $\Delta$ plays the role of a large detuning; 
\item[(ii)] since  $f_{3j}(t)$ are here allowed  to be time-dependent,
  condition (i)  must hold not  only for the  instantaneous amplitudes
  $|f_{3j}(t)|$   but   for  \emph{every}   characteristic   frequency
  contained in  the Fourier  content of $f_{31}(t),  f_{32}(t)$: the level
  $|3\rangle$ must  be able  to adiabatically  follow all  the time scales
  present in the drive, not merely its instantaneous magnitude; 
\end{enumerate}

$H_{\rm eff}(t)$ can be conveniently decomposed as
\begin{equation}
  \begin{split}
    H_{\rm eff}(t) =&  - \frac{|f_{31}(t)|^2+|f_{32}(t)|^2}{2\Delta}\,\mathbf{1} \,+ \\
                    &  \frac{1}{2}\left( E_1 - E_2 - \frac{|f_{31}(t)|^2-|f_{32}(t)|^2}{\Delta}\right)\,\sigma_z  \\
                    & - \frac{\re(f_{31}(t)^*f_{32}(t))}{\Delta} \, \sigma_x \,
                      + \frac{\im(f_{31}(t)^*f_{32}(t))}{\Delta} \, \sigma_y \, ,
  \end{split}
\label{eq:Heff_pauli_general}
\end{equation}
where we have neglected the constant term $(1/2)(E_1 + E_2)\,\mathbf{1}$.

Different     models     can     be     obtained     starting     from
\eqref{eq:Heff_pauli_general}. One  possibility is to adopt circularly polarized lasers beams
 as in Ref. \cite{Bevilacqua2005}, setting
$f_{31} (t) =  A_{31}(\Omega  t)  \e^{-i   \omega_1  t}/2$  and  $f_{32} (t) =
A_{32}(\Omega  t) \e^{-i  \omega_2 t}/2$,  where $\omega_i$  are optical
frequencies coupling the $i$-th level with the third one, while the amplitude modulation frequency $\Omega$ is typically
in the kHz range.  With this choice, the effective Hamiltonian becomes
\begin{equation}
  \label{eq:eff:1model}
  \begin{split}
    H_{\rm eff} (t) = &  - \frac{|A_{31}|^2+|A_{32}|^2}{8\Delta}\,\mathbf{1} \,+ 
              \frac{1}{2}\left( E_1 - E_2 - \frac{|A_{31}|^2-|A_{32}|^2}{4\Delta}\right)\,\sigma_z  \\
    &- \frac{A_{31}A_{32}}{4\Delta} \,
    \left[ \cos(\omega_2 - \omega_1)t \;  \sigma_x \, + \sin(\omega_2 - \omega_1)t \;  \sigma_y \right]
  \end{split}
\end{equation}
and choosing the Rabi frequencies of the lasers as $A_{31}(\Omega t) = A_{32}(\Omega t) =A(\Omega t)$
gives the Hamiltonian of Eq.~\eqref{Hmodel_XY} of the main text.

Another variant  can be  obtained when  the two  lasers have  the same
carrier  frequency  $\omega_1  =  \omega_2$  but  different  amplitude
modulation profiles $A_{31}(\Omega  t) = - \sqrt{2} A(\Omega t) \cos( \tilde\omega t /2)$,
$A_{32} (\Omega  t)= - \sqrt{2} A(\Omega t) \sin(\tilde \omega t/2)$  (up to an overall phase), giving
\begin{equation}
  \label{eq:eff:2model}
    H_{\rm eff} (t) =  \frac{A(\Omega t) ^2}{4\Delta}\,\mathbf{1} \,+ 
              \left( \frac{ E_1 - E_2}{2} + \frac{A(\Omega t)^2}{4\Delta} \cos\tilde \omega t \, \right)\,\sigma_z  
   +  \frac{A(\Omega t)^2}{4 \Delta} \, \sin \tilde \omega t \,  \sigma_x 
 \end{equation}
that is  Eq.~\eqref{Hmodel_XZ} of the main text. 

In Eq. \eqref{eq:eff:1model}, we took into account the effect of a light polarization only in the Raman dynamics.
Only subleading effects are obtained from the opposite polarization (as in Bloch-Siegert-like energy shifts \cite{bss1940,steck}).
However, the two circular polarizations can cooperate with comparable relevance in general. In the following, we will review this issue for completeness.

An example is a system where the three energy levels of the $\Lambda$-scheme have non-conserved  angular momentum along $\hat{z}$, $J_z$, but are coherent superpositions of $m_z$-defined states. This can occur, for instance, in molecular nanomagnets \cite{carretta2024}. In particular, we consider a realistic case where the two lowest-level states have a relevant overlap with a $J_z$-defined state $\ket{m}$, while the third (higher) one has relevant overlaps with $\ket{m-1}$ and $\ket{m + 1}$. In this condition, the Raman processes are ruled by the effective three-level Hamiltonian \big(in the basis $\big( \ket{E_3} , \ket{E_1} , \ket{E_2}  \big)$ and up to an overall energy shift)
\beq
H^{(3)}_{\mathrm{gen}} (t) = \begin{pmatrix}
E_3- E_2 & \frac{\Omega_1^{(+)}}{2} \, e^{i \omega_{1+} t} + \frac{\Omega_1^{(-)} }{2} \, e^{-i \omega_{1-} t}  & \frac{\Omega_2^{(+)}}{2} \, e^{i \omega_{2+} t} + \frac{\Omega_2^{(-)} }{2} \, e^{-i \omega_{2-} t}  \\
\frac{\Omega_1^{(+) \, *}}{2} \, e^{-i \omega_{1+} t} + \frac{\Omega_1^{(-) \, *}}{2} \, e^{i \omega_{1-} t} & E_1 - E_2 & 0 \\
\frac{\Omega_2^{(+) \, *}}{2} \, e^{-i \omega_{2+} t} + \frac{\Omega_2^{(-) \, *}}{2} \, e^{i \omega_{2-} t} & 0 & 0 
\end{pmatrix}  \, ,
\label{H3tot}
\eeq
where $\pm$ label the circular polarizations of light with angular frequencies $\omega_{i \pm}$ and $\Omega_i^{(\pm)}$ denotes the related Rabi frequencies. We now specify our discussion again to the simplified (but realistic) case where $\omega_{i+} = \omega_{i-} $, $i = 1,2$, and and the intensities of the beams can be chosen (with a dependence on the overlaps $\bra{m \pm 1 } E_3 \rangle$) such that $\Omega_{i+} = \Omega_{i-}$, also set real. Therefore, Eq. \eqref{H3tot} simplifies to:
\beq
H^{(3)}_T (t) = \begin{pmatrix}
E_3- E_2 & \Omega_1  \cos \omega_{1} t   &  \Omega_2  \cos \omega_{2} t  \\
 \Omega_1  \cos \omega_{1} t  & E_1 - E_2 & 0 \\
\Omega_2  \cos \omega_{2} t & 0 & 0 
\end{pmatrix}  \, ,
\label{H3simp}
\eeq
that is real again, since the two circular polarizations contribute with the same relevance and time-reversal invariance is recovered. Instead, in the case of Eq. \eqref{Hmodel_XY}
in the main text and of Eq. \eqref{eq:eff:1model},
$\Omega_{i-} = 0$ in Eq. \eqref{H3tot}.

In Eq. \eqref{H3simp}, we still considered the Raman setting where $E_2< E_1 \ll E_3$ and  $E_3 - E_i = \hbar \omega_i + \Delta_i$,  with $|\Delta_1 - \Delta_2| \ll \hbar \omega_i$ (so that we can set $\Delta_1 \approx \Delta_2 \equiv \Delta$) and $|\Delta_i| \gg  \hbar \Omega_i$.
Under these conditions, the third level remains unpopulated along the time evolution if it was at the initial time. Therefore, it can be adiabatically eliminated, as described above.
In this way, also using the prosthaphaeresis expression for the product of two cosine functions, we arrive at the effective two-level Hamiltonian in the reduced space $\big(\ket{E_1} , \ket{E_2}  \big)$:
\beq
H^{(2)}_{\mathrm{red}} (t) = \frac{E_1 - E_2}{2} \sigma_z + \frac{1}{4 \Delta} \begin{pmatrix}
 \Omega_1^2 \, \big(1 + \cos 2 \omega_1 \, t \big)   & \Omega_1 \Omega_2 \big( \cos (\omega_1 + \omega_2) \,  t + \cos (\omega_1 - \omega_2) \, t \big)\\
\Omega_1 \Omega_2 \big( \cos (\omega_1 + \omega_2) \, t + \cos (\omega_1 - \omega_2) \, t \big) &  \Omega_2^2 \, \big(1 + \cos 2 \omega_2 \, t \big) 
\end{pmatrix}  \, ,
\label{H2rdd}
\eeq
up to a second overall energy shift.
We find that two different harmonics, coupling the two lowest energy levels of the $\Lambda$-scheme can be generated, as well as two frequency-dependent energy renormalizations.

We mention finally that the described $\Lambda$-scheme for AC-Stark shifts can be generalized to multiple, both ground- and excited, energy levels, see e.g. Ref. \cite{grimm2000}.
This generalization offers the possibility to extend the driving scheme $\tilde{A}(\Omega t) \, {\bf 1}$ to multilevel systems.

\section{Derivation of the pumped energies in the adiabatic regime for the Hamiltonians in Eqs. \eqref{Hmodel_XY} and \eqref{Hmodel_XZ} of the main text}
\label{derivpump}

An approximate solution for the pumping energies reported in the main text can be found by neglecting the non-adiabatic
contributions in $\Omega$ in the time evolution. Consider, for
instance, the XY model of Eq.~\eqref{Hmodel_XY} and factorize the
evolution operator $U(t)$ as
\begin{equation}
  \label{eq:U:XY:fact}
  U(t) = \e^{ -i ( \mathbf{1} + \sigma_z)\, \omega t/2}\, U_R(t) \, ,
\end{equation}
where $\e^{ -i ( \mathbf{1} + \sigma_z)\, \omega t/2} \equiv V(t)$ in Eq. \eqref{vtransf2} of the main text.
The operator $V(t)$ removes the explicit $\omega$-dependence of $H_{XY}(t)$ and $U_R(t)$ denotes the time evolution operator of the rotated Hamiltonian $H_{XY}'(t)$ in Eq. \eqref{Hconst}.
It can be further simplified via the transformation
\begin{equation}
  \label{eq:U:XY:Adia}
  U_R(t) = \e^{-i \theta(\phi(t)) \sigma_y/2} U_A(t)  \, ,
\end{equation}
with $\tan \theta (t)=  2 \tilde{A}(\phi(t))/(\delta - \hbar \omega)$ ($\theta(t) \equiv \theta$ in the following), thus obtaining
\begin{equation}
  \label{eq:U:XY:UAdot}
  i \hbar \, \dot{U}_A (t)=  \left[ \left(\tilde{A}(\phi) - \frac{\hbar \omega}{2}\right) \mathbf{1}
    +\sqrt{ \left(\frac{\delta - \hbar \omega}{2}\right)^2 +  \tilde{A}(\phi)^2} \; \sigma_z
    - \frac{\hbar\dot{\theta}}{2}\, \sigma_y \right] U_A (t) \, .
\end{equation}

Assuming the zero-order adiabatic approximation in $\Omega$, $\dot{\theta} \approx 0$  \Big($\hbar \dot{\theta} \ll 2\sqrt{\tilde{A} (\Omega t)^2+\delta^{\prime 2}/4}$\Big), we obtain the full time evolution
operator:
\begin{equation}
  \label{eq:U:XY:Uto:fin}
  U(t) \approx   \e^{ -i ( \mathbf{1} + \sigma_z)\, \omega t/2}\,  \e^{-i \theta(\phi(t)) \sigma_y/2} \,
  \e^{-i \Phi(t) \mathbf{1}} \e^{-i \varphi(t)\,\sigma_z/2} \, ,
\end{equation}
where $\hbar \, \dot{\Phi} (t) = \tilde{A}(\phi) - \hbar \omega/2, 
\Phi(0) = 0$ and
$ \hbar \, \dot{\varphi} (t) = 2\sqrt{ \left(\frac{\delta -\hbar
      \omega}{2}\right)^2 +  \tilde{A}(\phi)^2}, \, \varphi(0)=0 $. 

As discussed in the main text, the fast and slow pumped energy powers up to $\tilde{T}^-$ result
\begin{subequations}
  \begin{align}
  \label{eq:U:XY:Pow:fast}
  \langle \psi(t) | \partial_t H_{XY} | \psi(t)\rangle
  & \equiv \langle  \partial_t H_{XY} \rangle =
    \omega \tilde{A}(\phi)
    \left(
    -\sin \omega t \, \langle \sigma_x \rangle
    + \cos \omega t \, \langle \sigma_y \rangle
    \right) \, ,  \\
    \label{eq:U:XY:Pow:slow}
    (\partial_t \phi)\langle \psi(t) | \partial_\phi H_{XY} | \psi(t)\rangle
  & \equiv \Omega \, \langle  \partial_\phi H_{XY} \rangle =
 \Omega \,    \frac{d\,\tilde{A}(\phi)}{d\phi}
    \left( 1 
    +\cos \omega t \, \langle \sigma_x \rangle
    + \sin \omega t \, \langle \sigma_y \rangle
    \right) \, .
\end{align}
\end{subequations}
%\gb{\sout{where the time-dependence of $\langle \sigma_i \rangle$ is
%    not reported for sake of brevity} Prima si diceva di non
%  riportarli e poi si riportavano}. 
  Since we chose $\ket{\psi(t)} = U(t) \ket{\downarrow}$, we
find $\langle \sigma_x \rangle = -\cos\omega t \, \sin \theta$ and
 $\langle \sigma_y \rangle = -\sin\omega t \, \sin \theta$, giving in turn (cfr. Eq. \eqref{balen} of the main text)
\begin{equation}
  %\begin{align}
    %\label{eq:U:XY:Pow:fast:fin}
  %\langle  \partial_t H_{XY}  \rangle
    %&= 0 \, ,\\
    %\label{eq:U:XY:Pow:slow:fin}
\Omega \,     \langle\partial_\phi H_{XY}\rangle
   =  \Omega \, \frac{d\,\tilde{A}(\phi)}{d\phi}
      \left(  1 - \sin \theta  \right) \, ,
 % \end{align}
\end{equation}
 which can be integrated over time. 
 There the slope derivative  $\tilde{A}'(\phi)$ was taken constant up to $\tilde{T}^-$, see Eq. \eqref{defA}.  \\

Concerning the contribution of the fast modes to the exchange energy, it can be evaluated by considering the $\dot \theta \sigma_y$ term in Eq. \eqref{eq:U:XY:UAdot}, which results in an average value $\langle \sigma_y \rangle \approx \hbar \, \dot{\theta}/\left(2\sqrt{\tilde{A} (\Omega t)^2+\delta^{\prime 2}/4}\right)$ in the rotating frame for  $\hbar \dot{\theta} \ll \left(2\sqrt{\tilde{A} (\Omega t)^2+\delta^{\prime 2}/4}\right)$. Therefore, in the rotating frame the power exchanged with the fast modes is $P_{\rm fast} = \omega\tilde{A}  (\Omega t)\langle\sigma_y\rangle=\hbar\omega \, (\dot{\theta}/2)\sin \theta$, yielding an integrated energy:
\begin{equation}
\Delta E_{\rm fast}(t) = \frac{\hbar \omega}{2}\left(1-\cos \theta(t) \right)\,,
\end{equation}
which corresponds to a geometric contribution of the energy provided by the fast drive analogous to the Berry curvature term in Eq. \eqref{geomdecomp} for the slow modes. It is thus proportional to the Berry flux of the portion of Bloch sphere spanned by the instantaneous ground state for $0<t<\tilde{T}^-$.

A similar procedure as above can be applied to the XZ model of Eq.~\eqref{Hmodel_XZ}. Here there is no à priori
 reason to switch to the rotating frame (similarly as in Eq. \eqref{eq:U:XY:fact}) because it offers no
 simplification. Nonetheless, we can consider the following decomposition, which holds when the system evolves adiabatically in the regime $\omega, \Omega \ll \delta / \hbar$:
 \begin{equation}
   \label{eq:U:XZ:fact}
   U(t) \approx \e^{-i \theta (t) \, \sigma_y/2} \, \e^{-i \Phi(t) \mathbf{1}} \, \e^{-i\varphi(t)\, \sigma_z/2} \, ,
 \end{equation}
 where
\begin{subequations}
    \begin{align}
      \label{eq:U:XZ:tan}
      \tan \theta (t)
      &=
        \frac{\tilde{A} (\phi) \sin\omega t}{\delta/2 +\tilde{A} (\phi) \cos\omega t} \, ,\\
      \label{eq:U:XZ:fase}
      \hbar \, \dot{\Phi} (t) &= \tilde{A} (\phi) \, , \qquad \Phi(0) = 0 \, ,\\
      \label{eq:U:XZ:sz}
      \hbar \, \dot{\varphi} (t)
      &= 2 
        \sqrt{\tilde{A}^2\sin^2\omega t +(\delta/2 +\tilde{A}\cos\omega t)^2} \, ,  \qquad \varphi(0)=0 \, .
    \end{align}
\end{subequations}

Proceeding as before, the fast and slow pumped energy powers become
\begin{subequations}
  \begin{align}
  \label{eq:U:XZ:Pow:fast}
    \langle  \partial_t H_{XZ} (t) \rangle
    &=
    \omega  \tilde{A}(\phi)
      \left(
      \cos \omega t \, \langle \sigma_x \rangle
      - \sin \omega t \, \langle \sigma_z \rangle
      \right) \ , \\
    \label{eq:U:XZ:Pow:slow}
\Omega \,    \langle  \partial_\phi H_{XZ} (t) \rangle
    &= \Omega \, 
      \frac{d\,\tilde{A}(\phi)}{d\phi}
      \left( 1 
      +\sin \omega t \, \langle \sigma_x \rangle
      + \cos \omega t \, \langle \sigma_z \rangle
      \right) \, .
\end{align}
\end{subequations}
Again, setting   $\ket{\psi(t)} = U(t) \ket{\downarrow}$, we
find $\langle \sigma_x \rangle = - \sin \theta$ and
 $\langle \sigma_z \rangle = \cos \theta$ ($\theta = \theta (t)$ in Eq. \eqref{eq:U:XZ:fact}), giving in turn
\begin{subequations}
  \begin{align}
    \label{eq:U:XZ:Pow:fast:fin}
    \langle  \partial_t H_{XZ} (t) \rangle
    &=       -\omega\tilde{A}(\phi) \sin (\theta + \omega t) \, ,\\
    \label{eq:U:XZ:Pow:slow:fin}
\Omega \,     \langle\partial_\phi H_{XZ} (t)\rangle
    &= \Omega \,  \frac{d\,\tilde{A}(\phi)}{d\phi}
      \left[  1 + \cos(\theta +\omega t) \right] \, . 
  \end{align}
\end{subequations}
In this case, the fast contribution averages to zero, reflecting the fact that the instantaneous ground state moves back and forth along an arc of the Bloch sphere during each $T$ period, without enclosing any finite area.

\section{General description of the time evolution in the instantaneous Floquet
  basis}
\label{app:floq:basis}

In section \ref{geometric} of the main text, we found that the time evolution does not repeat exactly unchanged
at  every $\tilde{T} \gg T$ cycle in general .
The main  reason  for this  observed  behaviour  is that  the  sawtooth-like
profile   is   not  smooth everywhere:   indeed,   along   the    ramp   down   at
$\phi =  2 \pi - \epsilon$  not-adiabatic effects occur in the  space of the
Floquet eigenstates  at fixed  $\phi$, so  that for  the evolved  state \beq
\ket{\psi \big(\tilde{T}  , \phi(\tilde{T})\big)} =  U\big[\tilde{T} ,
\phi(\tilde{T})  \big]  \ket{\psi\big(0  , \phi(0)\big)}  \,  ,  \quad
U\big[\tilde{T} , \phi(\tilde{T}) \big] \neq  e^{i \varphi} \, {\bf 1}
\, .
\label{transfM}
\eeq
Again  $\phi(\tilde{T}) = 2  \pi$, and  we singled  out for
convenience   the    dependence   on   the    slow-varying   parameter
$\phi(t) = \Omega \, t$.  The matrix
\beq
U \big[\tilde{T} , \phi (\tilde{T}) \big] = \mathcal{T}  \exp\Bigg[ \int_0^{\tilde{T}}  \mathrm{d} \tau \, {\bf A} \big(\tau , \phi(\tau)  \big) \Bigg] \, ,
\label{defUMT}
\eeq
is a local unitary $U(2)$ transformation in the space of the Floquet eigenstates
\beq
% | \psi_a \big(t , \phi(t)  \big) \rangle =
 %\approx e^{-\frac{i}{\hbar} \epsilon_a [\phi(t)] \,  t}  \,
  | u_a \big(t ,  \phi(t)  \big) \rangle\, ,  \quad \quad  | u_a \big(t+T ,  \phi(t+T)  \big) \rangle \approx  | u_a \big(t ,  \phi(t)  \big) \rangle \, ,
 \label{expans}
 \eeq
$a=(1,2)$, and $\phi(t) = \Omega t$ again assumed fixed (slowly-varying) on each period $T$. 
%Therefore:
%\beq
%| \psi (t , \phi(t)) \rangle = \sum_a c_a \big( \phi(t) \big) \, | u_a \big(t , \phi(t)  \big) \rangle \, .
%\eeq 
Importantly,             in            Eq.             \eqref{expans},
$|  u_a \big(t  ,  \phi(t)  \big) \rangle$  is  meant  to include  the
micromotion contribution for $t \neq n \, T$.

In   Eq.  \eqref{defUMT},   $\mathcal{T}$  denotes  again the  time-ordering
\cite{rothe2012}, while 
\beq
{\bf A} \big(t , \phi(t)  \big) = {\bf A}_{\mathrm{geom}} \big(\phi(t)  \big) + {\bf A}_{\mathrm{dyn}} \big(t , \phi(t)  \big) \, ,
\eeq
\beq
\Big[{\bf A}_{\mathrm{geom}} \big(\phi(t)  \big) \Big]_{a,b} = - 	\,  \Omega \, \langle u_a \big(t , \phi(t)  \big) | \frac{\partial}{\partial \phi(t)} u_b \big(t , \phi(t) \big)\rangle_T \, ,
\label{Ageom}
\eeq
\Big($ = \Omega \, \frac{\langle u_a (t , \phi(t) ) | \frac{\partial}{\partial \phi(t)} \hat{H} (t , \phi(t) ) | u_b (t , \phi(t) )\rangle}{\epsilon_b (\phi(t) ) - \epsilon_a (\phi(t)  )}$ if $b \neq a$\Big), 
and
\beq
\Big[ {\bf A}_{\mathrm{dyn}} \big(\phi(t) , t  \big) \Big]_{a,b} = - \frac{i}{\hbar} \, \langle u_a \big(t , \phi(t)  \big) | \hat H  \big(t , \phi(t) \big)   | u_b \big(t , \phi(t) \big) \rangle_T \, .
\label{Adyn}
\eeq
This structure is the same as for the evolution in the basis of the instantaneous energy eigenstates.

The matrix  elements in Eqs.~\eqref{Ageom} and  \eqref{Adyn} amount to
time-averaging on a time $T$: 
\beq
\langle \dots \rangle_T = \frac{1}{T} \int_0^T \mathrm{d} t \, \dots \quad .
\eeq
The term in Eq.~\eqref{Ageom} is fully geometric, that means depending
on $t$ only via $\phi (t)$,  and generalizes the usual Berry phase for
the     adiabatic    limit     (set     by     the    energy     scale
$\frac{\hbar}{\tilde{T}}$), allowing  transitions between  the Floquet
eigenstates.  The  term  in  Eq.~\eqref{Adyn}  is  the  corresponding
dynamical  part  (also  motivating  the  explicit  $t$  dependence  in
Eq.~\eqref{defUMT}).   The  two  parts   do  not  commute,  then  the
corresponding  two contributions  are not  separable in  general.  
%The full integral in Eq.~\eqref{defUMT} on the closed path 
In the adiabatic regimes,  
the term in Eq.~\eqref{Ageom}  is diagonal, so 
it commutes  with the dynamical part  in Eq.~\eqref{Adyn} (also diagonal  in the  same limit),  and from its integration the  (time-counterpart  of the)  usual  Berry  phase \cite{Berry1984}  is  obtained.  In  particular,  in  the  same  limit  and up to the dynamical phase,
 $\varphi   =  2 \pi \, \mathrm{w}_{\pm}$   (cfr.   Eqs.~\eqref{invtot}   and
\eqref{transfM})  when  a single  Floquet  band  is populated  at  the
initial  time $t  = 0$  \cite{santoro2018}. 

\end{document}